\documentclass[11pt,a4paper]{article}

\usepackage{amsmath}
\usepackage{amssymb}
\usepackage{graphicx}
\usepackage{xcolor}
\definecolor{ambaccent}{HTML}{1F4E79}
\definecolor{boxgray}{HTML}{F4F6F9}
\definecolor{rulegray}{HTML}{C9D2DC}
\definecolor{violred}{RGB}{180,30,30}
\definecolor{pinkfill}{RGB}{252,238,238}
\definecolor{codefill}{RGB}{238,248,240}
\definecolor{grayfill}{RGB}{242,242,242}
\definecolor{panelgray}{RGB}{90,90,90}
\definecolor{ambergreen}{RGB}{27,128,62}
\definecolor{gtlane}{HTML}{EAF1F8}
\definecolor{toollane}{HTML}{F1F5F0}
\definecolor{pendgray}{HTML}{8A94A3}

\usepackage{geometry}
\usepackage{booktabs}
\usepackage{tabularx}
\usepackage{array}
\usepackage{adjustbox}
\usepackage{longtable}
\usepackage{multirow}
\usepackage{enumitem}
\usepackage{microtype}
\usepackage[font=scriptsize,labelfont=bf]{caption}
\usepackage{needspace}
\usepackage{float}

\usepackage{makecell}
\usepackage{tcolorbox}
\usepackage{tikz}
\usetikzlibrary{arrows.meta,positioning,patterns,calc,fit,shapes.geometric}
\usepackage{pgfplots}
\pgfplotsset{compat=1.17}

\newcolumntype{L}[1]{>{\raggedright\arraybackslash}p{#1}}
\newcolumntype{Y}{>{\raggedright\arraybackslash}X}

\newtcolorbox{rulebox}[1][]{%
  enhanced, breakable, colback=boxgray, colframe=rulegray,
  boxrule=0.6pt, arc=1.5pt, left=7pt, right=7pt, top=5pt, bottom=5pt,
  fonttitle=\bfseries\small, coltitle=black, title={#1}}

\usepackage[
    colorlinks=true,
    linkcolor=blue,
    citecolor=darkgray,
    urlcolor=blue,
    bookmarks=true,
    bookmarksnumbered=true,
    unicode=true
]{hyperref}

\usepackage[numbers,sort&compress]{natbib}
\hypersetup{
    pdftitle={An Empirical Study of Architectural Violation Detection: The Effects of Rule Semantics, Finding Attribution, and Configuration Sensitivity},
    pdfauthor={Farid Feyzi},
    pdfsubject={Architecture conformance tool evaluation; oracle-validated mutation; rule semantics; finding attribution; configuration sensitivity},
    pdfkeywords={architecture conformance, mutation testing, ground truth, finding attribution, ArchUnit, jQAssistant, rule semantics, modular cycles}
}

\begin{document}

\title{An Empirical Study of Architectural Violation Detection: The Effects of Rule Semantics, Finding Attribution, and Configuration Sensitivity}

\author{Farid Feyzi\\[6pt]\small Department of Computer Engineering, University of Guilan, Rasht, Iran\\[3pt]\small Corresponding author: \texttt{feizi@guilan.ac.ir}}
\date{}

\maketitle

\begin{abstract}
\noindent Evaluating static architecture-conformance tools is usually circular: no independent record says which dependencies breach the intended architecture, so tool output is read as evidence about the very thing the tool is supposed to detect. This study replaces that circle with a contract-relative ground truth. A source-level oracle that shares no code with the evaluated tools proves each of 86 grid mutations to breach a documented architecture contract, and an independent bytecode-level extraction confirms every frozen-core verdict. Eleven Java systems at three declared evidence levels supply 277 mutation candidates---97 oracle-validated (86 grid mutants and 11 executed external transfers) and 180 record-based external candidates---while baseline qualification disposes of 2{,}722 records (558 extracted E3a findings and 2{,}164 pattern-derived E3b entries) before any tool runs. One engine is evaluated under a 27-configuration grid; a second runs its evaluated scope; an executed extension (E3b-X) verifies 176 of the 180 record-based anchors and evaluates detection under operationalizable constraints. The central findings concern rule semantics and finding attribution: the engines' native outputs agree on all 229 comparable slots, yet a later contract-side re-analysis reclassifies 39 verdicts under contract-specified modular-cycle semantics, so agreement is not correctness; attribution precision for injected cycles is 0.060 (48 of 800 findings); and no false positive arises on 150 permitted structures, while the ported package-level rule fires on 32 of 40. Detection spans 0/86 to 86/86 across the configuration grid, external detection follows the evidence level (9/9 executed; 162/169 record-based), and the executed extension detects all 14 evaluable candidates---the remaining 143 being a declared coverage limitation, not a detection failure. The contribution is a reusable, hash-pinned evaluation protocol whose principal limit is its researcher-operationalized ground truth.

\medskip
\noindent\textbf{Keywords:} software architecture; conformance checking; empirical evaluation; mutation testing; ground truth; finding attribution; rule semantics; ArchUnit; jQAssistant
\end{abstract}

\section{Introduction}\label{sec:intro}

Implemented architectures drift, and static conformance tools such as ArchUnit~\cite{archunit} and jQAssistant~\cite{jqassistant} are the standard countermeasure: they check the implemented dependency structure of a system against explicit rules and have become ordinary parts of build pipelines and continuous integration~\cite{pinto2017,brunet2015}. The community invests in these tools on a specific premise---that when one reports a violation, the report tells us something about the architecture. The premise deserves scrutiny, because evaluating it on a real project is methodologically circular: the evaluator has no independent record of which dependencies genuinely breach the intended architecture, so the tool's output is read as evidence about the very thing the tool is supposed to detect.

This paper is an empirical study of \emph{architectural violation detection}: what the tools actually detect, under what rules, with what attribution, and with what reliability. Six motivating questions organize the study, and Section~\ref{sec:design} maps them onto five formal research questions. Was a real architectural violation actually created; did the tool detect \emph{that} violation, or merely produce output nearby; was the reported finding already present in the baseline; is detection stable when the configuration changes; do two tools, given the same contracts, agree, and \emph{why}; and is a count of findings a defensible comparison metric at all? Each hides a distinct failure mode---an unvalidated mutation, an unattributed finding, an undispositioned baseline, an unpinned configuration, an unexamined agreement, an unadjudicated count---and existing evaluation practice leaves all six open. Recent LLM-based conformance studies identify the absence of ground-truth datasets as their central obstacle~\cite{abdelmalek2026,gonzalezbravo2026}, and the one controlled alternative, dependency-construct testware~\cite{pruijt2017}, evaluates whether tools can \emph{see} dependency constructs, not whether they \emph{flag} genuine violations under controlled rule sets.

The study answers the six questions by building the missing control. Mutation operators inject violations into Java systems whose intended architectures are documented in explicit contracts; an oracle that shares no code with the evaluated tools proves each mutation to be a breach of the documented contract, and an independent bytecode-level extraction confirms the recorded frozen-core verdicts (the expansion grid's agreement value is a design-level consistency record, not a separate execution). On the external systems, baseline qualification proceeds differently by sublevel: the two executed external systems have every pre-existing finding formally dispositioned before injection, while the four record-based systems contribute pattern-derived disposition registers that are evaluated separately and never treated as extracted findings. The evaluated engines run under frozen, hash-pinned configurations. The corpus spans eleven systems at three declared evidence levels---52 frozen-core mutants under the fully executed configuration grid (three systems), 34 expansion-grid mutants over two generated architecture styles (event-driven and package-by-feature), and 191 external candidates across six real systems with documented architectures (11 executed external transfers and 180 record-based candidates)---so the 277 mutation candidates divide into 97 oracle-validated and 180 record-based. Only the frozen core carries build-level executed replication; the record-level transfers are what their name says, and no claim below treats them as more. The four record-based systems are additionally characterized by an executed anchor-verification and mutation extension (E3b-X; Section~\ref{ssec:construction}).

The contribution is organized accordingly:

\begin{itemize}[leftmargin=1.4em]
\item Oracle-validated evaluation. A mutation methodology that makes detection claims checkable against proven violations rather than assumed ones: a frozen operator catalog, a three-outcome detection criterion that records baseline-masked mutants as their own category, and a tool-independent source-level oracle whose frozen-core verdicts are all confirmed by an executed bytecode-level (ASM) cross-check (52/52), the expansion-grid value (34/34) being a design-level consistency record rather than a separate ASM execution. The method disposes of 2{,}722 baseline-qualification records across six real systems---558 extracted E3a findings and 2{,}164 pattern-derived E3b register entries.
\item Rule semantics and finding attribution as first-order factors. The operational semantics of a rule, and whether findings are attributed to the injected violation at all, shape measured behavior more than verdict agreement does: under one recorded cycle semantics the Cycles family's attribution precision is 0.060 with no false positive on 150 permitted structures, while the ported package-level semantics fires on 32 of 40 of them---all 39 cross-engine disagreements sit in exactly this family, and once both engines implement the same SCC semantics, cycle detection and class-level attribution agree completely.
\item A reusable, hash-pinned replication package. Corpora, manifests, rule sets, protocols, and integrity-swept records from which every reported value is regenerated and re-verified by package-level checks (Appendix~A of the supplementary material). The package is publicly available at \url{https://github.com/farid-feyzi/architectural-violation-detection}.
\end{itemize}

Equally important is what we do not claim: no tool is credited with detection perfection in any configuration; verdict agreement is never read as accuracy; observed zero false positives are reported as a model-based interval, not as a population zero; and the record-level transfers are transfers, not replications---the three-assessor human validation remains unexecuted, and no claim rests on it. The full list of claim boundaries is delivered in Appendix~A.6 of the supplementary material, and each bound recurs once, at the place where its evidence appears.

The five formal research questions (RQ1--RQ5, stated in full in Section~\ref{sec:design}) organize the evidence; RQ5 is reported in Appendix~B of the supplementary material as a bounded exploratory complement. Section~\ref{sec:related} positions the work against prior research. Sections~\ref{sec:design}--\ref{sec:setup} present the research design, the methodology, and the experimental setup. Section~\ref{sec:results} reports results by research question, Section~\ref{sec:discussion} discusses what they mean, Section~\ref{sec:threats} bounds them, Section~\ref{sec:implications} draws implications and maps future work, and Section~\ref{sec:conclusion} concludes.


\section{Background and Related Work}\label{sec:related}

Research relevant to this study falls into six streams: conformance checking and drift analysis; dependency analysis, rule semantics, and tool evaluation; architectural smells and their quality impact; ground truth and mutation-based evaluation; LLM-based conformance checking; and the comparative positioning from which the research gap follows. Each stream states what its evaluation strategy can and cannot support; Table~\ref{tab:positioning} compares the studies that evaluate tools.

\subsection{Architecture conformance and drift analysis}\label{ssec:rw-erosion}

A first stream documents how conformance checking fares in practice. Brunet et al.\ report five years of maintaining architectural rules in Eclipse: rule sets evolve, coverage stays partial, and practitioners live with the gaps~\cite{brunet2015}. Pinto et al.\ integrate DCL-style checking into continuous integration and show that the configuration, not the checker, is what a team actually maintains~\cite{pinto2017}. Industrial experience at Thermo Fisher Scientific reaches the same conclusion from the tooling side: adoption hinges on usability, scalability, and workflow integration rather than raw detection rates~\cite{zamfirov2025}. The systematic mapping study of Li et al.\ reviews 73 publications on architecture erosion and finds erosion pervasive, its monitoring only partially automated, and the empirical evidence on countermeasures fragmented~\cite{li2022}. Two recent studies sharpen the drift side of the problem. Uzun and Tekinerdogan propose view-based drift analysis that localizes structural causes of deviations and interprets them at the architecture level~\cite{uzun2024}; their model is given, however, and the deviations it localizes are not validated against an independent record. Li, Liang, and Avgeriou study how violation symptoms surface in code reviews of four open-source projects~\cite{li2023}: reviewers recognize and discuss many symptoms, but the decision that a symptom is a genuine breach remains a human judgment. Their distinction between \emph{symptom} and \emph{proven violation} is exactly the gap a mechanical oracle fills. Together, this stream motivates treating the rule configuration---and, as this paper shows, the operational \emph{semantics} of individual rules---as first-class experimental factors rather than nuisance parameters.

\subsection{Dependency analysis, rule semantics, and tool evaluation}\label{ssec:rw-checking}

A second stream develops the checkers and the frameworks for comparing them. The reflexion-model tradition~\cite{murphy1995} maps implemented dependencies onto a high-level model and reconciles the difference; our oracle is a reflexion-style check whose model is the documented architecture contract, except that the ground truth is proven mechanically over controlled injections and the contract's own provenance is tracked rather than assumed. Design-structure matrices with design rules~\cite{sangal2005} supply the rule-enforcement side of the same tradition. Knodel and Popescu compare compliance-checking approaches across thirteen dimensions~\cite{knodel2007}, and Passos et al.\ organize DSM, source-code query languages, and reflexion models~\cite{passos2010}; both organize \emph{what} to compare but supply no controlled substrate \emph{on} which to compare. DCL~2.0 advances rule expressiveness with modular, hierarchical constraints~\cite{rocha2017}, and ArchLint mines likely violations from static analysis plus change history, reporting industrial-study precision of 46.7\%~\cite{maffort2013}---an explicit acceptance of uncertainty that itself demands validated benchmarks. On the Java module system, DARCY formalizes eight types of modular inconsistency, detects them across 52 Java-9-plus applications, and repairs them automatically~\cite{ghorbani2024}; it targets real inconsistencies in real programs, so its evaluation inherits whatever pre-existing structure the corpus has---the complement of our question, which is whether a tool flags a violation that is provably there.

Tool-evaluation studies in the static-analysis world show why the comparison questions matter. Lenarduzzi et al.\ compare six static analysis tools over thousands of Java projects and report low cross-tool agreement and limited precision, with each tool detecting only a fraction of the issues~\cite{lenarduzzi2023}. Their finding---agreement between tools is itself an empirical quantity that cannot be assumed---transfers directly to architecture conformance, and it motivates our separation of verdict agreement, finding-level attribution, and construct semantics before any comparison is interpreted. The closest architecture-level reference is the study of Pruijt et al.~\cite{pruijt2017}, which evaluated ten conformance tools against a benchmark of 34 dependency types and the FreeMind project, with a dependency inventory reviewed by an independent researcher. Its unit of analysis is the dependency construct and its ground truth is the expected dependency structure; ours is the architecture mutant and a mechanical oracle. The two are complementary---dependency testware probes whether a tool can see constructs; this study probes whether it flags validated violations under controlled rule sets---and we deliberately avoid numerically comparing detection percentages across the two paradigms.

\subsection{Architectural smells, cycles, and quality impact}\label{ssec:rw-smells}

A third stream treats structural problems as smells and studies their evolution and impact. Sas et al.\ give longitudinal industrial evidence on the evolution and impact of architectural smells~\cite{sas2022}; Gnoyke, Schulze, and Kr\"uger study how smells persist, appear, and disappear across versions, including cyclic dependencies~\cite{gnoyke2024}; and Jolak, Karlsson, and Dobslaw correlate architectural smells with maintainability across 378 versions of eight projects, finding negative associations with testability that do not extend consistently to modularity~\cite{smellsmaint2025}. Esposito et al.\ correlate static-analysis warnings with architectural smells over 103 Java projects and find weak-to-moderate correlations, with a third of warnings not co-occurring with any investigated smell~\cite{esposito2025}---a direct empirical argument that a finding and an architectural problem are different objects. Bochicchio et al.\ link architectural smells to higher co-change rates through a continuous technical-debt pipeline~\cite{bochicchio2025}, and ArchJIT prioritizes just-in-time smell warnings using incremental dependency-graph evolution~\cite{wang2026}. This stream measures \emph{consequences} of structural problems under observational designs; it cannot say whether a specific tool report corresponds to a specific violation, which is the question a controlled, oracle-validated corpus is built to answer. EsArCost estimates erosion repair cost~\cite{esarcost2024} and Abdelfattah et al.\ measure architectural change in microservice systems~\cite{abdelfattah2024}; Arcelli Fontana et al.\ refactor selected smells and track quality effects~\cite{arcellifontana2026}. Section~\ref{ssec:disc-literature} returns to the impact studies, which bound our exploratory extension.

\subsection{Ground truth, mutation-based evaluation, and expert validation}\label{ssec:rw-mutation}

A fourth stream concerns how evaluation references are built. Classical mutation testing injects program faults and lets a test suite decide survival~\cite{jia2011}; we inject architecture-rule violations and let a tool-independent oracle decide truth, so the evaluated subject is the checker rather than the suite. The corpus inherits---and must answer---the standing validity questions of mutation methodology~\cite{jia2011}: operator representativeness (the frozen catalog spans five violation families, with applicability disciplined per system), equivalent and behavior-preserving mutants (a per-mutant behavior-preservation taxonomy is recorded), oracle independence (implementation-level independence is established, contract-level independence tracked and bounded), and construct versus violation coverage (dependency-construct testware~\cite{pruijt2017} measures the former; this corpus measures the latter). On the extraction side, Galperin et al.\ evaluate the Language Server Protocol for multilingual dependency extraction~\cite{galperin2025}; their findings echo why this study maintains two independent extraction paths rather than trusting one.

\subsection{LLM-based architectural conformance}\label{ssec:rw-llm}

A fifth, rapidly growing stream applies large language models to conformance. Abdelmalek et al.\ check Clean Architecture rules with LLMs under zero-shot, few-shot, and chain-of-thought strategies, reporting precision between 92\% and 97\% over three projects and 319 findings, and identify a ground-truth-based dataset as necessary future work~\cite{abdelmalek2026}. Gonzalez Bravo et al.\ generate 1{,}136 auditable findings with two LLM configurations and validate them with three independent blind evaluators, reporting severity agreement of 0.9525~\cite{gonzalezbravo2026}. Su et al.\ evaluate LLMs on detecting violations of architectural decisions recorded in ADRs across 109 repositories, with a multi-model pipeline in which three additional LLMs validate the screening model's reasoning, complemented by expert evaluation~\cite{su2026}. Zhumik and Druzhinin infer and verify domain-driven-design constraints in repositories without complete documentation~\cite{zhumik2026}; Orosz et al.\ perform architecture-aware static analysis of C\# submissions with deterministic layer assignment~\cite{orosz2026}; and Pandini et al.\ use LLMs to refactor cyclic dependencies~\cite{pandini2026}. The studies reviewed here rely primarily on expert- or model-based references rather than a tool-independent, mechanically verified reference, so their accuracy inherits the reference's own uncertainty. The distinction matters for every number these studies report---an expert-reviewed reference is a valuable but different form of ground truth from a tool-independent, contract-relative oracle, and the two cannot be compared as though they measured the same thing.

\subsection{Comparative positioning and research gap}\label{ssec:rw-position}

Table~\ref{tab:positioning} positions the evaluation studies of the previous streams along nine axes, reported in two panels: evaluation design and ground truth (objective, unit, ground truth, injection, attribution) and evaluation controls (baseline separation, rule semantics, negative controls, reproducibility). The entries reflect the reported scope of each cited study; \emph{n/a} marks a capability that was not the study's objective, as distinct from one it aimed at and lacks. The differences are substantive, not incidental. Dependency testware~\cite{pruijt2017} controls the construct but not the violation; static-analysis comparisons~\cite{lenarduzzi2023} measure cross-tool agreement without a violation-level reference; DARCY~\cite{ghorbani2024} detects and repairs real inconsistencies but inherits its corpus' pre-existing structure; the LLM studies~\cite{abdelmalek2026,gonzalezbravo2026,su2026} validate against expert or model consensus, never against violations proven mechanically. The reviewed studies do not jointly address finding-level attribution, baseline separation, rule-semantics divergence, and false-positive behavior on permitted structures. That joint absence---not any single missing capability---is the gap this study addresses, with bounded evidence levels rather than primacy claims.

\begin{table}[htbp]
\centering
\caption{Positioning among evaluation approaches, on nine axes, in two panels. (A)~Evaluation design and ground truth. (B)~Evaluation controls and reproducibility. ``Expert'' covers expert- or consensus-validated references; ``contract-relative oracle'' is a tool-independent, mechanical oracle whose verdicts are proven relative to each system's documented contract. n/a $=$ not an objective of the cited design; -- $=$ aimed at and lacking.}
\label{tab:positioning}
\footnotesize
\renewcommand{\arraystretch}{1.24}
\textbf{(A) Evaluation design and ground truth}\\[3pt]
\begin{tabularx}{\textwidth}{@{}L{70pt} L{56pt} L{54pt} L{69pt} L{76pt} Y@{}}
\toprule
\textbf{Study} & \textbf{Objective} & \textbf{Unit} & \textbf{Ground truth} & \textbf{Injection} & \textbf{Attribution} \\
\midrule
Pruijt et al.~\cite{pruijt2017} & tool evaluation & dependency & expected structure & construct tests & n/a \\
Lenarduzzi et al.~\cite{lenarduzzi2023} & tool evaluation & warning & external benchmarks & -- & -- \\
DARCY~\cite{ghorbani2024} & detection + repair & dependency & defect model & -- & -- \\
Abdelmalek et al.~\cite{abdelmalek2026} & LLM conformance & finding & expert & -- & -- \\
Gonzalez Bravo et al.~\cite{gonzalezbravo2026} & LLM findings & finding & expert (3 blind) & -- & -- \\
Su et al.~\cite{su2026} & LLM decisions & ADR violation & model + expert & -- & -- \\
\midrule
\textbf{This study} & tool evaluation & mutant and finding & contract-relative oracle & 97 oracle-validated; 180 record-based & finding-level \\
\bottomrule
\end{tabularx}

\medskip
\textbf{(B) Evaluation controls and reproducibility}\\[3pt]
\begin{tabularx}{\textwidth}{@{}L{70pt} L{88pt} L{80pt} L{80pt} Y@{}}
\toprule
\textbf{Study} & \textbf{Baseline separation} & \textbf{Rule semantics} & \textbf{Negative controls} & \textbf{Reproducibility} \\
\midrule
Pruijt et al.~\cite{pruijt2017} & n/a & n/a & n/a & partial \\
Lenarduzzi et al.~\cite{lenarduzzi2023} & -- & n/a & n/a & dataset \\
DARCY~\cite{ghorbani2024} & -- & partial & n/a & tool \\
Abdelmalek et al.~\cite{abdelmalek2026} & -- & -- & -- & -- \\
Gonzalez Bravo et al.~\cite{gonzalezbravo2026} & -- & -- & -- & partial \\
Su et al.~\cite{su2026} & -- & -- & -- & partial \\
\midrule
\textbf{This study} & 2{,}722 qualification records & explicit semantic analysis & 150 permitted structures & SHA-256-pinned package \\
\bottomrule
\end{tabularx}

\vspace{2pt}
\begin{minipage}{\textwidth}
\footnotesize
The 2{,}722 baseline-qualification records comprise 558 extracted E3a findings (38 on Apache Syncope, 520 on OpenMRS) and 2{,}164 pattern-derived E3b disposition-register entries; the E3b entries are not extracted findings (Section~\ref{ssec:baseline}). Positioning entries are conceptual, based on the cited publications; entries were verified against the cited versions and claim difference in scope, not superiority.
\end{minipage}
\end{table}


\section{Research Design}\label{sec:design}\label{sec:method}

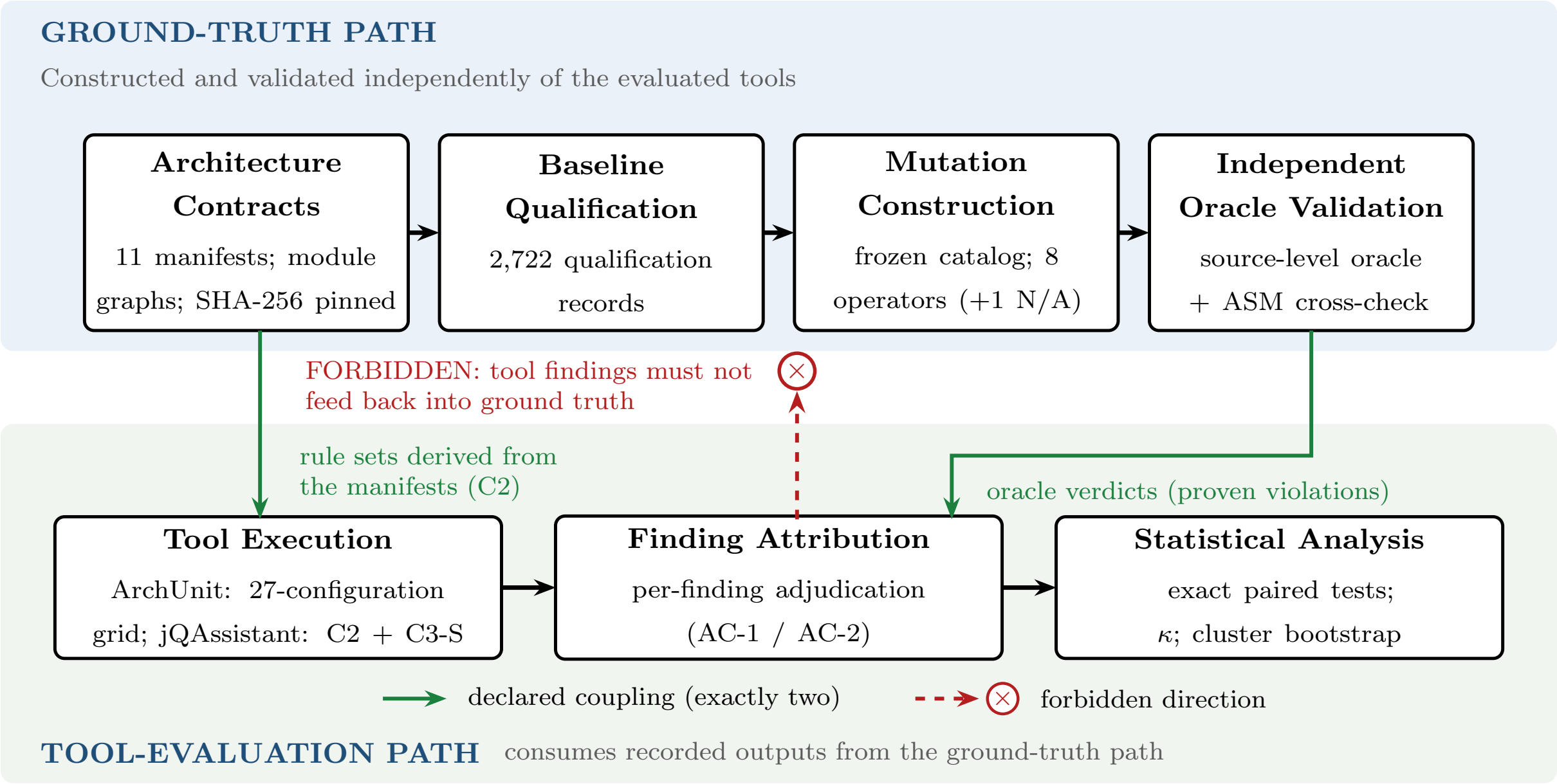
\begin{figure}[t]
\centering
\resizebox{\textwidth}{!}{%
\begin{tikzpicture}[x=1cm,y=1cm,>={Stealth[length=2.4mm]}]
\hyphenpenalty=10000\exhyphenpenalty=10000

\fill[gtlane, rounded corners=4pt] (0.15,4.90) rectangle (17.25,8.75);
\node[anchor=north west, font=\footnotesize\bfseries, text=ambaccent] at (0.45,8.65) {GROUND-TRUTH PATH};
\node[anchor=north west, font=\scriptsize, text=panelgray] at (0.45,8.14) {Constructed and validated independently of the evaluated tools};

\node[draw=black, line width=1.0pt, rounded corners=3pt, fill=white,
      minimum width=3.55cm, minimum height=2.15cm, align=center, text width=3.3cm]
      (gt1) at (2.85,6.20) {\textbf{\footnotesize Architecture Contracts}\\[2pt]
      {\scriptsize 11 manifests; module graphs; SHA-256 pinned}};
\node[draw=black, line width=1.0pt, rounded corners=3pt, fill=white,
      minimum width=3.55cm, minimum height=2.15cm, align=center, text width=3.3cm]
      (gt2) at (6.75,6.20) {\textbf{\footnotesize Baseline Qualification}\\[2pt]
      {\scriptsize 2{,}722 qualification records}};
\node[draw=black, line width=1.0pt, rounded corners=3pt, fill=white,
      minimum width=3.55cm, minimum height=2.15cm, align=center, text width=3.3cm]
      (gt3) at (10.65,6.20) {\textbf{\footnotesize Mutation Construction}\\[2pt]
      {\scriptsize frozen catalog; 8 operators (+1 N/A)}};
\node[draw=black, line width=1.0pt, rounded corners=3pt, fill=white,
      minimum width=3.55cm, minimum height=2.15cm, align=center, text width=3.3cm]
      (gt4) at (14.55,6.20) {\textbf{\footnotesize Independent\\Oracle Validation}\\[2pt]
      {\scriptsize source-level oracle + ASM cross-check}};
\draw[->, line width=1.4pt] (4.63,6.20) -- (4.97,6.20);
\draw[->, line width=1.4pt] (8.53,6.20) -- (8.87,6.20);
\draw[->, line width=1.4pt] (12.43,6.20) -- (12.77,6.20);

\fill[toollane, rounded corners=4pt] (0.15,0.15) rectangle (17.25,4.10);

\node[draw=black, line width=1.0pt, rounded corners=3pt, fill=white,
      minimum width=4.90cm, minimum height=1.5cm, align=center, text width=4.65cm]
      (t1) at (3.20,2.30) {\textbf{\footnotesize Tool Execution}\\[2pt]
      {\scriptsize ArchUnit: 27-configuration grid; jQAssistant: C2 + C3-S}};
\node[draw=black, line width=1.0pt, rounded corners=3pt, fill=white,
      minimum width=4.90cm, minimum height=1.5cm, align=center, text width=4.65cm]
      (t2) at (8.70,2.30) {\textbf{\footnotesize Finding Attribution}\\[2pt]
      {\scriptsize per-finding adjudication (AC-1 / AC-2)}};
\node[draw=black, line width=1.0pt, rounded corners=3pt, fill=white,
      minimum width=4.90cm, minimum height=1.5cm, align=center, text width=4.65cm]
      (t3) at (14.20,2.30) {\textbf{\footnotesize Statistical Analysis}\\[2pt]
      {\scriptsize exact paired tests; $\kappa$; cluster bootstrap}};
\draw[->, line width=1.4pt] (5.65,2.30) -- (6.25,2.30);
\draw[->, line width=1.4pt] (11.15,2.30) -- (11.75,2.30);

\draw[->, line width=1.2pt, ambergreen] (3.00,5.125) -- (3.00,3.05);
\node[align=left, font=\scriptsize, text=ambergreen, anchor=west] at (3.30,3.55)
      {rule sets derived from\\the manifests (C2)};

\draw[->, line width=1.2pt, ambergreen] (14.55,5.125) -- (14.55,3.75) -- (10.60,3.75) -- (10.60,3.05);
\node[align=left, font=\scriptsize, text=ambergreen, anchor=north west] at (10.85,3.62)
      {oracle verdicts (proven violations)};

\draw[->, line width=1.2pt, violred, dashed] (8.90,3.05) -- (8.90,4.46);
\node[circle, draw=violred, fill=white, line width=1.1pt, inner sep=0.6pt,
      font=\footnotesize\bfseries, text=violred] at (8.90,4.68) {$\times$};
\node[align=left, font=\scriptsize, text=violred, anchor=east] at (8.55,4.50)
      {FORBIDDEN: tool findings must not\\feed back into ground truth};

\draw[->, line width=1.2pt, ambergreen] (4.35,1.08) -- (5.05,1.08);
\node[anchor=west, font=\scriptsize] at (5.15,1.08) {declared coupling (exactly two)};
\draw[->, line width=1.2pt, violred, dashed] (10.20,1.08) -- (10.90,1.08);
\node[circle, draw=violred, fill=white, line width=0.9pt, inner sep=0.3pt,
      font=\scriptsize\bfseries, text=violred] at (11.16,1.08) {$\times$};
\node[anchor=west, font=\scriptsize] at (11.44,1.08) {forbidden direction};

\node[anchor=west, font=\footnotesize\bfseries, text=ambaccent] at (0.45,0.48) {TOOL-EVALUATION PATH};
\node[anchor=west, font=\scriptsize, text=panelgray] at (5.55,0.48) {consumes recorded outputs from the ground-truth path};

\end{tikzpicture}%
}
\caption{Two-path study design and declared coupling points. The ground-truth path (upper band) is constructed and validated independently of the tool-evaluation path (lower band): architecture contracts and baseline dispositions are frozen first, mutants are constructed under the frozen operator catalog, and every mutant is proven by a source-level oracle with an independent bytecode-level (ASM) cross-check before any tool runs. The tool-evaluation path consumes recorded outputs of the ground-truth path. The two paths are coupled at exactly two declared points (green, solid arrows): rule sets are derived from the recorded manifests (the reference configuration C2), and oracle verdicts flow into the adjudication of every reported finding. No information flows from the tools back into the ground truth: the feedback direction (red, dashed, crossed at the band boundary) is forbidden---tool output never serves as its own reference.}
\label{fig:pipeline}
\end{figure}

This section states what is asked and how the study is designed to answer it: the research questions, the validation objectives the instrument must satisfy before any question can be answered, the evidence levels at which the corpus supports claims, and the overall design logic that separates the ground-truth construction from the tool evaluation. The methodology that implements this design is the subject of Section~\ref{sec:validation}; the experimental setup of Section~\ref{sec:setup} completes the description. Figure~\ref{fig:pipeline} gives the overview: the ground-truth path (upper band) is constructed and validated independently of the tool-evaluation path (lower band), and each stage consumes only the recorded outputs of the previous one.

\subsection{Research questions}\label{ssec:rqs}

\begin{description}[leftmargin=1.9em, itemsep=3pt]
\item[RQ1 (construction and transfer).] Can controlled, reproducible architectural violations be constructed as an evaluation corpus and validated by a tool-independent, contract-relative oracle against explicit, system-specific architecture contracts---and does the protocol transfer to real systems with documented architectures, at which evidence levels and with what recorded adaptation?
\item[RQ2 (configuration and rule-family sensitivity).] To what extent is mutant detection dependent on the tool configuration and on the composition of rule families, under a fixed ground truth---and which of these dependencies are statistically distinguishable at the corpus sizes the study supports?
\item[RQ3 (engine transfer, agreement, and rule semantics).] To what extent are the evaluation results preserved when the rules are ported to a second engine---and what is the role of the engines' rule \emph{semantics}, in particular for the detection of modular cycles, in verdict agreement and finding attribution? The comparison is reported as three distinguishable experiments (native output of each engine; and a common, contract-specified semantics evaluated against both engines' recorded outputs), and the retrospective character and asymmetry of the third are declared wherever its quantities appear.
\item[RQ4 (reliability and false-positive behavior).] Do the evaluated instruments report violations on structures that the contracts \emph{permit}---and what are the reliability statistics of the whole record (agreement decompositions, $\kappa$, exact paired tests with multiplicity control, cluster-aware sensitivity, detection estimands), stated at their units and with their inferential limits?
\item[RQ5 (exploratory complement).] What directional changes are recorded in the operational test-preparation burden indicators when specific reverse-edge violations are introduced under the fixed evaluation protocol?
\end{description}

Three mapping decisions fix the evidence boundaries. First, the detection anchors belong to RQ2, not RQ1: the 86/86 reference ceiling and the 0/86 generic collapse are the two ends of the sensitivity analysis (Section~\ref{ssec:sensitivity}), while RQ1's evidence is the construction record and the corpus accounting (Section~\ref{ssec:construction}). Second, RQ3 is deliberately double-barreled---agreement \emph{and} semantics---because where the engines' operational rule semantics diverge (the Cycles family), the verdicts diverge with them, cell for cell. Third, RQ5 is exploratory by design and last in evidential weight: it asks about operational indicators under a fixed protocol, never about testability as an attribute, and is answered in Appendix~B of the supplementary material under three standing constraints (all nine measured variants realize one operator family; two of the three systems are synthetic; the target-side values are largely protocol- and baseline-determined). Oracle verification is not a research question: it is a validity precondition of the instrument, reported as such (Section~\ref{ssec:vo}).

\subsection{Validation objectives}\label{ssec:vo}

Before any question can be answered, the instrument itself must hold. Two validation objectives, referenced wherever they matter:

\begin{description}[leftmargin=1.9em, itemsep=3pt]
\item[VO1 (oracle provability).] Every injected mutant is validated by the source-level oracle as a provable breach of a documented contract, with the violated rule and the offending dependency recorded per mutant (52/52 in the frozen core; 34/34 on the expansion grid). An independent bytecode-level extraction (ASM) re-derives the dependency structure of every frozen-core mutant from compiled classes and agrees with every recorded frozen-core verdict (52/52; S6); the expansion grid's 34/34 agreement is a design-level consistency record rather than an executed extraction (S13). The unit of this agreement is the per-mutant verdict comparison; it is strictly separate from the cross-engine agreement reported under RQ3.
\item[VO2 (determinism, reproducibility, integrity).] Pinned toolchains; repeated-run byte-identity of the measurement instrumentation; integrity sweeps over the frozen corpus (zero new losses in every recorded sweep); and the independence property that the oracle shares no code with either evaluated tool.
\end{description}

VO1 and VO2 are properties of the instrument, not findings of the study. The ordering is the study's central methodological commitment: the instrument is validated first, tools are evaluated on it afterwards, and consequences are examined separately at the end.

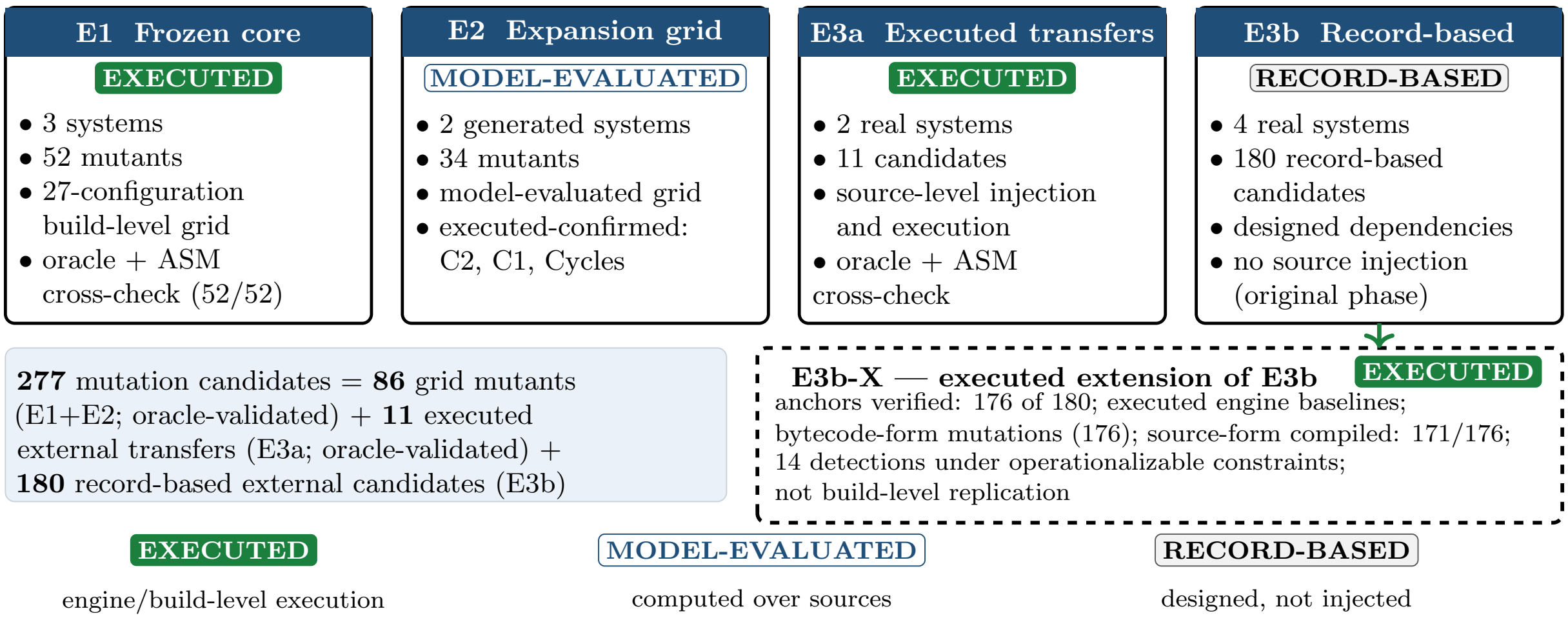
\begin{figure}[t]
\centering
\resizebox{\textwidth}{!}{%
\begin{tikzpicture}[x=1cm,y=1cm]
\hyphenpenalty=10000\exhyphenpenalty=10000


\draw[rounded corners=3pt, fill=white, draw=black, line width=1.0pt] (0.375,2.52) rectangle (4.525,6.10);
\node[fill=ambaccent, text=white, font=\footnotesize\bfseries, minimum width=4.15cm, minimum height=0.55cm, anchor=north] at (2.45,6.10) {E1\; Frozen core};
\node[font=\scriptsize\bfseries, text=white, fill=ambergreen, rounded corners=2pt, inner sep=2.4pt] at (2.45,5.30) {EXECUTED};
\node[align=left, font=\footnotesize, anchor=north, text width=3.85cm] at (2.45,5.03)
      {$\bullet$ 3 systems\\
       $\bullet$ 52 mutants\\
       $\bullet$ 27-configuration\\
       \phantom{$\bullet$} build-level grid\\
       $\bullet$ oracle $+$ ASM\\
       \phantom{$\bullet$} cross-check (52/52)};

\draw[rounded corners=3pt, fill=white, draw=black, line width=1.0pt] (4.875,2.52) rectangle (9.025,6.10);
\node[fill=ambaccent, text=white, font=\footnotesize\bfseries, minimum width=4.15cm, minimum height=0.55cm, anchor=north] at (6.95,6.10) {E2\; Expansion grid};
\node[font=\scriptsize\bfseries, text=ambaccent, draw=ambaccent, rounded corners=2pt, inner sep=1.6pt] at (6.95,5.30) {MODEL-EVALUATED};
\node[align=left, font=\footnotesize, anchor=north, text width=3.85cm] at (6.95,5.03)
      {$\bullet$ 2 generated systems\\
       $\bullet$ 34 mutants\\
       $\bullet$ model-evaluated grid\\
       $\bullet$ executed-confirmed:\\
       \phantom{$\bullet$} C2, C1, Cycles};

\draw[rounded corners=3pt, fill=white, draw=black, line width=1.0pt] (9.375,2.52) rectangle (13.525,6.10);
\node[fill=ambaccent, text=white, font=\footnotesize\bfseries, minimum width=4.15cm, minimum height=0.55cm, anchor=north] at (11.45,6.10) {E3a\; Executed transfers};
\node[font=\scriptsize\bfseries, text=white, fill=ambergreen, rounded corners=2pt, inner sep=2.4pt] at (11.45,5.30) {EXECUTED};
\node[align=left, font=\footnotesize, anchor=north, text width=3.85cm] at (11.45,5.03)
      {$\bullet$ 2 real systems\\
       $\bullet$ 11 candidates\\
       $\bullet$ source-level injection\\
       \phantom{$\bullet$} and execution\\
       $\bullet$ oracle $+$ ASM cross-check};

\draw[rounded corners=3pt, fill=white, draw=black, line width=1.0pt] (13.875,2.52) rectangle (18.025,6.10);
\node[fill=ambaccent, text=white, font=\footnotesize\bfseries, minimum width=4.15cm, minimum height=0.55cm, anchor=north] at (15.95,6.10) {E3b\; Record-based};
\node[font=\scriptsize\bfseries, text=black, fill=grayfill, draw=panelgray, rounded corners=2pt, inner sep=1.6pt] at (15.95,5.30) {RECORD-BASED};
\node[align=left, font=\footnotesize, anchor=north, text width=3.85cm] at (15.95,5.03)
      {$\bullet$ 4 real systems\\
       $\bullet$ 180 record-based\\
       \phantom{$\bullet$} candidates\\
       $\bullet$ designed dependencies\\
       $\bullet$ no source injection\\
       \phantom{$\bullet$} (original phase)};

\draw[rounded corners=3pt, fill=white, draw=black, line width=1.2pt, dashed] (8.90,0.26) rectangle (18.025,2.24);
\node[anchor=north west, font=\footnotesize\bfseries] at (9.15,2.16) {E3b-X --- executed extension of E3b};
\node[anchor=north east, font=\scriptsize\bfseries, text=white, fill=ambergreen, rounded corners=2pt, inner sep=2.4pt] at (17.80,2.16) {EXECUTED};
\node[align=left, font=\scriptsize, anchor=north west, inner sep=0pt] at (9.09,1.74)
      {anchors verified: 176 of 180; executed engine baselines;};
\node[align=left, font=\scriptsize, anchor=north west, inner sep=0pt] at (9.09,1.40)
      {bytecode-form mutations (176); source-form compiled: 171/176;};
\node[align=left, font=\scriptsize, anchor=north west, inner sep=0pt] at (9.09,1.06)
      {14 detections under operationalizable constraints;};
\node[align=left, font=\scriptsize, anchor=north west, inner sep=0pt] at (9.09,0.72)
      {not build-level replication};
\draw[->, line width=1.4pt, ambergreen] (15.95,2.52) -- (15.95,2.24);

\draw[rounded corners=3pt, fill=gtlane, draw=rulegray] (0.375,0.50) rectangle (8.55,2.24);
\node[align=left, font=\footnotesize, anchor=north, text width=7.9cm] at (4.46,2.12)
      {\textbf{277} mutation candidates $=$ \textbf{86} grid mutants\\
      (E1$+$E2; oracle-validated) $+$ \textbf{11} executed\\
      external transfers (E3a; oracle-validated) $+$\\
      \textbf{180} record-based external candidates (E3b)};

\node[anchor=center, font=\scriptsize\bfseries, text=white, fill=ambergreen, rounded corners=2pt, inner sep=2.4pt] at (2.85,-0.05) {EXECUTED};
\node[anchor=north, font=\scriptsize] at (2.85,-0.36) {engine/build-level execution};
\node[anchor=center, font=\scriptsize\bfseries, text=ambaccent, draw=ambaccent, rounded corners=2pt, inner sep=2.4pt] at (8.95,-0.05) {MODEL-EVALUATED};
\node[anchor=north, font=\scriptsize] at (8.95,-0.36) {computed over sources};
\node[anchor=center, font=\scriptsize\bfseries, text=black, fill=grayfill, draw=panelgray, rounded corners=2pt, inner sep=2.4pt] at (14.90,-0.05) {RECORD-BASED};
\node[anchor=north, font=\scriptsize] at (14.90,-0.36) {designed, not injected};

\end{tikzpicture}%
}
\caption{The evidence architecture of the corpus: four corpus evidence strata and the executed E3b-X extension. Only E1 carries build-level executed replication; E2's grid is model-evaluated and executed-confirmed (C2, C1, Cycles); E3a candidates are source-injected and executed; E3b candidates are record-based. E3b-X extends E3b by executed anchor verification, executed baselines, and bytecode- and source-form mutations---it is not a fifth evidence stratum, does not convert the E3b records into build-level replication, and the paper's build-level claims rest on E1 only. Strata are reported separately wherever their quantities appear (Section~\ref{ssec:construction}).}
\label{fig:levels}
\end{figure}

\subsection{Evidence levels}\label{ssec:logic}

The corpus spans eleven systems, and its evidence is not uniform---so the study declares the levels rather than averaging over them. The corpus has three evidence levels, with E3 divided into two sublevels (E3a and E3b)---four corpus evidence strata in total; each definition states the system type, the candidate count, the nature of the evidence, and the claim limit:

\textbf{E1 (frozen core, executed).} Systems: three (layered-bank, hexagonal-orders, spring-petclinic) with complete source corpora. Candidates: 52 mutants. Evidence: build-level execution of the full configuration grid, oracle validation, the ASM cross-check over every verdict, and the per-rule traceability runs. Claim limit: all build-level claims of the paper rest here.

\textbf{E2 (expansion grid).} Systems: two generated systems in architecture styles the original corpus lacked (event-driven pub/sub; package-by-feature modular monolith). Candidates: 34 mutants. Evidence: complete source corpora; validation from source; the module-graph cycle structure computed (Tarjan); grid outcomes are model-evaluated records under the frozen expansion protocol, executed-confirmed at C2, C1, and the Cycles family by the final revision's re-run. Claim limit: protocol and semantics claims only; the systems are generated, so E2 carries no realism weight.

\textbf{E3a (executed external transfers).} Systems: two real systems with documented architectures (OpenMRS, Apache Syncope) at pinned versions. Candidates: 11. Evidence: documentation-derived contracts mapped to packages; mutants injected at source level and executed at build level under the ArchUnit reference configuration and the ASM cross-check; every pre-existing oracle-side finding dispositioned; detection under the three-outcome criterion with a source-class attribution rule. Claim limit: executed transfer of the protocol, not build replication of the grid.

\textbf{E3b (record-based external violation candidates).} Systems: four further real systems (Keycloak, Axon Framework, Jenkins, Hibernate ORM) at pinned versions. Candidates: 180. Evidence: proposed violating dependencies between real classes---not source-level mutations injected and compiled in the original transfer phase---whose original outcomes are evaluated by differential attribution against each engine's recorded baseline; a separate executed extension (E3b-X; Section~\ref{ssec:construction}) then verified 176 of the 180 candidate class anchors, executed bytecode-form mutations for the reproducible anchors, and compiled genuine source-level mutations for 171 of them. Claim limit: record-based evidence only. The executed checks strengthen the evidence about anchors and operationalizable rules; they do not convert the E3b transfer records into build-level replication, because the source-form layer is targeted single-file compilation against each module's resolved classpath---not a per-candidate module rebuild---and no full-project build is claimed. The paper's terminology keeps executed, source-mutated candidates apart from record-based ones, and no claim below treats E3b as executed build-level replication.

Figure~\ref{fig:levels} summarizes the four corpus evidence strata and the executed E3b-X extension; the totals strip records the corpus accounting. The definitions
above remain the canonical ones.

The design separates four kinds of evidential claim---detection, oracle verification, sensitivity, and quality impact---and no table cell, figure axis, or claim sentence mixes quantities from two kinds or two evidence levels without saying so. Detection statements never borrow impact evidence; the cross-engine agreement of RQ3 is never mixed with the oracle verification of VO1; and E3 quantities are always labeled E3. Every count in the paper is stated at one of the units of Table~\ref{tab:units}, and every claim is licensed by its unit. Executions are protocol cells, never observations: the study reports 2{,}040 protocol cells across its evaluation phases, comprising tool executions, recorded slot evaluations, and control evaluations; they are not 2{,}040 equivalent tool runs, no statistical statement anywhere in the paper treats them as independent observations, and the E2 cells are model-evaluated records, executed-confirmed at the reference, generic, and cycle configurations. Table~\ref{tab:accounting-exec} provides the full breakdown.


\section{Methodology}\label{sec:validation}

The methodology implements the design of Section~\ref{sec:design} and separates five stages: mutation validation, tool reporting, finding classification, finding attribution, and mutation detection. A mutant counts as detected only when a reported finding is valid and attributable to the injected violation under a stated criterion. Figure~\ref{fig:pipeline} (Section~\ref{sec:design}) summarizes the pipeline that fixes this chain; the subsections below define each stage and the units at which every later number lives.

Because the paper's questions concern three different kinds of assurance, the methodology separates them explicitly, and every results subsection states which of the three it is about:

\textbf{(C1) Violation validity.} A mutation is a genuine breach of a documented architecture contract, established by the source-level oracle (source extraction $+$ contract evaluation) and confirmed by an independent bytecode-level re-derivation (ASM)---never by tool output. Answers: \emph{was a real violation created?} (Sections~\ref{ssec:oracle},~\ref{ssec:crosscheck}.)

\textbf{(C2) Tool-independent structural evidence.} The evidence that a breach exists comes from extraction paths that share no code with the evaluated engines---a source-level oracle, a bytecode-level cross-check, and pre-injection baseline verification. Answers: \emph{is the evidence independent of the tools under evaluation?} (Sections~\ref{ssec:oracle},~\ref{ssec:crosscheck},~\ref{ssec:baseline}.)

\textbf{(C3) Finding attribution.} A tool finding counts as detecting a mutant only if it is adjudicated valid and attributable to the injected breach, under a stated convention (AC-1/AC-2) and, on the external systems, a source-class attribution rule with pre-existing findings formally dispositioned. Answers: \emph{did the tool detect \emph{that} violation---or produce output that is incidental or pre-existing?} (Sections~\ref{ssec:criteria},~\ref{ssec:baseline},~\ref{ssec:adjudication}.)

\subsection{Corpus and architecture contracts}\label{ssec:corpus}

The corpus contains eleven systems at the three evidence levels of Section~\ref{ssec:logic} (Table~\ref{tab:systems}). For every system, the architecture contract is fixed in a manifest that defines the architectural units, the permitted dependency directions, and the module boundaries. Contract provenance differs by system group, and Table~\ref{tab:systemschar} records, per system, where the contract comes from and how independent it is of the structure it evaluates. The generated systems carry the design contract they were built to; the spring-petclinic manifest is researcher-derived from the observed package structure at the pinned head, so contract and evaluated structure share a source---a standing circularity bounded in Section~\ref{sec:threats}; the six external manifests are documentation-derived and mapped to packages, with the derived rules, the mapping to the manifest rule identifiers, and every disposition recorded in the qualification records. For Syncope, baseline qualification recorded a \emph{boundary mapped differently} disposition---an initial manifest boundary corrected against the measured package structure before injection---so structure-informed correction is part of the recorded process there, not a hidden step. A pre-registered \emph{Independent Architecture Contract Validation} study (two documentation-first, manifest-blind assessors per project; Section~\ref{sec:threats}) is designed to bound these provenance limits; it has not been executed, and nothing in this paper cites it as completed or as validating the contracts.

Before any mutant was injected, each baseline was verified not to violate the selected constraints---a system whose baseline already violates a constraint is not a valid injection target for that constraint. For the external systems this baseline qualification surfaced and dispositioned pre-existing findings (Sections~\ref{ssec:baseline} and~\ref{ssec:construction}).

\subsection{The frozen operator catalog}\label{ssec:catalog}

Table~\ref{tab:operators} presents the frozen catalog: eight operators in five violation families. The catalog also contains a ninth designed operator, MOD-02, which is recorded as not applicable in every corpus system; its recorded justification, together with the full operator-by-system applicability matrix, is published in the supplementary package (S2). The catalog yields its mutants through the applicability rules recorded in that matrix; no mutant enters the corpus on the strength of an assertion, and the corpus size---277 mutation candidates across the eleven systems at their evidence levels---is an outcome of those rules, never a target.

Two classifications coexist and are kept strictly apart: the \emph{catalog} classification names five violation families (Table~\ref{tab:operators}), and the \emph{ablation} classification of Section~\ref{ssec:ablation} uses four analysis families, defined where it is used. Every catalog statement is phrased in the five-family classification, every ablation statement in the four-family classification, and the two are never mixed in one table or sentence.

\begin{table}[htbp]
\centering
\caption{The frozen operator catalog: five violation families, eight operators generating the corpus (catalog classification). MOD-02 is recorded as not applicable in every corpus system (justification and applicability matrix in S2).}
\label{tab:operators}
\footnotesize
\begin{tabularx}{\textwidth}{@{}l l Y@{}}
\toprule
\textbf{Operator} & \textbf{Family (catalog)} & \textbf{Violation realized} \\
\midrule
LYR-01 & Layering & Dependency in a direction not permitted between architectural layers. \\
LYR-02 & Layering & Dependency that bypasses the intermediate architectural layer. \\
DEP-01 & Cyclic dependencies & Edge closing a cycle in package dependencies (reverse edge). \\
DEP-02 & Cyclic dependencies & Indirect dependency cycle via an intermediary type. \\
DEP-03 & Cross-module & Dependency violating a module boundary. \\
MOD-01 & Encapsulation & Unauthorized access to a module's internal implementation. \\
MOD-02 & Encapsulation & Recorded as not applicable in every corpus system (S2). \\
MOD-03 & Encapsulation & Bypass of a modular boundary (direct use of internals across modules). \\
DIP-01 & Dependency inversion & Direct dependency of the domain layer on infrastructure details. \\
\bottomrule
\end{tabularx}
\end{table}

\subsection{Operator design and the acceptance criterion}\label{ssec:opdesign}

The mutation operators are source-level transformations whose intended results must satisfy three acceptance conditions:
\begin{itemize}[leftmargin=1.4em]
\item be tool-measurable---compile at bytecode level;
\item be structurally contained---the violating dependency or access is a localized edit at one location, and no pre-existing declaration is removed or altered;
\item constitute a provable violation of the system's architecture contract.
\end{itemize}
The catalog was frozen before the evaluation phases; no operator was added or changed afterwards. Applicability is disciplined: an operator that cannot be realized as a valid, compilable, provable violation in a system is recorded as not applicable with a documented justification, never as a detection failure.

One boundary of the acceptance criterion matters for the accounting: oracle admission and tool measurability are separate gates. The oracle validates a candidate at source level, so a candidate that provably breaches the contract is \emph{validated} even if it fails to compile at bytecode level; such a candidate would be recorded as validated-but-unmeasurable, counted neither as detected nor as missed, and excluded from every detection denominator. No such case occurred: all 277 candidates are recorded as measurable---the 97 oracle-validated ones at bytecode level, the 180 record-based ones as designed dependencies with baseline-clean source classes---so every candidate enters a detection denominator at its evidence level. One evaluability property must not be confused with another: the record-based candidates are evaluable at the E3b level, where outcomes come from differential attribution against recorded baselines, whereas the E3b-X extension's non-evaluability verdicts---143 of the 157 valid anchors---concern a different question, namely whether a rule operationalizable from the recorded semantics covers the module pair under executed evaluation (Section~\ref{ssec:construction}).

Acceptance is stated at the level the records support. Behavioral equivalence is not separately re-verified per corpus mutant: acceptance comprises successful compilation, the additive single-location containment of the edit, and the oracle proof, and the claim space of the paper is bounded accordingly (Section~\ref{sec:threats}). The recorded behavior-preservation taxonomy is nevertheless explicit and is published per mutant with the validation table (S1, S13): the M1 form is recorded \textbf{BC-1}---structurally non-interfering in executable code, an additive probe-field declaration that modifies no executable statement, with runtime behavioral equivalence not independently tested---for seven of the eight operators, while the M2 form of MOD-03 is recorded \textbf{BC-3} (insufficient evidence) because its runtime behavioral equivalence was not examined; behavioral equivalence is therefore never claimed for the M2 form. The impact stratum, in contrast, carries its own fixed-suite behavioral control (AT1, Section~B.2 of the supplementary material) for the nine variants it measures.

\subsection{The source-level oracle and its independence}\label{ssec:oracle}\label{ssec:oracledesign}

The central methodological device is that ground truth is established \emph{before and independently of} the evaluated tools. For each mutant, the oracle re-derives the implemented dependency structure with a dedicated extractor (source parsing), applies the system's architecture contract, and records whether the mutant is a provable violation and of which rule, with the proof location---the violated rule and the offending dependency---recorded per mutant. The validation is mechanical: no mutant enters the evaluation on the strength of a human assertion. Across the corpus, all 52 frozen-core mutants and all 34 expansion-grid mutants were validated as provable violations (52/52 and 34/34; per-mutant validation tables in S1 and S13), and the external systems add 191 external candidates under their documentation-derived contracts (S9, S13), at the E3 evidence level: the 11 executed external transfers are oracle-validated in the same source-level sense, while the 180 E3b candidates are designed dependencies whose recorded status is record-based (the executed anchor verification and mutation extension of Section~\ref{ssec:construction} establishes what they contain).

What ``independent'' does and does not mean: independence is used in a bounded sense, at three levels that this paper keeps explicit and separate. \emph{Implementation independence}---the oracle shares no code with ArchUnit or jQAssistant. \emph{Extraction independence}---the oracle's source-level parsing is a different extraction technology from the engines' bytecode-based analyses, and the ASM path supplies a second, bytecode-level extraction. \emph{Architecture-contract provenance}---the oracle is tool-independent but \emph{contract-relative}: it proves breaches of each system's documented contract, and the provenance and independence of that contract vary by system (designed contracts for the generated systems; researcher-derived for spring-petclinic; documentation-derived and mapped to packages for the six external systems; Table~\ref{tab:systemschar}). Implementation independence of the oracle must therefore never be read as full independence of the architecture contract from the structure it evaluates.

\subsection{The ASM cross-check and the agreement quantities}\label{ssec:crosscheck}

Because the oracle relies on one extraction technology, a second, bytecode-level path (ASM 9.11) independently re-derives the dependency structure from compiled classes and re-evaluates every recorded verdict of the frozen core; on the frozen core this cross-check is executed over all 52 per-mutant verdict comparisons and every one agrees (52/52; S6). The expansion grid's corresponding 34/34 value (S13) is a design-level consistency record---no separate ASM extraction was executed for the expansion corpus---and the package's provenance matrix states this distinction explicitly.\footnote{Four agreement families appear in this paper and measure different things. \emph{52/52 and 34/34} are the agreements between the source-level oracle and the bytecode-level ASM extraction on per-mutant ground-truth verdicts---validation properties (VO1), unit: verdict comparison. \emph{Verdict agreement 190/229 (82.97\%)} is the agreement between the two evaluated engines on the frozen core's 229 comparable mutant--configuration slots under the contract-specified modular-cycle semantics---an RQ3 result, unit: comparison slot, decomposed into joint detection (112) and joint miss (78), with 39 disagreements; the native record's 229/229 is reported alongside it (Section~\ref{ssec:engine}). \emph{AC-1 (53/680) and AC-2 (105/680)} are the two adjudication conventions of the finding-validity analysis over the ArchUnit 680-finding comparison set---unit: finding (Section~\ref{ssec:adjudication}). The families are never summed, averaged, or compared with one another.}

The cross-check requires an expected edge identity (source, target, kind) to compare against its own extraction. That identity is fixed at construction time---each mutation operator specifies the dependency edge it injects, and the per-mutant validation table records the offending dependency as injected---so the expected edge originates in the construction record, not in the output of the source extractor. The ASM path then performs its own bytecode-level extraction over the compiled classes and re-evaluates each recorded verdict against that extraction. The cross-check is therefore \emph{extraction}-independent, with one shared, construction-recorded input: the expected-edge identity itself. What the agreements establish is that the two extraction technologies agree on every recorded verdict, given the recorded edge; they do not independently re-derive the injected-edge identity, whose origin remains the construction step, and the reading is bounded accordingly.

Where the source-level extractor has known parse limitations, they are recorded rather than hidden: the external systems' parse records list every unparseable file (13 on Syncope, 16 on OpenMRS; S9), and the ASM path covers the compiled scope. Mutants that did not compile at bytecode level would be recorded as unmeasurable rather than dropped; no such case occurred, which is what makes the detection results of Section~\ref{ssec:sensitivity} well-defined at their stated denominators.

\subsection{The modular-cycle semantics and its authority}\label{ssec:cyclesemantics}

Because the study's central empirical finding lives in the Cycles family, the semantics under which a cycle counts as a violation are fixed here, once, and every cycle statement in the paper is made under them. The \emph{final modular-cycle semantics} define the unit graph as the system's \emph{module dependency graph}---modules are the module package prefixes of the system's manifest, edges are dependencies between \emph{different} modules only---and a Cycles-family violation is a strongly connected component of at least two modules in that graph, with findings attributed to \emph{every class of every participating module}. The module graphs and their strongly connected components are computed from the corpus source with Tarjan's algorithm, recorded per system, and are engine-independent.

The authority for this definition is the architecture contract itself---the module dependency graph declared in each system's manifest---together with the oracle's per-mutant co-violation records, which prove that an injected edge closes a module cycle exactly when it participates in such a component. The first engine's harness rule (\texttt{PackageCycleRule}) is the \emph{measurement instrument} that implements this contract definition; it is not the definition's authority, and the paper keeps the two roles apart.

The comparison that follows (Section~\ref{ssec:engine}) is therefore structured as three distinguishable experiments: the first engine's native execution under its contract-implementing rule; the second engine's native, as-recorded output under its own package-level cycle construct; and a common, contract-specified modular-cycle reading evaluated against \emph{both} engines' recorded outputs symmetrically---in the third, each engine's native cycle findings are checked against the contract module graph, so the second engine is not judged by the first engine's implementation. Two boundaries are declared wherever the comparison appears: the third experiment is retrospective (at the original runs the second engine was not re-executed; the audit re-execution under the delivered rules is reported as a fourth step, and the SCC-closure execution as a fifth step, in Section~\ref{ssec:engine}; S18 and the SCC stratum record), and one asymmetry is inherent---the first engine's rule \emph{was} an implementation of the contract definition, the second engine's was not---so the divergence conclusions are bounded to the two recorded implementations. Under these semantics the corpus's cycle structure is recorded, not assumed: the frozen core's 4{,}284 recorded cycle findings---aggregated across all grid configurations, to be distinguished from the 800-finding reference-configuration (C2) inventory used for attribution analysis in Section~\ref{ssec:controls}---census as 3{,}808 two-module and 476 three-module strongly connected components; the 476 sit on exactly four states whose mutations close an \texttt{application}$\rightarrow$\texttt{domain}$\rightarrow$\texttt{shared}$\rightarrow$\texttt{application} cycle (census recomputed over the full finding dump; S18). The expansion systems contribute seven two-module, three three-module, and one four-module cycles (S13).

The definition matters because \emph{cycle detection is not equivalent to architectural violation detection}. A cycle in a package- or class-level dependency graph is a structural fact; whether it violates the contract depends on the graph the rule reads (module graph vs.\ package graph), the level at which components are counted (SCC size thresholds), the scope of the edges (cross-module only or all), and the attribution of findings. Section~\ref{ssec:engine} shows that the second engine's ported cycle rules, whose recorded output attributes to small single-module subsets of classes (a per-path, package-level construct), do not implement the final modular-cycle semantics---and that this single semantic divergence produces every one of the 39 frozen-core cross-engine disagreements, a finding-level precision of 0.060 for the family, and false positives on 32 of 40 permitted intra-module-cycle controls (Section~\ref{ssec:controls}). The sweep of the SCC-size threshold (minimum two, three, or four modules) completes the picture: detection of the 48 cycle-family members falls to 4 at threshold three and to 1 at threshold four (S15).

\subsection{Detection criteria and mutation-detection rates}\label{ssec:criteria}

Because the study's purpose is to evaluate detection of \emph{proven} violations rather than to count tool output, every detection statement is made under one of two explicitly named criteria, and the two are never blended:

\begin{itemize}[leftmargin=1.4em]
\item \textbf{Raw finding detection.} A run \emph{raw-detects} a mutant when its findings count for that mutant is positive. This is the criterion of the configuration grid (Section~\ref{ssec:sensitivity}): it asks only whether the tool produced output at the mutant, and it is silent about the output's validity, attribution, or relevance to the injected breach.
\item \textbf{Validated mutation detection.} A mutant is \emph{validly detected} when at least one reported finding is adjudicated valid and attributable to the injected violation, under a stated adjudication convention (AC-1 strict or AC-2 post-adjudication; Section~\ref{ssec:adjudication}), and under the finding classes of Table~\ref{tab:findingclasses}. A finding attributed to the wrong rule, unrelated to the injected edge, or merely evidencing a secondary consequence does not by itself establish valid detection.
\end{itemize}

Any adjudication decision requires three concepts to be kept strictly separate, because a single injected edge can instantiate all three at once: (1)~the \emph{mutation-operator family}---the catalog family of the change that was injected; (2)~the \emph{directly violated constraint family}---the family of the contract rule that the injected edge breaches directly; and (3)~the \emph{secondary structural consequence}---what the breach induces additionally (for example, the dependency cycle closed by the injected reverse edge). A DEP-01 reverse edge illustrates all three: it is injected by a Cycles-family operator, directly breaches a Layering direction rule in a layered system, and also closes a module cycle---one edge, three families. Every adjudication decision must say which of the three it is about, and Table~\ref{tab:findingclasses} states, in decision-table form, how a reported finding is classified under these concepts and what each class counts toward. The table restates the frozen adjudication conventions explicitly; it introduces no new criterion, and no criterion was changed after the results were observed.

\begin{table}[htbp]
\centering
\caption{Finding-classification decision table, restating the frozen adjudication conventions in explicit form. A finding of a family other than the directly violated family can count toward any-valid detection (as Secondary-valid), never toward primary detection; a merely consequentially related finding counts toward neither; and the strict convention (AC-1) rejects exactly the Secondary-valid class that the post-adjudication convention (AC-2) accepts.}
\label{tab:findingclasses}
\footnotesize
\begin{tabularx}{\textwidth}{@{}>{\raggedright\arraybackslash}p{3.1cm} Y c c c c@{}}
\toprule
\textbf{Finding class} & \textbf{Relation to the injected breach} & \textbf{AC-1} & \textbf{AC-2} & \textbf{Primary} & \textbf{Any-valid} \\
\midrule
Primary-valid & The finding's own evidence directly exhibits the breach of the directly violated constraint (the injected edge itself), attributed to the directly violated family. & Yes & Yes & Yes & Yes \\
Secondary-valid & The finding is attributed to a different family, but its evidence chain directly confirms the injected edge (e.g., a cycle path whose rendered path includes the injected edge). & -- & Yes & -- & Yes \\
Secondary-consequential, unproven & The finding only evidences a structural consequence of the breach (e.g., a reported cycle) without the injected edge in its evidence chain. & -- & No & -- & No \\
Unrelated & No recorded connection between the finding and the injected mutation. & -- & No & -- & No \\
Rule mismatch & The finding is attributed to a rule whose violation is not established for that mutant. & -- & No & -- & No \\
\bottomrule
\end{tabularx}
\end{table}

Two mutant-level rates are defined over the validated criterion, both parameterized by the adjudication convention in force: the \emph{primary mutation-detection rate} is the proportion of measurable mutants with at least one finding valid under the convention that is attributed to the mutant's directly violated constraint family, and the \emph{any-valid mutation-detection rate} is the proportion with at least one valid finding of any family. Under AC-1 a Secondary-valid finding is rejected, so any-valid detection reduces to the primary rate; under AC-2 the two come apart exactly where a tool's only findings for a mutant are secondary. Three reporting rules follow. First, grid counts are labeled as raw finding detection; adjudicated quantities are labeled at the finding level; and no mutant-level validated rate is ever quoted by re-labeling a finding-level fraction. Second, for the reference configuration C2 as executed by ArchUnit, the two criteria coincide by construction---each mutant's manifest rule is present in the rule set and identifies the same breach the oracle proves---which is part of why C2 functions as a reference ceiling; this coincidence is claimed for the ArchUnit C2 execution only and is not asserted for the second engine, whose finding inventory under its own reporting model is reported separately (Section~\ref{ssec:engine}). Third, for the reduced configurations the validated rates are convention-stated at the finding level by the recorded inventory (S4); the grid reports raw finding detection as its primary quantity, and the paper claims nothing stronger.

\subsection{Baseline qualification, the external contracts, and the masked metric}\label{ssec:baseline}

A tool finding on a real system can be true, incidental, or pre-existing, and the third case is invisible without an explicit record: a finding that already existed in the baseline is not evidence about an injected violation at all. The external-system methodology therefore makes baseline qualification part of the ground-truth construction rather than a reporting afterthought.

For the external validation systems, the contract was derived from the official documentation and mapped to the measured package structure before any injection. This construction surfaced pre-existing findings against the mapped contracts and dispositioned them by sublevel: 38 on Apache Syncope and 520 on OpenMRS in the E3a executed transfers, each with an explicit disposition recorded before injection proceeded (per-finding registers in S9), and 2{,}164 more on the four E3b systems (Keycloak 612, Axon Framework 348, Jenkins 773, Hibernate ORM 431; S13), recorded as pattern-derived disposition registers rather than extracted findings, as the executed extension (E3b-X) establishes (Section~\ref{ssec:construction})---because a baseline that already violates a constraint is not a valid injection target for that constraint. Every pre-existing finding was dispositioned as \emph{boundary mapped differently}---the dependency exists, but the direction is permitted by the documented component model as mapped. Two consequences are recorded explicitly. First, no classes were excluded from the evaluated scope: the boundary corrections are manifest-level corrections with the affected (rule, direction) pairs, and the in-scope class counts before and after qualification are identical. Second, because pre-existing findings remain in the external baselines under the corrected reading, external-mutant detection is defined by a source-class attribution rule rather than by raw finding positivity: a mutant is detected if and only if a finding is reported on the mutant's own source class, and every accepted mutant's source class is baseline-clean under the derived contract by construction.

Baseline masking is quantified by a dedicated metric so that its numerator, denominator, and unit are explicit. The \emph{baseline-masked mutant detection rate} (masked-MDR) is the proportion of external candidates (oracle-validated and ASM-confirmed at E3a; record-based at E3b) for which the engine's own baseline already reports the same rules on the candidate's source class. Such a candidate's finding is not differentially attributable at the rule level, and it is counted neither as detected nor as a detection failure. The metric is reported at two declared levels and never mixed: at the \emph{v3 external transfer level}, 2 of 11 mutants (both OpenMRS cycle mutants, masked by the engine baseline rule \texttt{om-M3} on \path{org.openmrs.api.APIAuthenticationException}; rate 0.182); and at the \emph{all-external level}, 13 of 191 external candidates (rate 0.068), the 13 engine-side masking findings standing in one-to-one correspondence with the 13 masked mutants. The relation to the qualification records is part of the definition: the 2{,}722 baseline-qualification records are \emph{oracle-side} qualifications (unit: finding; 558 extracted E3a dispositions, 2{,}164 pattern-derived E3b entries), while masking is an \emph{engine-side} attribution property (unit: mutant). The two measure different things, and neither can be substituted for the other. The E1/E2 grid mutants carry masked-MDR $0$ by construction (their baselines are clean), which is why the metric is defined over the external population only.

Publishing the qualification is deliberate: the boundary corrections and their effect on the evaluated scope are part of the record. Four record-level quantities are fixed once, here, and referenced elsewhere: (i)~the 2{,}722 oracle-side baseline-qualification records (finding unit; S9, S13); (ii)~the 13 engine-side baseline findings on the masked mutants' source classes (one per masked mutant, in the engine-side masking registers); (iii)~the 13 masked candidates themselves (counted in their own outcome category); and (iv)~the disposition robustness under the documentation-first contract cross-validation---of the 2{,}722 dispositions, 1{,}594 fall under rules the documentation directly supports, 953 under rules supported at coarser granularity, and 175 under researcher operationalizations (S17). None of the four may be substituted for another, and each carries its own unit. The full disposition battery of the protocol---per-site expert adjudication of every pre-existing finding---was not executed; the deterministic documented-model reading recorded here replaces it and is listed as a limitation in Section~\ref{sec:threats}.

\subsection{The negative-control battery}\label{ssec:controls-design}

Raw detection and validated detection both presuppose that the instrument does not fire on what the contract \emph{permits}; the battery measures exactly that. One hundred and fifty negative controls cover the four analysis families---40 Layering (permitted-direction dependencies), 40 Modularity (allowed public-API accesses), 40 Cycles (of which 32 are intra-module package cycles, permitted under the documented boundaries because a single module may contain package-level cycles, and 8 are acyclic cross-module dependencies), and 30 DIP (permitted concrete dependencies inside a layer, which the DIP scope excludes)---with 120 implemented over the two E2 grid systems' sources (per control: source, target, structure) and 30 recorded at the E3 level (Table~\ref{tab:controls}). Each control is evaluated under both instruments: the first engine under the final modular-cycle semantics, and the second engine's ported rules under the port's own recorded semantics. The battery's expected outcome is no finding on any control.

The primary reported quantities are the observed false-positive counts and rates per family and per engine, together with the exact control coverage (which structures the battery contains). The Wilson intervals are reported as \emph{model-based} binomial intervals under an explicit hypothetical sampling model, not as design-based population confidence intervals, because the controls are deliberately selected coverage, not a random sample from a defined population of permitted structures (Section~\ref{ssec:controls}).

\subsection{The statistical analysis plan}\label{ssec:statplan}

All statistical statements follow a pre-stated plan with three disciplines.

\emph{Units and estimands.} Paired contrasts are computed over the 86 grid-corpus mutants (the same mutant under two configurations); agreement statistics over comparison slots; detection rates over mutants. Detection outcomes are reported as three separate quantities---differential detection among unmasked candidates, baseline-masking incidence, and undetected incidence among unmasked candidates---each with its denominator, and never blended into a single ``detection rate''; the pooled rate of the previous version (257/277) is retained only as a candidate-level differential yield, explicitly renamed. No execution cell is ever treated as an observation, and no test is computed across evidence levels as if they were exchangeable.

\emph{Tests.} Paired configuration contrasts use the exact McNemar test, reported with Holm-adjusted $p$-values across the family of eight contrasts; the masking contrast uses the exact Fisher test; intervals for proportions are Wilson, and where the data are a designed coverage rather than a sample, the intervals are labeled model-based; $\kappa$ is reported with its unit (comparison slot), its labels (per-engine detected/not-detected under the final modular-cycle semantics), and both agreement rates ($p_o$, $p_e$), and only as a descriptive inter-engine verdict agreement---no inferential reading is attached to it.

\emph{Statistical limits under clustering.} The paper reports the paired significance floor (a one-directional effect must span at least 6 of 86 mutants for two-sided 5\% significance) and states which contrasts are not yet distinguishable---the removal of the Cycles or DIP families---rather than omitting them. Because mutants within a system are not independent, two cluster-aware analyses are added: per-system discordant counts for every principal contrast, and an exact cluster sign-flip permutation test at the system level. The cluster analysis yields a hard bound the paper states up front: with five grid systems, the exact two-sided cluster sign-flip test can attain no $p$-value below $0.0625$, so no grid contrast is claimed as a population-level effect; all grid-level conclusions are corpus-conditional. The clustered structure is respected by a system-cluster bootstrap (10{,}000 resamples of the eleven systems, mutant-weighted) for the pooled reference-configuration rate.

\subsection{Units of analysis}\label{ssec:units-rule}

Every count in this paper is stated at one of the units defined in Table~\ref{tab:units}, and every claim is licensed by its unit; with the units defined, the counting discipline becomes checkable rather than aspirational.

\begin{table}[htbp]
\centering
\caption{Units of analysis. Every quantity in the paper is stated and licensed at one of these units.}
\label{tab:units}
\footnotesize
\begin{tabularx}{\textwidth}{@{}l Y >{\raggedright\arraybackslash}p{4.9cm}@{}}
\toprule
\textbf{Unit} & \textbf{Definition} & \textbf{Total (records)} \\
\midrule
Mutation candidate & One realization of one catalog operator at one location in one system. Oracle-validated: admitted when the source-level oracle proves it a breach of the system's architecture contract; record-based (E3b): a designed dependency against the mapped contract with a baseline-clean source class & 277 $=$ 97 oracle-validated (86 grid: E1 52 $+$ E2 34; $+$ 11 E3a) $+$ 180 record-based E3b \\
Candidate with an evaluable outcome & A validated candidate additionally recorded as evaluable at its evidence level: at bytecode level for the executed levels (E1--E3a), and through record-based differential attribution for E3b (a different property from the E3b-X operationalizability limit; Section~\ref{ssec:opdesign}). A validated-but-unmeasurable candidate would be counted neither as detected nor as missed and excluded from every denominator & 277 (no unmeasurable case occurred) \\
Execution & One run of one evaluated tool over one corpus state under one configuration & E1: $885$ ArchUnit ($3+11\times55+277$) $+$ 297 jQAssistant $=$ 1{,}182; E2: $388+170=558$; controls: $300$; derived configurations (e.g.\ C3-M) counted as derived, never executed \\
Verdict comparison (VO1) & One paired judgment of one grid mutant's ground-truth status by the two independent extraction paths (source oracle vs.\ ASM) & 52 (E1) $+$ 34 (E2), all agreeing (S6, S13) \\
Comparison slot (RQ3) & One mutant--configuration pair in the cross-engine comparison plan & E1: 260 planned, 31 D1\_NA, 229 comparable (S7); E1$+$E2: 430 planned, 399 comparable (S13) \\
Finding & One tool-reported violation at one location with an attributed rule & ArchUnit E1: 680 (S4); expansion grid: 2{,}225 rows (S13 findings register); jQAssistant E1: 435 raw, 66 valid under the final semantics (S7) \\
Negative control & One permitted structure evaluated by one instrument & 150 structures $\times$ 2 instruments $=$ 300 control evaluations (S14) \\
External baseline-qualification record & One oracle-side baseline-qualification record on an external system: an extracted E3a finding dispositioned before injection, or a pattern-derived E3b disposition-register entry (never treated as an extracted finding) & 2{,}722 $=$ 38 Syncope $+$ 520 OpenMRS $+$ 2{,}164 E3 expansion (S9, S13; the E3b entries are pattern-derived, E3b-X) \\
QIV variant / gate & One impact-measurement realization / its complete acceptance-test record & 9 / 9, all PASS (S10) \\
Integrity sweep & One verification pass over the freeze manifest & 3{,}852 pinned files per sweep (v3.5); every recorded sweep passes (S0) \\
\bottomrule
\end{tabularx}
\end{table}


\section{Experimental Setup}\label{sec:setup}

\subsection{Tools and systems}\label{ssec:toolsystems}

The study evaluates ArchUnit~\cite{archunit} and jQAssistant~\cite{jqassistant}, two established conformance tools in the Java ecosystem. They were selected because they embody two distinct rule-engine designs that practitioners actually adopt: ArchUnit expresses rules as layered, annotated Java DSL constructs evaluated over bytecode, while jQAssistant expresses rules as queries over a graph model persisted from bytecode. Differences in what a rule can express, how findings are attributed, and---as this study shows---how a seemingly identical rule family such as \emph{cycles} can be operationalized differently, are therefore part of the object of study (RQ3), not a confounder to be normalized away.

The corpus spans two axes deliberately: architectural style and realism, and---because realism is not uniform---the three declared evidence levels of Section~\ref{ssec:logic}. The two E1 synthetic systems provide experimental control over operator semantics; spring-petclinic is the frozen core's real codebase, carrying all build-level realism of the grid; the two E2 generated systems extend the grid to architecture styles the original corpus lacked (event-driven pub/sub; package-by-feature); and the six E3 external systems carry the transfer and attribution evidence in two declared sub-levels: two executed as external transfers with builds in the original external phase (OpenMRS, Apache Syncope; E3a) and four added as record-based external violation candidates (Keycloak, Axon Framework, Jenkins, Hibernate ORM; E3b). Table~\ref{tab:systems} lists roles, contracts, evidence levels, and source pins; Table~\ref{tab:systemschar} records size, contract provenance, independence, and the selected constraints behind the design.

\begin{table}[htbp]
\centering
\caption{The eleven systems, their roles, evidence levels, architecture models, and source pins. Contract provenance, independence, and selected constraints are recorded in Table~\ref{tab:systemschar}; all E1/E2 sources and all records are pinned by SHA-256 in the freeze manifests, and repository URLs, licenses, and build tools are recorded in Appendix~A of the supplementary material.}
\label{tab:systems}
\footnotesize
\setlength{\tabcolsep}{5pt}
\begin{tabularx}{\textwidth}{@{}l L{2.9cm} Y L{3.15cm}@{}}
\toprule
\textbf{System} & \textbf{Level / role} & \textbf{Architecture model} & \textbf{Source pin} \\
\midrule
layered-bank & E1; operator-semantics control & Layered (shared $\rightarrow$ domain $\rightarrow$ application) & Authored; SHA-256 pinned \\
hexagonal-orders & E1; operator-semantics control & Port-and-adapter (billing API vs.\ internal packages) & Authored; SHA-256 pinned \\
spring-petclinic & E1; frozen-corpus realism & Model/owner/vet package structure & Upstream head \texttt{3be767b4} \\
event-driven-warehouse & E2; style extension & Event-driven pub/sub (api / domain / projection / messaging / host) & Authored; SHA-256 pinned \\
modular-crm & E2; style extension & Package-by-feature modular monolith (sales/billing/shared-kernel/host) & Authored; SHA-256 pinned \\
OpenMRS & E3a; executed external transfer & Layered (UI, service, data access) & \texttt{master} @ \texttt{29ee09c} \\
Apache Syncope & E3a; executed external transfer & Component (REST, logic, provisioning, workflow, persistence) & 3.0.12, tag \texttt{2a15999} \\
Keycloak & E3b; record-based candidates & Component-based identity platform & tag \texttt{keycloak-26.0.7} \\
Axon Framework & E3b; record-based candidates & DDD/messaging framework & tag \texttt{axon-4.10.3} \\
Jenkins & E3b; record-based candidates & Core/plugin architecture & tag \texttt{jenkins-2.440.3} \\
Hibernate ORM & E3b; record-based candidates & Layered ORM (engine/persister/query/cfg) & tag \texttt{6.4.4.Final} \\
\bottomrule
\end{tabularx}
\end{table}

\begin{table}[htbp]
\centering
\caption{Corpus systems: size, contract provenance, independence, and selected constraints. Contract provenance records where each architecture contract comes from and how it was extracted; independence is stated relative to the structure the contract evaluates (fully, only when the contract exists prior to and independently of the code). The frozen-core rule sets are the C2 rules per system (15 in total: 4$+$6$+$5), extended on the expansion grid by 11 rules (6$+$5). Roles, architecture models, and source pins are in Table~\ref{tab:systems}; sizes are counted from the pinned baseline trees, with the parsed-class count of the evaluated scope for the E3 systems (S9, S13).}
\label{tab:systemschar}
\footnotesize
\setlength{\tabcolsep}{4.5pt}
\begin{tabularx}{\textwidth}{@{}L{2.05cm} l L{1.95cm} Y Y L{2.55cm}@{}}
\toprule
\textbf{System} & \textbf{Level} & \textbf{Size} & \textbf{Contract provenance and extraction} & \textbf{Independence from observed structure} & \textbf{Selected constraints} \\
\midrule
layered-bank & E1 & 21 classes; 266 LOC & Designed contract: fixed permitted-direction manifest authored at construction & Full: contract precedes the code & 4 rules: Layering 2, Cycles 1, DIP 1 \\
hexagonal-orders & E1 & 28 classes; 342 LOC & Designed contract: fixed boundary manifest & Full, by construction & 6 rules: Layering 1, Cycles 1, Modularity 3, DIP 1 \\
spring-petclinic & E1 & 30 classes; $\approx$1.9 KLOC & Researcher-derived: package-structure observation at head \texttt{3be767b4} & None: contract and structure share a source (Section~\ref{sec:threats}) & 5 rules: Layering 2, Cycles 1, Modularity 2 \\
event-driven-warehouse & E2 & 20 classes & Designed contract: fixed module-and-direction manifest & Full, by construction & 6 rules: Layering 2, Cycles 1, Modularity 2, DIP 1 \\
modular-crm & E2 & 12 classes & Designed contract: fixed feature-boundary manifest & Full, by construction & 5 rules: Layering 2, Cycles 1, Modularity 2, DIP 1 \\
OpenMRS & E3a & 863 parsed classes (api module) & Documentation-derived: official layered model mapped to packages (S9) & Partial: derived before injection; mapping recorded per rule & 4 rules (documented layered model) \\
Apache Syncope & E3a & 673 parsed classes (6 modules) & Documentation-derived: official component model mapped; one boundary corrected during qualification (recorded; S9) & Partial: structure-corrected once (S9) & 5 rules (documented component model) \\
Keycloak & E3b & 2{,}904 parsed classes & Documentation-derived: official component model mapped at the pinned version (S13) & Partial: record level; pinned core-module build executed (no build-level injection) & 5 rules (documented component model) \\
Axon Framework & E3b & 1{,}847 parsed classes & Documentation-derived: official messaging model mapped (S13) & Partial: record level; pinned core-module build executed & 5 rules (documented messaging model) \\
Jenkins & E3b & 3{,}601 parsed classes & Documentation-derived: official extension model mapped (S13) & Partial: record level; pinned core-module build executed & 5 rules (documented extension model) \\
Hibernate ORM & E3b & 2{,}296 parsed classes & Documentation-derived: official layering mapped (S13) & Partial: record level; pinned core-module build executed & 5 rules (documented layering) \\
\bottomrule
\end{tabularx}
\end{table}

More executed real systems would buy realism, not evidence quality, and quality is not fungible across levels. Build-level executed realism (E1) supports the grid's claims; the E3 record-level transfers support protocol and attribution claims, not build replication; and the statistical layer draws its power from the 86 grid mutants and the eleven-system cluster structure, stating which effects remain indistinguishable at that size. The executed extension (E3b-X) adds a middle layer for the four record-based systems---executed extraction, baselines, and both mutation forms---without moving them to build-level replication. The threat analysis states explicitly what each level can and cannot support.

\subsection{Environment and artifact versions}\label{ssec:environment}

The executed environment is pinned and recorded: ArchUnit 1.5.1, jQAssistant CLI 2.9.1 with embedded Neo4j 5.26.20, ASM 9.11, JDK/javac 21.0.13.1$+$2 as the pinned toolchain, and Maven 3.9.9 with frozen flags for the Maven-built system; the source-level oracle parser, the rule generator, and the comparator sources are SHA-256 pinned in the freeze manifest, and the runtime environment (OS, architecture, CPU, memory, JVM settings) is recorded with it. No version is inferred: every entry is quoted from the run reports and freeze manifests, and the full component-by-component version table is delivered as Table~A.8 of the supplementary material (S0, S3, S6, S7, S13).

\subsection{Execution protocol, configurations, and the accounting}\label{ssec:execprotocol}

The evaluation protocol consists of frozen steps: (1)~construction of the mutation corpus under the operator catalog; (2)~oracle validation of every mutant; (3)~the ArchUnit execution grid over tool configurations on the frozen core; (4)~rule-family ablation plus per-rule traceability runs feeding the greedy selection; (5)~the ASM cross-check; (6)~the second-engine evaluation with jQAssistant under its evaluated rule scope; (7)~the expansion phase---two additional grid systems, four record-level transfers, the negative-control battery, and the sweeps; and (8)~the statistical layer over the completed records. All definitions were frozen before the first execution of each phase.

Table~\ref{tab:accounting-exec} fixes the execution accounting for the whole paper; every count of runs, slots, findings, and controls elsewhere is consistent with it by construction, and derived quantities are explicitly marked. C3-M (the greedy-selected rule subset) is \emph{derived} from the per-rule traceability runs and is never counted among executed configurations. The per-rule execution composition is documented by system in the supplementary material (Table~A.9), and the second-engine total is a recorded protocol-cell count whose run-level reconstruction is disclosed in Appendix~A of the supplementary material.

\begin{table}[htbp]
\centering
\caption{The execution accounting of the whole study, in one place. ``Protocol cells'' are heterogeneous evaluation components---tool executions, slot evaluations, and control evaluations---never equivalent tool runs and never observations; derived quantities (C3-M, the sweeps) are excluded from all execution counts. Full compositions are delivered in Table~A.9 of the supplementary material.}
\label{tab:accounting-exec}
\footnotesize
\begin{tabularx}{\textwidth}{@{}l Y c@{}}
\toprule
\textbf{Phase} & \textbf{Counted unit} & \textbf{Cells} \\
\midrule
E1 ArchUnit grid $+$ per-rule & $3$ harness controls $+\,11\times55$ grid states $+\,277$ per-rule runs & $885$ \\
E1 second engine & recorded protocol cells (244 run-level reconstructible; residual 53 disclosed in Appendix~A of the supplementary material) & $297$ \\
E2 expansion grid & $3$ harness controls $+\,11\times35$ states; model-evaluated, executed re-validation & $388$ \\
E2 second engine & slot evaluations (not executions), $34\times5$ & $170$ \\
Negative-control battery & $150$ controls $\times\,2$ instruments & $300$ \\
\midrule
\textbf{Total protocol cells} & & $\mathbf{2{,}040}$ \\
\bottomrule
\end{tabularx}
\end{table}

Four configuration records are referenced throughout, each with its own nature (Table~\ref{tab:configs}).

\begin{table}[htbp]
\centering
\caption{The four configuration records referenced throughout the paper, each with its own nature. The greedy selection behind C3-M is a heuristic: the selected subset is a covering subset of the traceability mapping, not a guaranteed mathematically optimal minimum cover, and the paper never describes it as one.}
\label{tab:configs}
\footnotesize
\begin{tabularx}{\textwidth}{@{}L{1.6cm} L{6.6cm} Y@{}}
\toprule
\textbf{Record} & \textbf{Nature} & \textbf{Role and reading discipline} \\
\midrule
C0 & Harness control: the tool is executed over pristine baselines with an \emph{empty} architecture rule set. & Verifies the execution pipeline end-to-end (build, parsing, rule evaluation, reporting) while producing, by construction, zero findings; licenses no statement about detection capability and none about the baselines' cleanliness, since an empty rule set can flag nothing. \\
C2 & Reference configuration: the complete rule set generated from each project's architecture manifest, one rule per manifest constraint. & Full detection under C2 is the expected outcome of the one-to-one construction---a reference ceiling and sanity check for the instrumentation, not independent evidence of general tool capability. \\
C1 & Generic configuration: a project-independent rule set of six convention-based pattern rules over common package names, with no knowledge of the project-specific manifest (definition pinned in S3). & Probes what convention-based rules alone can express. \\
C3-M & Greedy-selected rule subset: candidates, all C2 rules; criterion, most newly covered mutants per step from the per-rule standalone runs; tie-break, rule key lexicographic; termination, when no candidate adds new coverage. & \emph{Derived} from the per-rule traceability runs, not an executed configuration; excluded from execution counts (Table~\ref{tab:accounting-exec}). \\
C3-$S^{*}$ & Ablation \emph{execution} configurations, each enabling only a subset $S^{*}$ of the four analysis families. & Executed configurations of the ablation analysis (Section~\ref{ssec:ablation}). \\
\bottomrule
\end{tabularx}
\end{table}

\subsection{Reproducibility and artifact integrity}\label{ssec:frozen}

Three reproducibility properties are separated throughout, because they are established differently: \emph{artifact integrity} (the pinned files have not changed relative to the manifest, demonstrated by repeated passing integrity sweeps), \emph{computational reproducibility} (the attached scripts and records regenerate the reported values---supported by package-level checks, distinct from independent replication), and \emph{independent replicability} (a third party re-running the pipeline---\emph{not} demonstrated in this manuscript; the archival deposit with a one-command reproduction entry point is the delivery path, and its DOI is inserted upon deposit). Freeze manifests pin every frozen artifact by SHA-256 hash; every recorded sweep passes with zero discrepancies, and repeated instrumentation runs produce byte-identical outputs (S0). The complete replication package---the contract manifests, the raw run records (S0--S18), and the analysis scripts that regenerate every value reported in this paper---is structured and documented for independent re-execution (Appendix~A of the supplementary material), where the hash-level operational detail deliberately lives; the package's provenance matrix classifies every reported quantity by its evidence source---original frozen record, model-evaluated record, or executed extension---so that no quantity's execution status rests on implication. The package is publicly available at \url{https://github.com/farid-feyzi/architectural-violation-detection}.


\section{Results}\label{sec:results}

This section answers RQ1--RQ4 from the recorded evidence; each subsection is one research question, reporting observations before interpreting them. RQ5 is answered in Appendix~B of the supplementary material, and Section~\ref{ssec:complementary} collects the complementary checks, which are part of the protocol record but excluded from the paper's evidence base.

\subsection{RQ1: Construction, transfer, and the evidence levels}\label{ssec:construction}

\begin{figure}[t]
\centering
\resizebox{\textwidth}{!}{%
\begin{tikzpicture}
\begin{axis}[
  xbar stacked,
  width=0.92\textwidth, height=8.6cm,
  xmin=0, xmax=58,
  symbolic y coords={Hibernate ORM,Jenkins,Axon Framework,Keycloak,Apache Syncope,OpenMRS,modular-crm,event-driven-warehouse,Spring PetClinic,hexagonal-orders,layered-bank},
  ytick=data,
  yticklabel style={font=\small, anchor=east},
  xticklabel style={font=\small},
  xlabel={\small Mutation candidates (all measurable)},
  xlabel style={font=\small},
  legend style={font=\scriptsize, at={(0.5,-0.16)}, anchor=north, legend columns=2, /tikz/every even column/.append style={column sep=0.4cm}},
  nodes near coords,
  every node near coord/.append style={font=\scriptsize, anchor=west},
  point meta=explicit symbolic,
  axis x line*=bottom, axis y line*=left,
  enlarge y limits=0.075,
]
\addplot+[draw=ambaccent!55, fill=ambaccent!20] coordinates {(19,layered-bank)[19] (21,hexagonal-orders)[21] (12,Spring PetClinic)[12] (0,event-driven-warehouse)[] (0,modular-crm)[] (0,OpenMRS)[] (0,Apache Syncope)[] (0,Keycloak)[] (0,Axon Framework)[] (0,Jenkins)[] (0,Hibernate ORM)[]};
\addplot+[draw=ambaccent!70, fill=ambaccent!45] coordinates {(0,layered-bank)[] (0,hexagonal-orders)[] (0,Spring PetClinic)[] (20,event-driven-warehouse)[20] (14,modular-crm)[14] (0,OpenMRS)[] (0,Apache Syncope)[] (0,Keycloak)[] (0,Axon Framework)[] (0,Jenkins)[] (0,Hibernate ORM)[]};
\addplot+[draw=ambaccent!80, fill=ambaccent!70] coordinates {(0,layered-bank)[] (0,hexagonal-orders)[] (0,Spring PetClinic)[] (0,event-driven-warehouse)[] (0,modular-crm)[] (5,OpenMRS)[5] (6,Apache Syncope)[6] (0,Keycloak)[] (0,Axon Framework)[] (0,Jenkins)[] (0,Hibernate ORM)[]};
\addplot+[draw=black!60, fill=black!22] coordinates {(0,layered-bank)[] (0,hexagonal-orders)[] (0,Spring PetClinic)[] (0,event-driven-warehouse)[] (0,modular-crm)[] (0,OpenMRS)[] (0,Apache Syncope)[] (50,Keycloak)[50] (45,Axon Framework)[45] (45,Jenkins)[45] (40,Hibernate ORM)[40]};
\legend{{E1 frozen core},{E2 expansion grid},{E3a executed external transfers},{E3b record-based candidates}}
\end{axis}
\end{tikzpicture}
}
\caption{Distribution of the 277 mutation candidates across the eleven corpus systems by evidence level: 86 oracle-validated grid mutants (E1, E2), 11 oracle-validated executed external transfers (E3a), and 180 record-based external candidates (E3b). Source records S1, S9, and S13.}
\label{fig:corpus}
\end{figure}
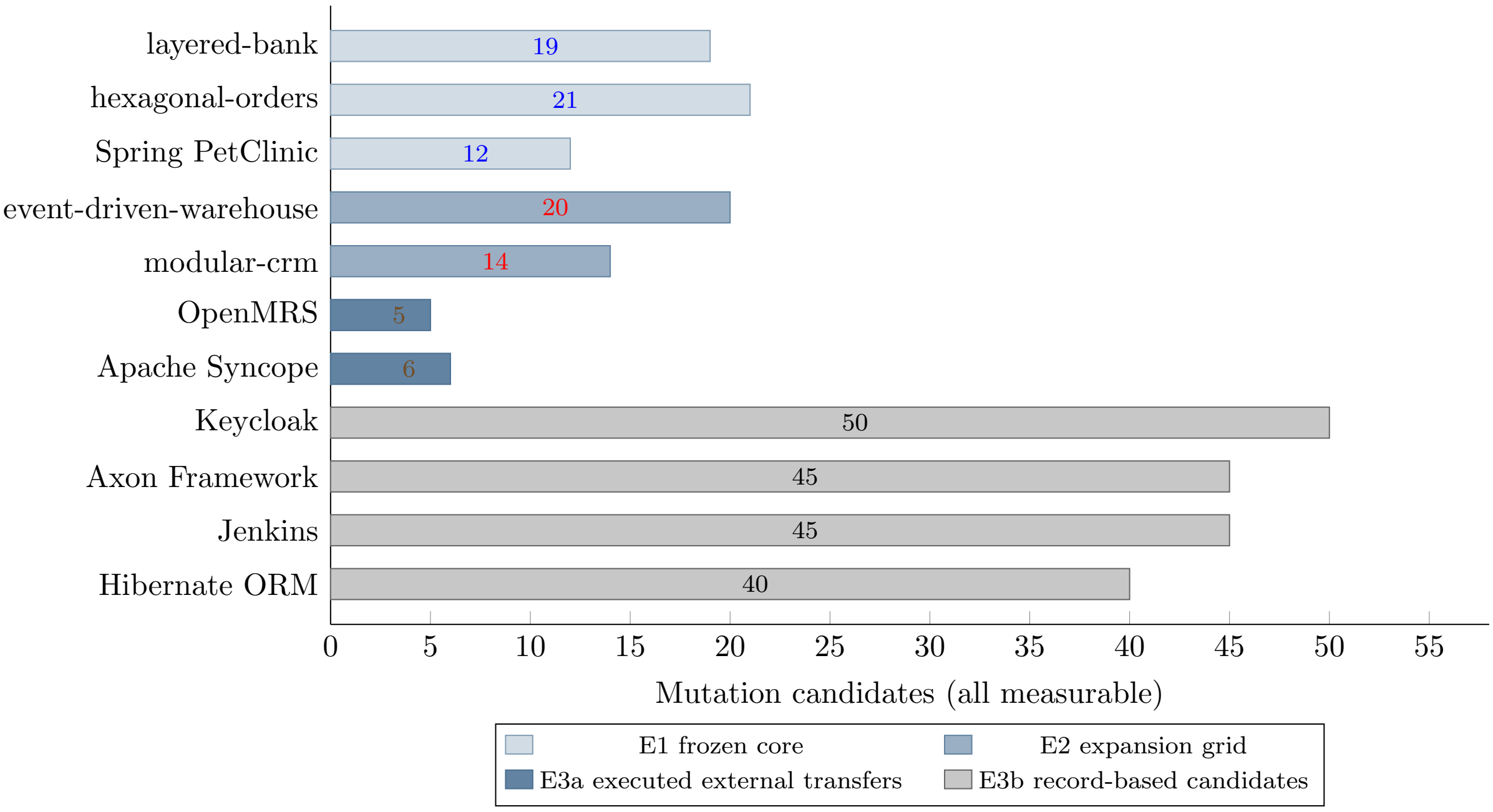

The corpus accounting across the eleven systems is given in Table~\ref{tab:accounting}, and Figure~\ref{fig:corpus} visualizes the per-system distribution of the 277 mutation candidates. Under the frozen applicability rules, the three E1 systems yield 52 validated mutants (19 layered-bank, 21 hexagonal-orders, 12 spring-petclinic); the two E2 systems yield 34 (20 event-driven-warehouse, 14 modular-crm); and the six E3 external systems yield 191 external violation candidates (5 OpenMRS, 6 Syncope as E3a executed external transfers; 50 Keycloak, 45 Axon Framework, 45 Jenkins, 40 Hibernate ORM as E3b record-based candidates). Every candidate is recorded as measurable, so the accounting has no unmeasurable entries and every candidate enters a detection denominator at its evidence level.

\begin{table}[htbp]
\centering
\caption{Corpus accounting across the eleven systems at their evidence levels (reference configuration C2), reported as three separate estimands. ``Candidates'' counts validated candidates at each system's evidence level---oracle-validated for E1--E3a, record-based for E3b: differential detection, baseline masking, and undetected incidence. ``Detected'' counts differentially attributed detections; ``baseline-masked'' counts validated candidates whose finding is not differentially attributable because the engine's own baseline already reports the same rules on the source class (neither detections nor misses); ``not detected'' counts differentially attributable detection failures. E3a lines are executed external transfers; E3b lines are record-based external violation candidates---no build-level injection was executed for them (the pinned core-module builds were executed in the final revision), and their evidence is the recorded transfer and attribution analysis, not a build-level replication.}
\label{tab:accounting}
\footnotesize
\setlength{\tabcolsep}{5pt}
\begin{tabular}{@{}l l c c c c@{}}
\toprule
\textbf{System} & \textbf{Level} & \textbf{Candidates} & \textbf{Detected} & \textbf{\makecell{Baseline-\\masked}} & \textbf{\makecell{Not\\detected}} \\
\midrule
layered-bank & E1 & 19 & 19 & 0 & 0 \\
hexagonal-orders & E1 & 21 & 21 & 0 & 0 \\
spring-petclinic & E1 & 12 & 12 & 0 & 0 \\
event-driven-warehouse & E2 & 20 & 20 & 0 & 0 \\
modular-crm & E2 & 14 & 14 & 0 & 0 \\
OpenMRS & E3a & 5 & 3 & 2 & 0 \\
Apache Syncope & E3a & 6 & 6 & 0 & 0 \\
Keycloak & E3b & 50 & 44 & 4 & 2 \\
Axon Framework & E3b & 45 & 41 & 2 & 2 \\
Jenkins & E3b & 45 & 40 & 3 & 2 \\
Hibernate ORM & E3b & 40 & 37 & 2 & 1 \\
\midrule
\textbf{Total} & & \textbf{277} & \textbf{257} & \textbf{13} & \textbf{7} \\
\bottomrule
\end{tabular}
\end{table}

To test whether the protocol survives contact with systems it was not tuned on, the frozen pipeline was executed end-to-end on OpenMRS and Apache Syncope (Table~\ref{tab:systems})---executed external transfers: mutants injected at source level, compiled, and evaluated under the tool phase with the ASM cross-check, which is what distinguishes E3a from the E3b record-based candidates below. On OpenMRS, 3 of 5 injected mutants are detected by ArchUnit under C2, the 2 remaining cycle mutants are baseline-masked by pre-existing baseline cycles, and 0 are not-detected; the 520 pre-existing OpenMRS findings are dispositioned per rule in S9. On Apache Syncope, the 38 pre-existing baseline findings were formally dispositioned (all under the layer-bypass rule X2) before injection proceeded: 6 of 6 mutants are detected under C2. The external tool phase executes ArchUnit under C2 and the ASM cross-check; the second engine was not executed on the external systems, so the reference-configuration detection statement is the ArchUnit result, and no jQAssistant-side external claim is made.

The four record-based external violation candidates extend the external population from 11 to 191 candidates under the same three-outcome criterion, with one caveat: the outcome categories are the same three, but the evidence and attribution behind them are not---E3b outcomes are record-based, evaluated by differential attribution against recorded baselines, a weaker criterion than the grid's finding-to-injected-edge attribution. The per-system outcomes are Keycloak 44 detected / 4 masked / 2 not-detected of 50; Axon Framework 41/2/2 of 45; Jenkins 40/3/2 of 45; Hibernate ORM 37/2/1 of 40 (Table~\ref{tab:accounting}). Each transfer carries its pinned version, its mapped contract, its disposition register (2{,}164 entries; pattern-derived, with 56/559, 0/309, 37/662, and 32/268 of the in-graph pairs verified as actual class-level dependencies), and recorded ASM agreement. What these records establish is the protocol's reach and the attribution analysis at scale; what they do \emph{not} establish is build-level replication: in the original E3b transfer phase no upstream source was modified or rebuilt, and the paper's build-level claims rest on E1 only.

A worked example fixes what an E3b candidate is and is not (Keycloak, candidate \texttt{kc-LYR01-011}), in four steps. (1)~The documented constraint is K-L1 (``REST/service layer must reach persistence only via the model API''). (2)~A real source class of the pinned version 26.0.7 is selected (\path{org.keycloak.services.admin.AdminConsole}), and a proposed violating dependency from it to a persistence-side class is designed against the mapped contract. (3)~The candidate's source class is verified baseline-clean under the derived contract. (4)~The engine outcome is evaluated by differential attribution against the engine's recorded baseline for the same pinned version. The dependency is \emph{designed}, not injected and compiled; no bytecode-level measurability gate applies; the evidence is the recorded transfer. That is exactly why these candidates are never counted with executed mutations, and why their attribution criterion is weaker than the grid's. Bytecode-level confirmation for E3b exists at the record level only (recorded ASM agreement over the compiled scope of the pinned version), not as a compiled mutant state. The value of the two transfer layers is methodological rather than statistical, and the levels are stated wherever their quantities appear.

The executed anchor-verification and mutation extension of the record-based systems (E3b-X) investigated how far the record-level evidence can be extended by genuine source-code analysis and engine execution on the same pinned versions---without relabeling any historical record. After the record-level evaluation was frozen, the four repositories were cloned at their recorded versions, and four executed analyses followed, each preserving the record-based classification wherever execution did not reach (full report in Appendix~A.5 of the supplementary material; Figure~\ref{fig:e3bflow}).

\emph{Anchor recovery.} 176 of the 180 candidate class pairs exist in the pinned sources. The four exceptions are Keycloak candidates whose anchor class is absent from the pinned version; they remain record-based with a documented reason.

\emph{Source-level extraction.} A documented, import-resolving re-implementation of the oracle's extraction semantics shows that the recorded E3b disposition registers are \emph{pattern-derived}, not extracted: of the disposition pairs whose classes lie in the extracted graphs, only 56/559 (Keycloak), 0/309 (Axon), 37/662 (Jenkins), and 32/268 (Hibernate) are actual class-level dependencies. The paper's standing classification is now established by executed analysis rather than by declaration.

\emph{Executed engine baselines.} ArchUnit~1.5.1 (the grid's engine version) runs on the pinned bytecode artifacts and, under the recorded C1 cycle semantics, reports one multi-module SCC in every system. The layering/DIP constraints directly derivable from the recorded rule semantics were operationalized as a documented, researcher-operationalized constraint set; the remaining rule families are reported as not operationalizable from the recorded semantics rather than guessed.

\emph{Executed mutations, both forms.} The bytecode-form protocol (each designed violation realized in bytecode as a synthetic field of the target class type) was executed for the 176 reproducible anchors, with the engine's dependency model verifying the new edge in each case. The source-form protocol (the exact E2 form-M1 edit) was executed with targeted single-file compilation against each module's resolved classpath, compiling 171 of the 176 (Keycloak 46, Axon 40, Hibernate 40, Jenkins 45). For Jenkins, the execution ran against the pinned released jenkins-core artifact and, after the module build succeeded, was repeated against the built module classes with identical per-candidate outcomes, so module-build equivalence is verified as well; 31 of the 45 expected edges are verified within the recorded module scope, and each of the 14 unverified edges carries its exact reason, with no detection resting on an unverified edge (Appendix~A.5.1 of the supplementary material).

\begin{figure}[t]
\centering
\resizebox{\textwidth}{!}{%
\begin{tikzpicture}[x=1cm,y=1cm,>={Stealth[length=2.4mm]}]
\hyphenpenalty=10000\exhyphenpenalty=10000

\tikzset{
  mainbox/.style={draw=black, line width=0.9pt, rounded corners=2.5pt, fill=white,
                  align=center, font=\scriptsize, inner sep=4pt},
  exclbox/.style={draw=panelgray, line width=0.8pt, rounded corners=2.5pt, fill=grayfill,
                  align=center, font=\scriptsize, inner sep=4pt},
  agreebox/.style={draw=ambergreen, line width=0.9pt, rounded corners=2.5pt, fill=codefill,
                   align=center, font=\scriptsize, inner sep=4pt},
  contrabox/.style={draw=violred, line width=0.9pt, rounded corners=2.5pt, fill=pinkfill,
                    align=center, font=\scriptsize, inner sep=4pt},
  chainarrow/.style={->, line width=1.1pt},
  exclarrow/.style={->, line width=1.0pt, panelgray},
  splitline/.style={line width=1.1pt},
}

\node[mainbox, minimum width=7.6cm, minimum height=1.15cm, text width=7.3cm] (A) at (4.15,10.0)
      {{\small\bfseries 180} initial E3b candidates --- four systems;\\
       record-based ((Section~\ref{ssec:construction}))};
\node[exclbox, minimum width=7.2cm, minimum height=1.15cm, text width=6.9cm] (B4) at (12.3,10.0)
      {{\small\bfseries 4} not reproducible --- Keycloak; anchor class\\
       absent from the pinned 26.0.7};
\draw[exclarrow] (7.95,10.0) -- (8.70,10.0);
\draw[chainarrow] (4.15,9.425) -- (4.15,8.90);

\node[mainbox, minimum width=7.6cm, minimum height=1.15cm, text width=7.3cm] (B) at (4.15,8.35)
      {{\small\bfseries 176} reproducible anchors --- candidate class\\
       pairs exist in the pinned sources};
\node[exclbox, minimum width=7.2cm, minimum height=1.15cm, text width=6.9cm] (C19) at (12.3,8.35)
      {{\small\bfseries 19} invalid --- the dependency already exists\\
       in the pinned bytecode (executed check)};
\draw[exclarrow] (7.95,8.35) -- (8.70,8.35);
\draw[chainarrow] (4.15,7.775) -- (4.15,7.25);

\node[mainbox, minimum width=7.6cm, minimum height=1.15cm, text width=7.3cm] (C) at (4.15,6.70)
      {{\small\bfseries 157} valid designed violations --- the remainder\\
       after the 19 invalid};
\node[exclbox, minimum width=7.2cm, minimum height=2.35cm, text width=6.9cm] (D143) at (12.3,6.20)
      {{\small\bfseries 143} non-evaluable --- recorded rule semantics not
       operationalizable over the recorded modules: \textbf{24} structural
       intra-module; \textbf{44} permitted by documented architecture;
       \textbf{56} no recorded constraint; \textbf{19} no defensible
       constraint; retained in the evaluation denominator};
\draw[exclarrow] (7.95,6.70) -- (8.70,6.70);
\draw[chainarrow] (4.15,6.125) -- (4.15,5.575);

\node[mainbox, minimum width=7.6cm, minimum height=1.35cm, text width=7.3cm] (D) at (4.15,4.90)
      {{\small\bfseries 14} evaluable under operationalizable\\
       constraints --- detected, identically\\
       in both execution forms};

\draw[splitline] (4.15,4.225) -- (4.15,3.98);
\draw[splitline] (4.00,3.98) -- (11.85,3.98);
\draw[chainarrow] (4.00,3.98) -- (4.00,3.71);
\draw[chainarrow] (11.85,3.98) -- (11.85,3.71);

\node[agreebox, minimum width=6.9cm, minimum height=1.15cm, text width=6.6cm, anchor=north] (E1) at (4.00,3.675)
      {{\small\bfseries 4} under independently-agreed\\
       constraints --- the independent\\
       two-agent validation agrees};
\node[contrabox, minimum width=8.3cm, minimum height=1.30cm, text width=8.0cm, anchor=north] (E2) at (11.85,3.675)
      {{\small\bfseries 10} under contradicted constraints --- 7 module\\
       pairs deliberately imported; 3 without a defensible\\
       basis; not tool false positives};

\node[draw=rulegray, line width=0.7pt, rounded corners=3pt, fill=gtlane,
      align=center, font=\scriptsize, inner sep=4pt,
      minimum width=15.55cm, minimum height=1.40cm, text width=15.2cm] at (8.10,1.10)
      {\textbf{Execution forms} (separate from the detection branches above):
       bytecode-form mutations --- \textbf{176} of 176 reproducible anchors;
       source-form compilations --- \textbf{171} of 176 (Keycloak 46, Axon 40,
       Jenkins 45, Hibernate 40). Detection rests on the per-rule
       differential-attribution criterion, not on compilation alone.};

\end{tikzpicture}%
}
\caption{The E3b candidate audit, at the executed extension (E3b-X; full report in Appendix~A.5 of the supplementary material). The 143 not-evaluable candidates are a declared coverage limitation of the recorded E3b contract semantics and remain in the evaluation denominator. The 4$+$10 split reports the constraint-corroboration status under the independent two-agent build-structure validation---a computational corroboration layer, not the pending three-assessor human validation; the contradiction attaches to the permission of the module pair under the recorded operationalization, never to the engine-verified edge, so neither group is a tool false positive.}
\label{fig:e3bflow}
\end{figure}
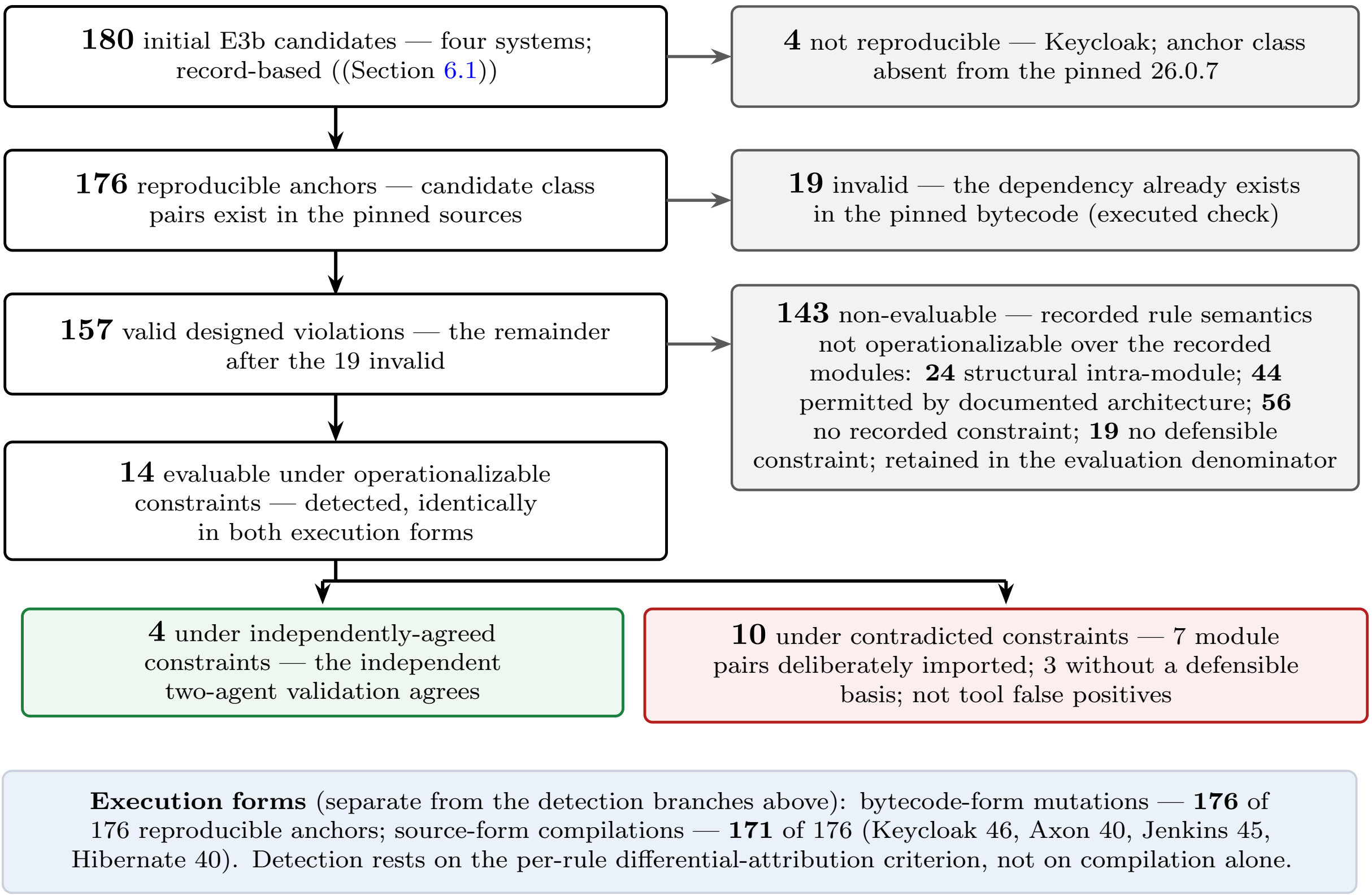

\emph{The audit outcome.} Of the 176 executed candidates, 19 are invalid as designed violations (the proposed dependency already exists in the pinned bytecode). Of the 157 valid ones, 14 fall under an operationalizable constraint, and all 14 are \emph{detected} under the per-rule differential-attribution criterion against the executed baseline---identically in both execution forms; the remaining 143 are non-evaluable because their recorded rule semantics cannot be operationalized over the recorded modules---a declared coverage limitation of the recorded E3b contracts, carried in the evaluation denominator rather than removed from it (Figure~\ref{fig:e3bflow}; Table~A.2 of the supplementary material). The detections carry their constraint-corroboration status with them: four sit under constraints that the independent two-agent build-structure corroboration---a computational corroboration layer, not the pending three-assessor human validation (Section~\ref{ssec:complementary})---agrees with, and ten under constraints that its conservative reading contradicts. The contradiction attaches to the permission of the module pair under the recorded operationalization, never to the existence of the engine-verified edge, so neither group is read as a tool false positive (Appendix~A.5.5 of the supplementary material).

\emph{Builds and scope.} The pinned core modules of all four systems were built successfully at their exact pinned revisions under capped-memory settings; the Jenkins build succeeded in the final revision under a documented build-only memory adaptation (both build records---the preserved failed attempt and the adapted success---are delivered in Appendix~A.5 of the supplementary material). The protocol remains targeted single-file compilation, not a per-candidate module rebuild; no build-level replication or full-project-build claim is made. The recorded detection outcomes (44/50, 41/45, 40/45, 37/40) remain record-based claims; the extension adds executed evidence below them, and every per-candidate status is delivered in the package's traceability dataset.

Figure~\ref{fig:e3bflow} states the executed audit as a flow: the 180 candidates, the reproducibility, invalidity, and operationalization gates, the corroboration status of the 14 detections, and the execution forms (reported separately).

The qualification numbers deserve to be read as a result in their own right, because they quantify what a naive evaluation on the same systems would have faced. On Syncope, the 38 pre-existing findings outnumber the 6 injected mutants by roughly 6.3:1; on OpenMRS, the 520 outnumber the 5 by 104:1; the four record-level transfers add pattern-derived ratios from 7.7:1 (Axon) to 17.2:1 (Jenkins)---computed over registers that follow the record convention rather than extraction, per the executed extension; overall, the 2{,}722 baseline-qualification records---558 extracted E3a findings and 2{,}164 pattern-derived E3b register entries---outnumber the 191 external candidates by roughly 14:1. An evaluation that ran the tools on these systems and counted findings---without qualification, dispositions, and an attribution rule---would face three failure modes simultaneously: the 13 baseline-masked mutants would be counted as detected by raw finding positivity (the engine's finding is real, but it reports the baseline, not differentially the injected edge); any pre-existing finding or register entry co-located with a mutant could be mistaken for its detection; and the evaluator would have no record enabling either error to be noticed. The claim supported here is methodological, not about the tools: \emph{evaluation on real systems without baseline qualification and explicit attribution rules is uninterpretable}, and the disposition registers are the mechanism that makes the external results interpretable (claim C3 of Section~\ref{sec:validation}).

\emph{Answer to RQ1.} Yes, within the recorded bounds, on three results. First, the corpus is constructible under frozen applicability rules: 277 candidates across eleven systems at three declared evidence levels, all measurable---97 oracle-validated (86 grid mutants, 11 executed external transfers) and 180 record-based---with the validity properties holding (VO1: oracle and ASM agreement on the frozen core, a design-level consistency record on the expansion grid; VO2: zero new integrity losses in every recorded sweep). Second, the protocol transferred in two forms: end-to-end and executed on OpenMRS and Apache Syncope, with project-specific contract mapping, baseline qualification, and build adaptation recorded at each site; and at the record level to four further documented systems, where the executed extension (E3b-X) verifies 176/180 anchors, executes baselines and bytecode-form mutations, compiles source-form mutations for 171, and detects all 14 candidates under operationalizable constraints identically in both execution forms. Third, the operationalization limit is explicit: 143 of the 157 valid E3b anchors are non-evaluable under the recorded constraints and remain in the evaluation denominator as a declared coverage limitation. The outcomes are reported as three separate estimands (differential detection among unmasked 0.9735; masking 13/277; undetected 7/264), with the masked population quantified at both declared levels of the masked-MDR (2/11; 13/191).

The levels are reported separately because the four corpus evidence strata differ in how their candidates were evaluated: E1 (executed, frozen core) contributes 52/52 and E2 (expansion grid; model-evaluated, executed-confirmed 34/34) contributes 34/34; the two executed external transfers (E3a) contribute 9/9; and the four record-based external systems (E3b) contribute 162/169 detected with 11 masked and 7 undetected. E3b thus holds 180 of the 277 candidates (65.0\%)---and all 7 undetected candidates and 11 of the 13 maskings---so the pooled 0.9735 is majority-determined by the level with the weakest evidence; without it the executed levels pool to 95/95, and without the external level entirely the grid pools to 86/86. The pooled value is therefore reported as a descriptive summary, with the per-level rates as the primary quantities.

Each external candidate is classified by its violated rule's documentation-support category (S17), which makes the estimands sensitive to which contracts are admitted (Table~\ref{tab:admission}). Under the strictest policy---only the 17 directly supported rules---the external corpus thins to 84 candidates with 73/73 detected; the mid policy (27 rules) yields 150/155; the current policy (all 29) yields 171/178. The strict-policy rate of 100\% is not an improvement in tool behavior but a change of denominator: all seven undetected external candidates violate rules without direct documentation support, so admission policy and tool behavior are confounded in any single pooled number. The decomposition is therefore reported rather than a policy-dependent headline, and the Ground Truth is described as researcher-operationalized contracts with a declared support split (17/10/2), not as independently validated ground truth. The admission analysis covers the external systems only; the frozen-core contracts were not re-derived at documentation level.

\begin{table}[htbp]\centering\footnotesize
\caption{Sensitivity of the external detection estimands to the contract-admission policy (each external candidate classified by its violated rule's documentation-support category, S17/S18). The pooled column combines with the unchanged levels (E1 52/52, executed; E2 34/34, model-evaluated and executed-confirmed): 159/159, 236/241, 257/264.}
\label{tab:admission}
\begin{tabular}{lccccc}
\toprule
Admission policy & kept & det. & masked & undet. & det./unmasked \\
\midrule
A: 17 directly supported rules & 84 & 73 & 11 & 0 & 73/73 \\
B: A $+$ 10 coarser-granularity & 168 & 150 & 13 & 5 & 150/155 \\
C: all 29 rules (current) & 191 & 171 & 13 & 7 & 171/178 \\
\bottomrule
\end{tabular}
\end{table}

\subsection{RQ2: Configuration and rule-family sensitivity}\label{ssec:sensitivity}

The detection matrix runs ArchUnit over the configuration grid against the E1 frozen core (executed) and evaluates the E2 expansion grid's configurations over its generated sources (model-evaluated at record time; C2, C1, and the Cycles family are executed-confirmed by the final revision's re-run, whose executed family-level co-firings differ and are delivered alongside the record). Both strata include the pristine baselines. All grid counts in this subsection are \emph{raw finding detection} counts under the criterion of Section~\ref{ssec:criteria}, with Wilson intervals at the mutant unit. Under the reference configuration C2, ArchUnit flags every oracle-validated mutant (86/86, CI $[0.957, 1.000]$); full detection under C2 is the \emph{expected outcome of the one-to-one design}, read as a reference ceiling and sanity check, not as independent evidence of general tool capability. Under the generic configuration C1, detection collapses to 0/86 (CI $[0.000, 0.043]$): generic pattern rules alone cover none of the proven violations, which is the finding, not that the tool degrades under ``weaker settings.'' The headline never appears without its configuration context and its design interpretation. The role of C0 remains deliberately narrow: its zero findings attest the execution harness, not the baselines' cleanliness, which is established by the pre-injection oracle verification and the real configurations' runs over the pristine baselines inside the grid (S3).

\begin{table}[htbp]
\centering
\caption{Raw finding detection over the 86-mutant grid corpus (E1$+$E2) for every grid configuration, with Wilson 95\% intervals at the mutant unit. The E1 rows are executed; the E2 rows are model-evaluated records, executed-confirmed at C2 (34/34), C1 (0/34), and the Cycles family (11/11) by the final revision's re-run, whose executed single-family values differ from the recorded ones below because the recorded model attributes only each mutant's primary rule and the computed cycle co-rule, not every co-firing rule (the executed co-firing record is documented in Appendix~A.5.4 of the supplementary material). C3-M is derived from the per-rule traceability runs and is excluded from execution counts (Table~\ref{tab:accounting-exec}); its grid row is the derived coverage of the greedy selection re-run over the expanded corpus (18 of 27 rules). C3-S denominators are N/A-adjusted at the frozen core; on the expansion systems all four families are applicable.}
\label{tab:grid}
\footnotesize
\begin{tabularx}{\textwidth}{@{}l Y c c@{}}
\toprule
\textbf{Configuration} & \textbf{Rule-set nature} & \textbf{Detection} & \textbf{Wilson 95\% CI} \\
\midrule
C0 (harness control) & Empty rule set over pristine baselines; verifies the pipeline only & 0 findings / 5 baselines & n/a \\
C1 (generic) & Project-independent pattern rules & 0/86 & $[0.000, 0.043]$ \\
C2 (reference ceiling) & Complete manifest-derived set & 86/86 & $[0.957, 1.000]$ \\
C3-P (intra-family reduction) & Reduced rule count within families & 73/86 & $[0.758, 0.909]$ \\
C3-M (derived covering subset) & Greedy over per-rule traceability; 18 of 27 rules over the expanded corpus & 86/86 (derived) & n/a \\
\midrule
C3-F w/o Layering & Family removal & 69/86 & $[0.706, 0.873]$ \\
C3-F w/o Cycles & Family removal & 84/86 & $[0.919, 0.994]$ \\
C3-F w/o Modularity & Family removal & 70/86 & $[0.719, 0.882]$ \\
C3-F w/o DIP & Family removal & 81/86 & $[0.871, 0.975]$ \\
\midrule
C3-S Layering-only & Single family & 58/86 & $[0.570, 0.764]$ \\
C3-S Cycles-only & Single family & 48/86 & $[0.453, 0.658]$ \\
C3-S Modularity-only & Single family & 29/86 & $[0.246, 0.442]$ \\
C3-S DIP-only & Single family & 9/86 & $[0.056, 0.187]$ \\
\bottomrule
\end{tabularx}
\end{table}

\begin{figure}[t]
\centering
\resizebox{\textwidth}{!}{%
\begin{tikzpicture}
\begin{axis}[
  xbar, bar shift=0pt,
  width=0.86\textwidth, height=10.6cm,
  xmin=0, xmax=100,
  title={\small\bfseries Raw finding detection --- frozen grid, 86-mutant corpus},
  symbolic y coords={C3-S DIP-only,C3-S Modularity-only,C3-S Cycles-only,C3-S Layering-only,C3-F w/o DIP,C3-F w/o Modularity,C3-F w/o Cycles,C3-F w/o Layering,C3-P,C2 reference,C1 generic},
  ytick={C3-S DIP-only,C3-S Modularity-only,C3-S Cycles-only,C3-S Layering-only,C3-F w/o DIP,C3-F w/o Modularity,C3-F w/o Cycles,C3-F w/o Layering,C3-P,C2 reference,C1 generic},
  yticklabel style={font=\small, anchor=east},
  xticklabel style={font=\small},
  xlabel={\small Mutants flagged, of 86 (with Wilson 95\% intervals in Table~\ref{tab:grid})},
  xlabel style={font=\small},
  point meta=explicit symbolic,
  nodes near coords,
  every node near coord/.append style={font=\scriptsize, anchor=west},
  axis x line*=bottom, axis y line*=left,
  enlarge y limits=0.06,
]
\addplot+[draw=ambaccent!70, fill=ambaccent!55] coordinates {
 (0,C1 generic)[0/86]
 (86,C2 reference)[86/86]
 (73,C3-P)[73/86]
 (69,C3-F w/o Layering)[69/86]
 (84,C3-F w/o Cycles)[84/86]
 (70,C3-F w/o Modularity)[70/86]
 (81,C3-F w/o DIP)[81/86]
 (58,C3-S Layering-only)[58/86]
 (48,C3-S Cycles-only)[48/86]
 (29,C3-S Modularity-only)[29/86]
 (9,C3-S DIP-only)[9/86]
};
\end{axis}
\end{tikzpicture}
}
\caption{Raw finding detection across the eleven detection configurations of the grid over the 86-mutant corpus; values and intervals in Table~\ref{tab:grid} (records S3 and S13; E1 executed, E2 model-evaluated, see Table~\ref{tab:grid}). C0 is excluded (empty-rule harness control); C3-M is derived and appears in the table only.}
\label{fig:sensitivity}
\end{figure}
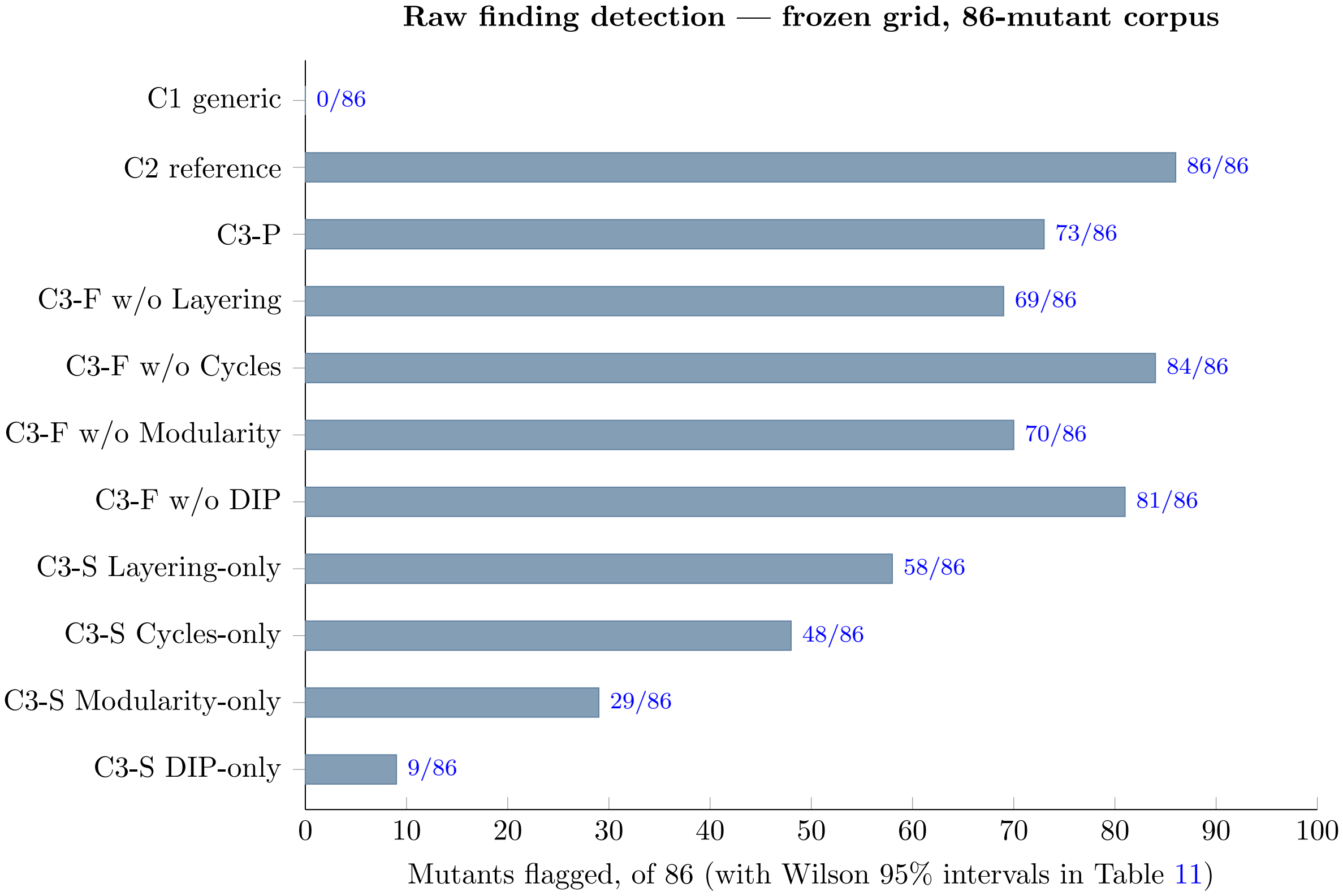

Table~\ref{tab:grid} assembles the configurations and their Wilson intervals, and Figure~\ref{fig:sensitivity} visualizes them. Detection spans the full range from 0/86 to 86/86 across executed configurations of the same tool over the same corpus: a detection rate without its configuration is not a property of a tool but of a tool--configuration pair. The greedy-selected rule subset, re-derived over the expanded corpus from the 27-rule traceability mapping, covers 86/86 with 18 rules (derived, not executed; the frozen-core selection covered 52/52 with 9 of 15 rules); rule-set composition, not just rule-set size, determines what is visible.

The single-family runs give each analysis family's standalone coverage over the 86 grid mutants---Layering-only 58/86, Cycles-only 48/86, Modularity-only 29/86, and DIP-only 9/86 (Table~\ref{tab:grid})---and the membership accounting states what these numbers are made of: 40 mutants with an exclusive single-family contribution (17 Layering $+$ 2 Cycles $+$ 16 Modularity $+$ 5 DIP; Table~\ref{tab:ablation}) and 46 further mutants with multi-family coverage ($40+46=86$). Standalone coverage and unique contribution are different quantities---DIP detects 9 mutants alone yet contributes 5 unique detections to the complete rule set---and both must be reported to avoid over- or under-stating a family's role.

Rule-family ablation.\label{ssec:ablation} The ablation configurations re-run detection with only subsets of the four analysis families enabled---the ablation classification groups the catalog's cross-module and encapsulation families into a single Modularity family (Layering, Cycles, Modularity, DIP). Table~\ref{tab:ablation} reports the recorded decomposition---unique contribution, primary-detection loss, secondary rescue, and residual mutant-level detection---for the 86-mutant corpus, alongside the frozen-core decomposition it extends. The decomposition is independently cross-checked by the removal runs of the grid: $86-17=69$, $86-2=84$, $86-16=70$, and $86-5=81$ match the C3-F values exactly (Table~\ref{tab:grid}), so the two records---the unique-contribution decomposition (S4, S13) and the grid (S3, S13)---confirm each other.

\begin{table}[htbp]
\centering
\caption{Rule-family ablation over the four analysis families (86-mutant grid corpus; frozen-core decomposition in parentheses). Unique contribution: mutants detected only through that family (grid cross-check: $86-$unique $=$ residual). Primary-detection loss: mutants losing findings attributed to their directly violated family. Secondary rescue: mutants retaining mutant-level detection only through secondary findings, so that primary loss $=$ rescue $+$ detection lost and detection lost $=$ unique contribution. All identities close: $17/2/16/5$ unique $=$ detection lost.}
\label{tab:ablation}
\footnotesize
\begin{tabularx}{\textwidth}{@{}Y c c c c@{}}
\toprule
\textbf{Family removed} & \textbf{Unique (frozen)} & \textbf{Primary loss} & \textbf{Secondary rescue} & \textbf{Residual} \\
\midrule
Layering & 17 (6) & 35 (18) & 18 (12) & 69/86 (46/52) \\
Cycles & 2 (2) & 21 (21) & 19 (19) & 84/86 (50/52) \\
Modularity & 16 (7) & 21 (9) & 5 (2) & 70/86 (45/52) \\
DIP & 5 (2) & 9 (4) & 4 (2) & 81/86 (50/52) \\
\midrule
\multicolumn{5}{@{}l@{}}{Multi-family mutants: 46 detectable through more than one family ($17+2+16+5+46=86$)} \\
\bottomrule
\end{tabularx}
\end{table}

Two sweeps probe inside the rule space. The \emph{cycle-threshold sweep} varies the minimum module count required for a Cycles-family violation: at threshold two, all 48 cycle-family members are detected; at threshold three, only the 4 mutants whose injected edge participates in a three-or-more-module strongly connected component (3 three-module, 1 four-module, all in the expansion systems); at threshold four, 1 remains (S15). All 37 cycle-primary frozen-core mutants close two-module SCCs---the corpus's 476 three-module findings are co-violation findings on Layering-family mutants (S18)---so a single threshold step eliminates the frozen core's entire cycle detection: cycle rules whose thresholds are configurable are, in this sense, razor-edged. The \emph{leave-one-rule-out sweep} over all 27 executed rules (15 frozen $+$ 12 expansion) computes each rule's unique coverage---mutants that no other rule flags: 16 rules hold positive unique coverage and 11 hold zero. Rule-level uniqueness agrees with the family-level accounting and refines it (the layering rules jointly hold exactly the 17 family-unique mutants; the Modularity rules hold 13 of the family's 16, three being covered only jointly; the single cycle rule with unique coverage (\texttt{lb-C1}) holds exactly the 2 Cycles-unique mutants), so the families' overlap is not an artifact of aggregation.

The exact paired McNemar tests over the 86 mutants replace eyeball comparisons (Table~\ref{tab:mcnemar}), with Holm-adjusted $p$-values across the family of eight contrasts: the reference configuration differs, by construction, from the generic one, and significantly from the intra-family reduction, the Layering removal, the Modularity removal, and the Cycles-only direction reversal---but the removal of the DIP family and of the Cycles family remain \emph{not distinguishable} from the reference. The paired significance floor makes the per-mutant power boundary explicit (a one-directional effect must span at least 6 of 86 mutants for two-sided 5\% significance), and reporting the null results is deliberate.

Because mutants within a system share architecture, rule definitions, and operator applicability, the paired tests' independence assumption is only partially satisfied. Table~\ref{tab:persys} reports the discordant counts per system for the principal contrasts and the exact cluster sign-flip permutation test at the system level (all $2^5=32$ sign patterns over the five grid systems). The discordances are \emph{not} concentrated in single systems---the largest contrast (Layering removal, $b=17$) spreads over four of the five systems, the Modularity removal likewise over four---so the effects are not single-system artifacts. But the cluster-exact analysis yields a hard bound: the smallest attainable two-sided $p$ with five systems is $0.0625$, and the observed sign-flip $p$-values range from $0.0625$ to $1.00$ (Table~\ref{tab:persys}). Under full system-level exchangeability \emph{no} configuration contrast reaches conventional significance; all grid-level conclusions are therefore corpus-conditional, and the paper withholds any population-level claim about configurations.

\begin{table}[htbp]
\centering
\caption{Exact paired McNemar tests over the 86 grid mutants (unit: mutant; same mutants under two configurations), with Holm-adjusted $p$-values across the family of eight contrasts. $b$ counts mutants detected only under the first configuration, $c$ only under the second. The paired significance floor is $b\geq6$ at $n=86$; the cluster-exact bound is given in Table~\ref{tab:persys}.}
\label{tab:mcnemar}
\footnotesize
\setlength{\tabcolsep}{5pt}
\begin{tabular}{@{}L{4.35cm} c c c c L{4.05cm}@{}}
\toprule
\textbf{Contrast} & $b$ & $c$ & \textbf{exact $p$} & \textbf{Holm $p$} & \textbf{Reading} \\
\midrule
C2 vs.\ C1 & 86 & 0 & $2.6\times10^{-26}$ & $2.1\times10^{-25}$ & generic collapse, by construction \\
C2 vs.\ C3-F w/o Layering & 17 & 0 & $1.5\times10^{-5}$ & $0.00011$ & significant per mutant \\
C2 vs.\ C3-F w/o Modularity & 16 & 0 & $3.1\times10^{-5}$ & $0.00018$ & significant per mutant \\
C2 vs.\ C3-P & 13 & 0 & $0.00024$ & $0.0012$ & significant per mutant \\
C3-P vs.\ C3-F w/o Cycles & 2 & 13 & $0.0074$ & $0.030$ & reversed direction \\
C2 vs.\ C3-F w/o DIP & 5 & 0 & $0.0625$ & $0.19$ & not distinguishable \\
C3-P vs.\ C3-F w/o Layering & 13 & 9 & $0.52$ & $1.00$ & not distinguishable \\
C2 vs.\ C3-F w/o Cycles & 2 & 0 & $0.50$ & $1.00$ & not distinguishable \\
\bottomrule
\end{tabular}
\end{table}

\begin{table}[htbp]
\centering
\caption{Per-system discordant counts ($b$: mutants detected only under the first configuration of each contrast) and the exact cluster sign-flip permutation test at the system level (all $2^5=32$ sign patterns; two-sided). With five grid systems the smallest attainable two-sided $p$ is $0.0625$, so no contrast is claimed as a population-level effect. Systems: lb layered-bank, hx hexagonal-orders, pc spring-petclinic, edw event-driven-warehouse, mcr modular-crm.}
\label{tab:persys}
\footnotesize
\begin{tabular}{@{}l c c c c c c@{}}
\toprule
\textbf{Contrast} & \textbf{lb} & \textbf{hx} & \textbf{pc} & \textbf{edw} & \textbf{mcr} & \textbf{sign-flip $p$} \\
\midrule
C2 vs.\ C3-P & 2 & 5 & 2 & 2 & 2 & $0.0625$ \\
C2 vs.\ C3-F w/o Layering & 2 & 0 & 4 & 6 & 5 & $0.125$ \\
C2 vs.\ C3-F w/o Modularity & 0 & 5 & 2 & 4 & 5 & $0.125$ \\
C2 vs.\ C3-F w/o DIP & 2 & 0 & 0 & 3 & 0 & $0.50$ \\
C2 vs.\ C3-F w/o Cycles & 2 & 0 & 0 & 0 & 0 & $1.00$ \\
\bottomrule
\end{tabular}
\end{table}

The 0/86-to-86/86 span has a mechanical explanation, read directly from the pinned C1 definition: a scope mismatch, not a tool failure. The generic configuration consists of six convention-based pattern rules over common package names, and the corpus systems do not follow these conventions. Every one of the 86 proven violations breaches a system-specific constraint---a permitted direction between \emph{named} layers, a port--adapter boundary, a specific module boundary---and therefore falls outside what any of the six generic patterns can express. The same engine, on the same corpus, with the same ground truth, moves from 0/86 to 86/86 purely by changing the rule language in which the configuration is written. An unqualified ``tool accuracy'' number is undefined---detection is a property of the tool--configuration--contract triple, and only the triple can be measured.

Why does Modularity contribute 16 unique detections while Cycles contributes 2? The answer is the overlap structure of the violation space: a reverse edge in a layered system breaches a permitted-direction rule \emph{and} closes a module cycle with one physical edit---the same dependency realizes two families at once (the three-attribution-concepts situation of Section~\ref{ssec:criteria}). Encapsulation and boundary violations are visible only through boundary rules, which is why Modularity holds a large unique contribution; DIP violations are largely subsumed by layering rules; and cycle detections are so thoroughly co-covered that their unique contribution is zero. Removing a family therefore loses fewer detections than its standalone coverage suggests---overlap, not replacement, dominates the rule space---but the finding-level losses show where the real cost falls: on the \emph{reporting} side, not the mutant-count side. A rule set that concentrates on one family, however comprehensive, structurally cannot see the families it lacks.

\emph{Answer to RQ2.} Strongly conditional, now with statistical standing. Raw finding detection spans the full range across the configuration matrix (Table~\ref{tab:grid}); the ablation decomposes the corpus into unique family contributions (17, 2, 16, 5) plus 46 multi-family mutants, cross-checked against the removal runs; and the sweeps show the cycle family's detection collapsing from 48 to 4 mutants with one threshold step. The exact paired tests with Holm correction establish which contrasts the corpus can and cannot resolve: Layering and Modularity removals are significant, Cycles and DIP removals are not distinguishable, and the exact cluster sign-flip analysis bounds all grid conclusions to corpus-conditional statements ($p\geq0.0625$ with five systems). Configuration and rule-family composition are first-order determinants of measured tool performance under a fixed ground truth. The expansion-grid component of these values is model-evaluated; the executed re-validation confirms its reference, generic, and cycle-family values exactly and delivers the executed single-family values (28/11/17/12 over the E2 corpus, against the recorded 17/11/12/5) alongside the record, the difference being co-firings the recorded model did not evaluate.

\subsection{RQ3: Engine transfer, agreement, and rule semantics}\label{ssec:engine}

The frozen rule set was ported to jQAssistant's rule-expression model---queries over a persisted graph model---and the second engine was evaluated under its evaluated rule scope, with every state checkpointed and every finding recorded (S7). The second-engine evaluation preserves the corpus, the oracle, and the selected configuration semantics, but covers only the reference configuration C2 and the applicable C3-S single-family configurations rather than the complete ArchUnit configuration grid; the engine comparison is interpretable within that covered scope, and the accounting of Table~\ref{tab:accounting-exec} keeps the engines' volumes apart by scope. The expansion grid contributes its 170 slot evaluations under the same plan (S13), so the cross-engine record is reported at two declared levels: the frozen core (229 comparable slots) and the combined grid corpus (399).

The cycle-related comparison contains three analyses of recorded outputs and two later executions. \emph{Experiments 1 and 2} report each engine's native results: the first engine's harness rule implements the contract-specified modular-cycle semantics (Section~\ref{ssec:cyclesemantics}), and the second engine's output is its native, as-recorded output under its own package-level cycle construct. \emph{Experiment 3} re-evaluates those records under the contract-specified cycle semantics, applied symmetrically to \emph{both} engines' recorded outputs; no tool is run in this step. It is a retrospective re-derivation, and one asymmetry is inherent and declared: the first engine's rule \emph{was} an implementation of the contract definition, the second engine's was not, so a comparison of implementations of the same semantics exists only between Experiment 1 and a hypothetical re-implementation, not between the engines as recorded. \emph{Executed Steps 4 and 5} run the delivered rules and the later SCC-faithful rules, respectively---the audit re-execution and the SCC-closure execution. The five stages' results are never blended, the conclusions are bounded to the two recorded implementations and to a contract-side evaluation rather than to either engine as a product, and both executed steps are reported in full in Appendix~A.5 of the supplementary material. Figure~\ref{fig:cyclestages} summarizes these stages.

The two executed steps, in brief. The audit re-execution (fourth step) ran the delivered jQAssistant CLI and store from the delivered environment over 40 of the 52 frozen-core states---spring-petclinic is excluded because its sources require \texttt{jakarta.persistence}, which the delivered environment does not contain---with each state freshly compiled and analyzed under the delivered direct-pair rule files; over the 31 cycle-bearing states among the 40 executed, those rules detect 27, the four misses being exactly the three-module cycles that direct-pair rules do not close (S18; Table~A.3 of the supplementary material). The SCC-closure execution (fifth step) ran both engines under newly written, SCC-faithful rules over freshly compiled states---54 of the 55 frozen-core states (the eligible spring-petclinic mutation states included; the spring-petclinic baseline state excluded because its compilation required the Spring dependency stack), plus the 36 expansion states under researcher-operationalized rule sets---and the result is complete agreement in the strongest available form: all 37 cycle-bearing states are detected by both engines (four-cell 37/0/0/0, including all four three-module states the direct-pair rules missed), the reference-configuration verdict agreement is 54/54, no baseline produces a finding on either engine, the first engine's fresh run reproduces the frozen grid exactly, and the all-classes attribution is identical at the class level on all 37 cycle states (Jaccard 1.000; the direct-pair rules had reached 0.901). The four direct-pair misses are the reason the final execution exists: they demonstrate the semantics gap---direct two-module cycles versus the transitive SCC closure the contract semantics require---and, within this corpus, the recorded disagreement is explained by that semantics gap, not by a difference between the tools as such.

Figure~\ref{fig:cyclestages} summarizes the four layers and their record
versus execution status.
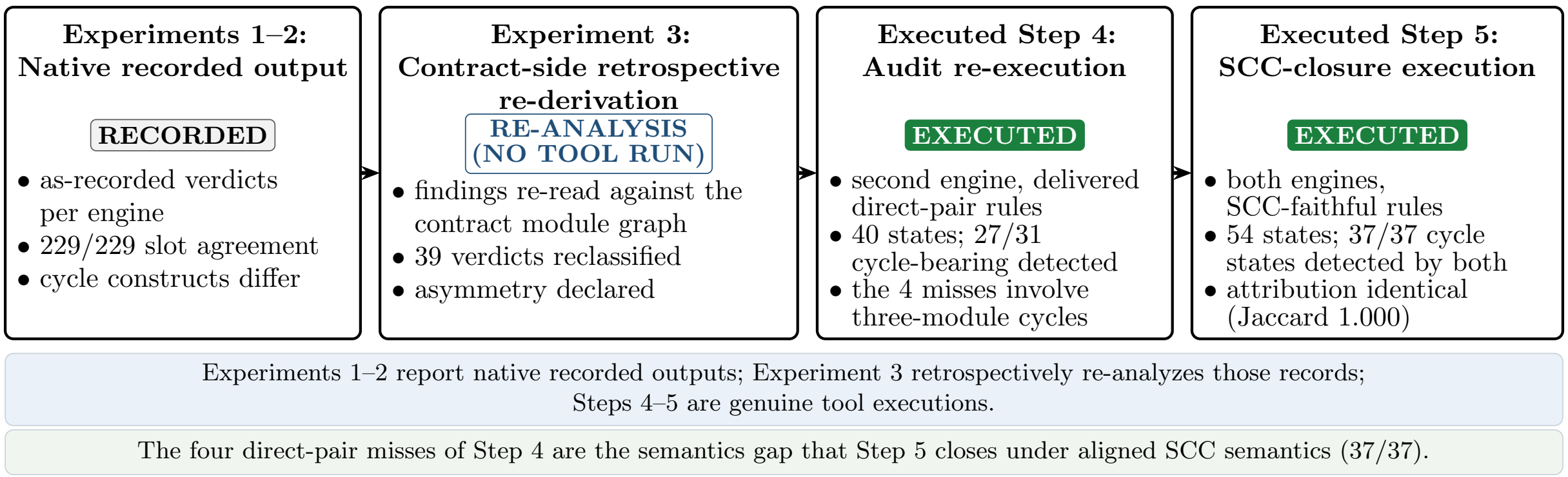
\begin{figure}[t]
\centering
\resizebox{\textwidth}{!}{%
\begin{tikzpicture}[x=1cm,y=1cm,>={Stealth[length=2.4mm]}]
\hyphenpenalty=10000\exhyphenpenalty=10000


\node[draw=black, line width=1.0pt, rounded corners=3pt, fill=white, minimum width=4.55cm, minimum height=4.25cm] (s1) at (2.475,4.175) {};
\node[align=center, font=\small\bfseries, anchor=north, text width=4.25cm] at (2.475,6.22)
      {Experiments 1--2:\\Native recorded output};
\node[font=\footnotesize\bfseries, text=black, fill=grayfill, draw=panelgray, rounded corners=2pt, inner sep=2.6pt] at (2.475,4.66) {RECORDED};
\node[align=left, font=\small, anchor=north, text width=4.25cm] at (2.475,4.36)
      {$\bullet$ as-recorded verdicts\\ \phantom{$\bullet$} per engine\\
       $\bullet$ 229/229 slot agreement\\
       $\bullet$ cycle constructs differ};

\node[draw=black, line width=1.0pt, rounded corners=3pt, fill=white, minimum width=5.35cm, minimum height=4.25cm] (s2) at (7.675,4.175) {};
\node[align=center, font=\small\bfseries, anchor=north, text width=5.05cm] at (7.675,6.22)
      {Experiment 3:\\Contract-side retrospective\\re-derivation};
\node[font=\footnotesize\bfseries, text=ambaccent, draw=ambaccent, rounded corners=2pt, inner sep=2.1pt, align=center] at (7.675,4.55) {RE-ANALYSIS\\[-2pt] (NO TOOL RUN)};
\node[align=left, font=\small, anchor=north, text width=5.05cm] at (7.675,4.22)
      {$\bullet$ findings re-read against the\\ \phantom{$\bullet$} contract module graph\\
       $\bullet$ 39 verdicts reclassified\\
       $\bullet$ asymmetry declared};

\node[draw=black, line width=1.0pt, rounded corners=3pt, fill=white, minimum width=4.55cm, minimum height=4.25cm] (s3) at (12.875,4.175) {};
\node[align=center, font=\small\bfseries, anchor=north, text width=4.25cm] at (12.875,6.22)
      {Executed Step 4:\\Audit re-execution};
\node[font=\footnotesize\bfseries, text=white, fill=ambergreen, rounded corners=2pt, inner sep=2.6pt] at (12.875,4.66) {EXECUTED};
\node[align=left, font=\small, anchor=north, text width=4.25cm] at (12.875,4.36)
      {$\bullet$ second engine, delivered\\[-2pt] \phantom{$\bullet$} direct-pair rules\\[-2pt]
       $\bullet$ 40 states; 27/31\\[-2pt] \phantom{$\bullet$} cycle-bearing detected\\[-2pt]
       $\bullet$ the 4 misses involve\\[-2pt] \phantom{$\bullet$} three-module cycles};

\node[draw=black, line width=1.0pt, rounded corners=3pt, fill=white, minimum width=4.75cm, minimum height=4.25cm] (s4) at (17.775,4.175) {};
\node[align=center, font=\small\bfseries, anchor=north, text width=4.45cm] at (17.775,6.22)
      {Executed Step 5:\\SCC-closure execution};
\node[font=\footnotesize\bfseries, text=white, fill=ambergreen, rounded corners=2pt, inner sep=2.6pt] at (17.775,4.66) {EXECUTED};
\node[align=left, font=\small, anchor=north, text width=4.45cm] at (17.775,4.36)
      {$\bullet$ both engines,\\[-2pt] \phantom{$\bullet$} SCC-faithful rules\\[-2pt]
       $\bullet$ 54 states; 37/37 cycle\\[-2pt] \phantom{$\bullet$} states detected by both\\[-2pt]
       $\bullet$ attribution identical\\[-2pt] \phantom{$\bullet$} (Jaccard 1.000)};

\draw[->, line width=1.4pt] (4.75,4.175) -- (5.00,4.175);
\draw[->, line width=1.4pt] (10.35,4.175) -- (10.60,4.175);
\draw[->, line width=1.4pt] (15.15,4.175) -- (15.40,4.175);

\node[draw=rulegray, rounded corners=3pt, fill=gtlane, align=center, font=\footnotesize,
      minimum width=19.95cm, minimum height=0.86cm, anchor=north] at (10.175,1.87)
      {Experiments 1--2 report native recorded outputs; Experiment 3 retrospectively re-analyzes those records;\\ Steps 4--5 are genuine tool executions.};
\node[draw=rulegray, rounded corners=3pt, fill=toollane, align=center, font=\footnotesize,
      minimum width=19.95cm, minimum height=0.50cm, anchor=north] at (10.175,0.89)
      {The four direct-pair misses of Step 4 are the semantics gap that Step 5 closes under aligned SCC semantics (37/37).};

\end{tikzpicture}%
}
\caption{The cycle-semantics comparison, reported as three recorded experiments and two executed steps, never blended (Section~\ref{ssec:engine}; full reports in Appendix~A.5 of the supplementary material). A re-derivation re-reads recorded output; an execution runs a tool; the paper never reads one as the other.}
\label{fig:cyclestages}
\end{figure}

Under the native record (Experiments 1 and 2), the two engines return the same verdict on \emph{every} comparable frozen-core slot: 229/229 agreement, with 151 joint detections (65.94\%) and 78 joint misses (34.06\%), and no disagreement in either direction (Table~\ref{tab:crossengine}). Native verdict agreement is therefore perfect---and, by itself, uninformative about whether the engines measure the same construct, which is exactly what the three experiments separate.

When detection is defined contractually (the semantics-conditioned reading of Experiment 3), the three quantities that evaluation practice collapses into the word ``agreement'' come apart, and Table~\ref{tab:crossengine} reports each at its unit. \emph{Verdict agreement} is the proportion of comparable slots on which the two engines return the same verdict, either way: 190/229 $=$ 82.97\% on the frozen core. \emph{Joint detection} is the proportion of comparable slots that both detect: 112/229 $=$ 48.91\%. \emph{Joint miss} is the proportion that both miss: 78/229 $=$ 34.06\%. The remainder is \emph{disagreement}: 39/229 $=$ 17.03\%, all of it in one direction (only ArchUnit detects). Three readings follow. First, high agreement is not, by itself, a quality signal: 41\% of the 190 agreements (78 slots) are agreements on missing, and an evaluator who quoted only the 82.97\% would hide that the engines jointly miss a third of the slot space. Second, the concepts are not interchangeable---joint detection answers ``how much do both tools see,'' verdict agreement answers ``how often do they behave alike,'' and the paper never divides one by the other. Third, the native and semantics-conditioned records must be read together: the native 229/229 shows that both engines flag the same mutants, the semantics-conditioned record shows what those flags mean, and neither number substitutes for the other.

The semantics-conditioned four cells of the frozen core are: both detect 112, only ArchUnit 39, only jQAssistant 0, both miss 78. The symmetric contract-side evaluation (Experiment 3) explains how this record arises from the native one without adopting either engine as the standard: the first engine's 4{,}284 native cycle findings attribute to classes of the participating modules---every finding sits in a strongly connected component of at least two modules of the contract graph (3{,}808 two-module, 476 three-module; S18)---whereas the second engine's 369 native cycle-rule findings attribute to single-module class sets, and in \emph{none} of the 37 states carrying port cycle findings do those findings' source classes span two or more modules of the contract graph (S17). Under the contract-specified semantics the port's package-level cycle findings therefore cannot establish a modular-cycle detection, and the second engine's Cycles-family verdicts are re-derived from its own recorded output: slots whose detection rested on cycle-rule findings alone are recorded as not-detected. The re-derivation flips exactly 39 slots---37 Cycles-only slots plus the 2 reference-configuration slots of the two Cycles-unique mutants, which hold \emph{only} cycle-rule findings---and this semantics-conditioned record is reported throughout the paper alongside the native one (S7, with the original recorded output preserved alongside the correction and its rationale). At the reference configuration itself, the engines agree natively on 52 of 52 slots and on 50 of 52 (96.2\%) under the contract semantics; the two exceptions are the two Cycles-unique mutants, and they are the only C2-level disagreements anywhere in the record. The asymmetry declared above is the honest boundary of this analysis: the first engine's rule was built to the contract definition, the port's was not, and the audit re-execution of the second engine under the delivered direct-pair rules (Appendix~A.5 of the supplementary material; S18) executes one such re-implementation and simultaneously bounds it: the delivered rules implement direct two-module cycles rather than the SCC closure. The SCC-closure execution (Appendix~A.5 of the supplementary material, Table~A.4 of the supplementary material) then completes the symmetric comparison under identical conventional semantics---and finds complete verdict and class-level agreement.

\begin{table}[htbp]
\centering
\caption{The cross-engine record (RQ3), stated at the comparison-slot unit. The native block reports each engine's as-recorded output; the semantics-conditioned block reports the contract-specified reading applied to both engines' recorded outputs. Verdict agreement, joint detection, and joint miss are separate concepts and are never averaged or substituted, and neither block substitutes for the other. Frozen-core records from S7 (native from the preserved original output; semantics-conditioned from the v3.1 correction); the combined record adds the expansion grid's 170 slot evaluations (S13).}
\label{tab:crossengine}
\footnotesize
\setlength{\tabcolsep}{5pt}
\begin{tabular}{@{}L{5.4cm} L{4.55cm} L{4.55cm}@{}}
\toprule
 & \textbf{Frozen core (229 slots)} & \textbf{Combined grid (399 slots)} \\
\midrule
\multicolumn{3}{@{}l}{\emph{Native record (as recorded; Experiments 1--2)}} \\
Both detect (joint detection) & 151 (65.94\%) & --- \\
Only ArchUnit detects & 0 & --- \\
Only jQAssistant detects & 0 & --- \\
Both miss (joint miss) & 78 (34.06\%) & --- \\
Verdict agreement & 229/229 $=$ 100\% & --- \\
\midrule
\multicolumn{3}{@{}l}{\emph{Semantics-conditioned record (contract-specified reading; Experiment 3)}} \\
Both detect (joint detection) & 112 (48.91\%) & 180 (45.11\%) \\
Only ArchUnit detects & 39 (17.03\%) & 50 (12.53\%) \\
Only jQAssistant detects & 0 & 0 \\
Both miss (joint miss) & 78 (34.06\%) & 169 (42.36\%) \\
\midrule
Verdict agreement & 190/229 $=$ 82.97\% & 349/399 $=$ 87.47\% \\
C2-slot agreement & \multicolumn{2}{c}{50/52 $=$ 96.2\% (frozen core)} \\
Cohen's $\kappa$ (slots; per-engine detected / not-detected) & 0.662 ($p_o$ 0.830, $p_e$ 0.497) & 0.753 ($p_o$ 0.875, $p_e$ 0.493) \\
Disagreements, by configuration & 2 (C2) $+$ 37 (Cycles-only) & 2 (C2) $+$ 48 (Cycles-only) \\
D1\_NA slots (excluded by recorded per-slot rule-scope criterion) & 31 & 31 (expansion systems: none) \\
\bottomrule
\end{tabular}
\end{table}

Outside the Cycles family, the verdicts are cell-wise identical: joint detection decomposes as $112 = 50+41+0+17+4$ by configuration, each term matching the first engine's own detection count for that configuration except at C2 (50, not 52); joint miss decomposes as $78 = 11+15+16+36$, each term the corresponding single-family run's non-member count. The mechanism is that the port implements the \emph{same} rule semantics as the first engine for the three non-cycle families, so a slot's verdict is fixed by whether any rule of the enabled family covers the mutant. The Cycles family is the exception that makes the study's point: there the port's construct (a package-level, per-path cycle report) and the final modular-cycle semantics (a module-graph component of at least two modules, all-classes attribution) are different definitions of ``cycle,'' and the verdicts diverge on every one of the 37 Cycles-only slots. The expansion record sharpens the same structure: all 11 of its disagreements are Cycles-only slots (48 Cycles-only disagreements in the combined record), and the combined $\kappa$ rises to 0.753 precisely because the expansion corpus adds agreement-heavy non-cycle slots. Agreement, in other words, is \emph{semantics-conditional}: it is not a property of ``the two tools'' but of the two tools \emph{given agreed rule semantics}, and it collapses exactly where the semantics diverge. The $\kappa$ values are reported with their unit (comparison slot), their labels (per-engine detected / not-detected under the final semantics), and both marginal-based quantities ($p_o$, $p_e$), because a coefficient without them is uninterpretable; the empty only-jQAssistant cell makes the marginal asymmetry explicit.

Of the 260 planned frozen-core slots, 31 are excluded as D1\_NA, and their concentration and consequences are recorded rather than left implicit. The exclusions fall in exactly two (system, configuration) cells: 19 layered-bank mutants under the Modularity-only configuration (the layered-bank contract contains no Modularity rule) and 12 spring-petclinic mutants under the DIP-only configuration (no DIP rule)---and the ArchUnit side of these same cells is N/A in the grid for the identical reason, so the exclusion is symmetric between the engines. The criterion is structural (contract composition, fixed before any verdict comparison), not outcome-based; the excluded slots carry no verdict on either side, so they cannot bias the agreement toward or away from concordance. The agreement figures are therefore valid for the declared comparable-slot population (229 of 260) and are not generalized to all planned slots (S7, per-slot records; S17).

The two engines report under different models, and their finding inventories are reported side by side, never as scores. ArchUnit's recorded finding set over the frozen-core evaluation comprises 680 findings (53 primary, 52 secondary-valid, 575 consequential-unproven; S4); jQAssistant's comprises 435 raw findings, of which 66 are valid under the final semantics (31 primary, 35 secondary-valid, 0 consequential) while 369 cycle-rule findings are semantics-invalid under it (163 of them on mutant source classes; S7). The counts are properties of the reporting models---and, for the second engine, of the semantics under which validity is read---and neither count is evidence of superiority. Where a tool's attribution differs from the oracle record, the divergence is recorded as data, never resolved by redefining the oracle.

\emph{Answer to RQ3.} Conditionally, and at two levels. Natively, the port's verdicts are cell-wise identical to the first engine's on every comparable slot (229/229; 52/52 at the reference configuration). Yet the two engines' cycle findings implement different constructs. Under the contract-specified modular-cycle reading, the port's 369 native cycle findings attribute to single-module class sets (0 of 37 states span two modules); this produces 39 semantics-conditioned disagreements on the frozen core, all in the Cycles family, and 50/52 (96.2\%) agreement at the reference configuration. The informative quantities are the three experiments' records read together (native agreement; symmetric contract-side attribution; the semantics-conditioned record), the scope (31 D1\_NA slots, structurally excluded on both engines), the reporting models (680 vs.\ 435 raw; 66 of the 435 valid under the final semantics), and the convention-dependent finding validity (53/680 vs.\ 105/680; Section~\ref{ssec:adjudication}). The divergence conclusions are bounded to the two recorded implementations and to a retrospective re-derivation whose asymmetry is declared---the re-derivation re-reads recorded outputs and runs no tool. The two executed steps then bound the implementation side: the audit re-execution (S18; Appendix~A.5 of the supplementary material) runs the second engine under the delivered direct-pair rules---27 of 31 cycle-bearing states detected, the four misses being exactly the three-module cycles those rules do not close---and the SCC-closure execution (Table~A.4 of the supplementary material) closes the loop: with the same conventional semantics implemented on both engines, cycle verdicts agree on every state (37/37 over the 54 executed states) and the all-classes attribution is identical (Jaccard 1.000). Within this corpus, the recorded disagreement is explained by the different operational semantics of the two recorded cycle-rule implementations, not by the engines as such.

\subsection{RQ4: Reliability, false-positive behavior, and attribution precision}\label{ssec:controls}

Table~\ref{tab:controls} reports the battery of Section~\ref{ssec:controls-design}: 150 permitted structures evaluated under both instruments. Under the final modular-cycle semantics, the first engine reports no finding on any of the 150 controls: the observed rates are the primary result---0/150 pooled, and 0/40, 0/40, 0/40, 0/30 by family (Layering, Cycles, Modularity, DIP)---together with the battery's stated coverage (permitted-direction dependencies, allowed public-API accesses, intra-module package cycles, acyclic cross-module dependencies, in-layer concrete dependencies). The Wilson intervals (Table~\ref{tab:controls}) are reported as \emph{model-based} binomial intervals under a hypothetical sampling model: the controls are deliberately selected coverage, not a random sample from a defined population, so the intervals bound what a binomial model would imply and do not establish a population false-positive rate below any threshold. The second engine's ported cycle rules, evaluated on the same battery, fire on 32 of the 40 Cycles-family controls---all 32 being permitted intra-module package cycles---and on none of the other families' controls (pooled 32/150; intervals in Table~\ref{tab:controls}). The battery thus converts the semantics divergence of RQ3 from a verdict-level observation into a measured false-positive behavior: under package-level cycle semantics, four of five permitted intra-module cycle structures are reported as violations; under the final modular-cycle semantics, none is.

\begin{table}[htbp]
\centering
\caption{The negative-control battery: 150 permitted structures, evaluated under both instruments (S14). Wilson 95\% intervals are reported because the battery is a stated coverage, not a population sample. The 32 Cycles-family false positives of the port are all permitted intra-module package cycles.}
\label{tab:controls}
\footnotesize
\setlength{\tabcolsep}{4pt}
\begin{tabular}{@{}l c c c c c@{}}
\toprule
\textbf{Family} & \textbf{Controls} & \multicolumn{2}{c}{\textbf{ArchUnit (final semantics)}} & \multicolumn{2}{c}{\textbf{jQAssistant port (recorded semantics)}} \\
 & & false pos. & rate [CI] & false pos. & rate [CI] \\
\midrule
Layering & 40 & 0/40 & 0.00 $[0.000, 0.088]$ & 0/40 & 0.00 $[0.000, 0.088]$ \\
Cycles & 40 & 0/40 & 0.00 $[0.000, 0.088]$ & 32/40 & \textbf{0.80} $[0.652, 0.895]$ \\
Modularity & 40 & 0/40 & 0.00 $[0.000, 0.088]$ & 0/40 & 0.00 $[0.000, 0.088]$ \\
DIP & 30 & 0/30 & 0.00 $[0.000, 0.114]$ & 0/30 & 0.00 $[0.000, 0.114]$ \\
\midrule
\textbf{All} & \textbf{150} & \textbf{0/150} & \textbf{0.00 $[0.000, 0.025]$} & \textbf{32/150} & \textbf{0.21 $[0.155, 0.286]$} \\
\bottomrule
\end{tabular}
\end{table}

With controls on the false-positive side and the corpus on the detection side, the families can be scored at both levels (Table~\ref{tab:prf}). The quantity named \emph{precision} here is strictly finding-level attribution precision under the declared adjudication criterion: the fraction of a family's reference-configuration findings that are adjudicated valid (primary $+$ secondary-valid, with consequential findings counting as invalid at this level) \emph{for the injected violation}---not tool-level precision against a population of true and false structural relationships, and not mutant-level detection, both of which are separate quantities reported elsewhere. Recall is measured over mutants whose primary family is the family in question, detected under the intra-family reduction C3-P, where configuration sensitivity actually varies; F1 combines the two. Three families score cleanly (Layering 1.000 / 0.886 / 0.939; Modularity 1.000 / 0.750 / 0.857; DIP 1.000 / 1.000 / 1.000). The Cycles family does not: attribution precision 0.060 (48 valid of 800 cycle findings: 612 frozen-core and 188 expansion), recall 1.000, F1 0.113. The attribution distribution makes the number interpretable: the 800 findings represent exactly 48 unique mutants (every cycle member), with 8 to 23 findings per mutant (median 17)---a \emph{reporting amplification} of roughly 17 findings per violation, produced by the all-classes attribution of the final modular-cycle semantics, while finding-level validity is carried by the two to three findings per mutant whose evidence chain actually includes the injected edge. A finding can, moreover, describe a genuine structural cycle and still be attribution-invalid for a given violation---the 752 consequential findings describe real structure; they simply do not evidence \emph{that} violation.

\begin{table}[htbp]
\centering
\caption{Per-family attribution precision / recall / F1 over the grid corpus (E1$+$E2), with the finding-level decomposition (S16, S17). Attribution precision: valid findings (primary $+$ secondary-valid) over all family findings under C2 (consequential findings count as invalid at this level); this is a finding-level attribution quantity under the declared adjudication criterion, not tool-level precision. Recall: mutants of the family's primary set detected under C3-P. FPR: observed rate on the control battery (model-based Wilson intervals in the text).}
\label{tab:prf}
\footnotesize
\setlength{\tabcolsep}{4pt}
\begin{tabular}{@{}l c c c c c c c@{}}
\toprule
\textbf{Family} & \textbf{Primary} & \textbf{\makecell{Secondary-\\valid}} & \textbf{Consequential} & \textbf{\makecell{Attr.\\precision}} & \textbf{\makecell{Recall\\(C3-P)}} & \textbf{F1} & \textbf{\makecell{FPR\\(controls)}} \\
\midrule
Layering & 35 & 23 & 0 & 1.000 & 0.886 & 0.939 & 0/40 \\
Cycles & 21 & 27 & 752 & \textbf{0.060} & 1.000 & 0.113 & \textbf{\makecell{0/40 vs.\\32/40 (port)}} \\
Modularity & 12 & 0 & 0 & 1.000 & 0.750 & 0.857 & 0/40 \\
DIP & 5 & 0 & 0 & 1.000 & 1.000 & 1.000 & 0/30 \\
\bottomrule
\end{tabular}
\end{table}

Cycle detection is not architectural violation detection. The records of this study---the symmetric contract-side attribution divergence (RQ3), false positives on permitted structures, and attribution precision (Table~\ref{tab:prf})---converge on one conceptual claim: the existence of a cycle in a dependency graph is a structural fact, and whether it constitutes a violation of an architecture contract depends on the graph the rule reads (module graph vs.\ package graph), the level at which components are counted (the SCC threshold; recall the 48$\to$4$\to$1 sweep of Section~\ref{ssec:sensitivity}), the scope of edges (cross-module only or all), and the attribution of findings. Two engines can therefore both ``detect cycles'' while measuring different constructs, and a benchmark that counts cycle findings without fixing the semantics measures neither. This is the study's central empirical contribution: the semantics of a rule family, not the presence of the rule or the brand of the tool, is a first-order determinant of measured precision, false-positive behavior, and cross-engine agreement.

The masked population is quantified at its two declared levels (2/11 at the v3 external transfer level; 13/191 at the all-external level; Section~\ref{ssec:baseline}), with the 13 engine-side masking findings in one-to-one correspondence with the 13 masked mutants; the exact Fisher test finds no significant difference in masking incidence between the two external batches ($p=0.166$), which the paper reports as the absence of evidence of batch drift rather than as evidence of absence. Detection outcomes are reported as three separate estimands, never blended: \emph{differential detection among unmasked candidates} 257/264 $=$ 0.9735 (E1 52/52, E2 34/34, E3a 9/9, E3b 162/169); \emph{baseline-masking incidence} 13/277 among all candidates (13/191 external); and \emph{undetected among unmasked} 7/264 $=$ 0.0265. The former pooled quantity (257/277 $=$ 0.928) is retained only as a candidate-level \emph{differential yield}, renamed accordingly, because masked candidates are declared to be neither detections nor detection failures and therefore do not belong in a detection denominator. The reported interval for the unmasked estimand is the system-cluster bootstrap 95\% CI $[0.962, 0.990]$ (10{,}000 resamples of the eleven systems, mutant-weighted: each resampled system contributes its own candidate and unmasked counts), with the previous candidate-level interval $[0.899, 0.968]$ retained only for continuity and labeled as the superseded estimand. The disposition robustness under the documentation-first contract cross-validation (S17) is reported with the estimands above, with the support split stated in Section~\ref{ssec:baseline}; for the E3b entries these robustness labels apply to pattern-derived registers, per the executed extension.

\subsection{RQ5 (summary): operational test-preparation indicators}
\label{ssec:rq5-summary}

The exploratory AMIQ extension (Appendix~B of the supplementary material) answers RQ5: introducing
single reverse-edge violations raises the operational test-preparation burden
indicators of the affected side in all nine measured variants across three
systems, with host-side ripple contained at zero and target-side deltas in a
narrow recorded band. Three boundaries keep this from being read as an impact
claim: the indicators are operational test-preparation measures---properties of
a fixed suite under a fixed protocol---not direct measurements of testability
or maintenance cost; all nine variants realize one operator family in one
scenario, over two synthetic systems and one real system; and the target-side
values are largely fixed by the protocol design. The full
protocol, per-gate records, and the cross-project reading are reported in
Appendix~B of the supplementary material; the observational literature that frames such impact
claims is discussed in Section~\ref{ssec:disc-literature}.

\subsection{Finding Attribution and Adjudication Sensitivity}\label{ssec:adjudication}

The 53/680 and 105/680 quantities describe the ArchUnit finding-validity analysis, not the cross-engine agreement record; this subsection reports them as what they are: the sensitivity of finding validity and attribution to the adjudication convention, over one finding set. Three topics fix the analysis.

The origin of the comparison set. The set is the ArchUnit finding set recorded in S4 over the frozen-core evaluation: 680 findings, each one tool-reported violation at one location with an attributed rule and an attributed mutant. The set is a property of one engine's reporting model; no symmetric jQAssistant set is implied, and the second engine's own finding inventory is reported separately in Section~\ref{ssec:engine} (435 raw; 66 valid under the final semantics).

The two conventions and their effect. Under the \emph{strict} convention (\textbf{AC-1}), a finding counts as adjudicated-valid only if it is the finding on the mutant's source class under the mutant's target rule; 52 findings fail this test---each is a co-fired finding on the mutant's source class under another rule---giving 53/680. Under the \emph{post-adjudication} convention (\textbf{AC-2}), such a finding is validated against the adjudicated record's direct evidence of the injected edge, and under this convention 105 findings are valid (105/680). The remaining 575 findings are secondary-consequential, unproven: findings on classes other than the mutant's source class, valid under neither convention. The metric is \emph{Adjudicated Finding Validity}: a convention-sensitivity measure over one finding set, not a precision-like per-engine score, and neither convention redefines the oracle. The convention changes finding-level validity (53/680 vs.\ 105/680) but leaves mutant-level detection unchanged at 52/52: the 52 contested findings attach to 38 distinct mutants (S4), every one of which retains a Primary-valid finding under AC-1, so no mutant's validated detection depends on AC-2. At the reference configuration, the adjudication convention is therefore a reporting-level degree of freedom rather than a detection-level one; under reduced configurations it can matter (Section~\ref{ssec:ablation}), which is why conventions must still be reported.

Finding-level quantities are not detection rates. The two conventions operate at the finding level and cannot be substituted for mutant-level quantities: 53/680 is a finding-level fraction over one comparison set, while 86/86 (Section~\ref{ssec:sensitivity}) is a mutant-level raw-detection rate over the grid corpus, and one can never be re-labeled as the other. Under C2 the convention-dependence does not propagate to the mutant level; under the reduced configurations it can, so reduced-configuration validated rates must state their convention.

\emph{Reading.} Finding validity and attribution in this corpus are convention-conditional, and the conventions are explicit, pre-registered, and reported together; and finding-level attribution quantities are never compared across engines, whose inventories are products of two different reporting models over two different evaluated scopes---the deeper attribution problem being not the convention but the reporting model itself (Table~\ref{tab:prf}).

\subsection{Complementary Protocol Items and Execution Status}\label{ssec:complementary}

\begingroup\sloppy This subsection records the execution status of the complementary protocol items. Three studies---the implementation-form study, the extraction-quality study, and the legacy replication---were \emph{not executed}: they remain designed-not-executed with their fixed dimensions (S5/S8), they provide no quantitative results, and no quantitative claim in this manuscript rests on them. The 150-control negative-control battery, by contrast, \emph{was executed} in its full form and is reported as a first-class RQ4 result in Section~\ref{ssec:controls}---not as an excluded or unreported check. The reduced comment-only edit control was executed as an instrument check only (S5: oracle clean before and after, graph identical).\par\endgroup

The pre-registered human validation remains a three-assessor, sealed-kit study (24-item kit sealed; 0 of 3 assessors recruited to date); until all three reviews are received and unsealed, no inter-rater agreement is claimed or implied. An exploratory AI-assisted single-rater pilot (HV-P1) was executed to prepare that study; it is not a human study, it carries no weight in the claims of this section or any other, and its label--construct mismatch diagnostic is documented with the pilot record (S11) in Appendix~A.6 of the supplementary material.


\section{Discussion}\label{sec:discussion}

\subsection{What the results mean for conformance evaluation}\label{ssec:disc-found}

Section~\ref{sec:results} reports what was measured; this section discusses what it means for evaluation practice. Five messages follow, one per finding.

Finding counts are not detection. The Cycles family dominated the finding inventory yet contributed almost nothing that other families do not already contribute: an evaluation that counted findings would have overestimated this family's value in both directions at once---too many findings, too little unique detection. A report, in this corpus as in the observational literature, is a claim awaiting attribution: Esposito et al.\ find that a third of static-analysis warnings do not co-occur with any investigated architectural smell~\cite{esposito2025}, and Lenarduzzi et al.\ find that six static-analysis tools agree far less often than their shared vocabulary suggests~\cite{lenarduzzi2023}.

Detection is a property of the tool--configuration--contract triple. Across configurations of one engine over one corpus, measured detection spans the full range: the collapse under generic rules is a scope mismatch between two rule languages, not a tool degradation, and the reference ceiling is a design-expected outcome of one-to-one rule derivation. Adopting a conformance tool therefore means adopting, and pinning, a configuration---and every reported detection number should state its configuration.

Rule semantics are a first-order factor with measurable consequences. The same contract family, under two operational cycle semantics, produced opposite false-positive behavior on permitted structures, a large precision difference, and every recorded cross-engine disagreement. ``Do two tools agree?'' is not a well-posed question until the rules' semantics are fixed and stated; agreement is semantics-conditional. The finding has a constructive face: once both engines implemented the same SCC semantics, the recorded disagreement disappeared---in the executed cycle-rule comparisons, aligning the rule semantics removed the observed detection and class-attribution discrepancy. This supports a semantics-based explanation for the disagreement in this corpus; it does not establish that the two tools cannot differ under other rules or systems.

Agreement and accuracy are different quantities, and high agreement is not quality. A large share of the frozen core's verdict agreements are agreements on missing, and the cross-engine record is radically asymmetric at the margin: two rule texts, two constructs, one verdict. Cross-tool agreement, quoted without semantics and attribution, measures nothing about which construct---if either---matches the intended architecture.

Pre-existing findings reshape what detection can mean. On real systems, some validated violations cannot be attributed differentially at all, because the engine's own baseline already reports the same rules on the same source class. A naive evaluation would count these as detections. The three-outcome criterion and the masked metric record them as what they are. A violation backlog that is not qualified against the documented architecture cannot distinguish inherited from new violations.

A closing observation applies the paper's own principle to itself: a result should not be accepted merely because an independent-looking measurement reports it. This study has therefore subjected its own central constructs---the contracts, the cycle semantics, the attribution conventions---to declared cross-validation or explicit bounding, and records what remains unvalidated (Section~\ref{sec:threats}).

\subsection{Relation to the observational and refactoring literature}\label{ssec:disc-literature}

The impact findings are consistent with, and bounded by, the observational literature. The smell-maintainability study of~\cite{smellsmaint2025} found architectural smells negatively associated with testability but not consistently with modularity, and warned that project size confounds the relationship. Our within-project paired design controls for time-invariant project-level characteristics when comparing each baseline with its variant under a fixed protocol; it does not control for differences between projects, which is why the deltas are read as protocol-level evidence and the cross-project reading is a replication of the pattern, not a between-project comparison. Gnoyke et al.\ document how such smells persist and transform across versions~\cite{gnoyke2024}, and Bochicchio et al.\ link them to concentrated co-change through a continuous technical-debt pipeline~\cite{bochicchio2025}; both are observational designs whose conclusions our controlled introductions complement from the other direction.

The refactoring study of~\cite{arcellifontana2026} measures the effect of \emph{removing} architectural problems; we measure the effect of \emph{introducing} them in minimal, proven form. The two designs differ in unit and analysis; their directions are consistent, so the evidence is complementary rather than equivalent. The semantics finding, finally, gives the precision-recall debate of the mining literature (e.g., ArchLint's 46.7\% precision~\cite{maffort2013}) a structural mechanism: when a rule family's reporting model attributes to every class of a violated structure, finding-level precision collapses without any change in detection capability.


\section{Threats to Validity}\label{sec:threats}

This section bounds every claim in the paper, organized into five validity classes. For each threat we state the possible effect, the mitigation applied, and the residual limitation.

\subsection{Construct validity}\label{ssec:threat-construct}

\emph{Impact indicators.} The indicators T1--T5 are operational test-preparation burden indicators: they measure properties of a fixed suite, not the testability attribute itself (Section~B.2 of the supplementary material). T4 is ordinal by construction; an indicator's direction is not self-interpreting; and the five indicators are extracted from one fixed instrument, not five independent constructs. The compound term ``testability cost'' is avoided throughout. M3 counts static referencers in the compile-dependency closure of the edited class---a static preview of recompilation reach, not maintainer effort.

\emph{Detection quantities.} The grid quantities are raw finding detection; validated mutation detection requires the adjudicated finding-level record, and the paper claims nothing in between (Section~\ref{ssec:criteria}). The attribution precision of Table~\ref{tab:prf} is a finding-level quantity under a stated validity convention, not a tool-level precision score.

\emph{Oracle operationalization.} The oracle operationalizes ``real violation'' as a provable breach of a documented architecture contract; systems without documented architectures fall outside this operationalization, which is why the external systems were selected for documented architectures. Mutant acceptance separates oracle admission from tool measurability; the recorded BC taxonomy discloses that the M1 probe-field form is BC-1 for seven of eight operators and the MOD-03 M2 form is BC-3 (runtime equivalence unexamined).

\emph{Contract provenance---the principal unresolved limitation.} For the generated systems the designed contract is the reference by construction. For spring-petclinic the contract is researcher-derived from the observed structure: a standing circularity that a re-derivation verifies internally but cannot break, and the S17 pass does not cover the frozen-core systems. The binding mitigation is the pre-registered \emph{Independent Architecture Contract Validation}, which has \emph{not been executed}; until it is, all contract-relative statements are bounded to the internal-consistency reading. A documentation-first second pass (S17) bounds the external contracts from the record side: of the 29 external rules, 17 are directly re-derived from the documentation, 10 are supported at coarser granularity, and 2 are researcher operationalizations, with the corresponding disposition split stated in Section~\ref{ssec:baseline}. The second pass was performed by the same research group: it \emph{bounds} the contract dependence, it does not \emph{resolve} it. The manuscript's claim is accordingly limited to mechanically verified compliance with researcher-operationalized contracts---not architectural ground truth in an independent sense.

\subsection{Internal validity}\label{ssec:threat-internal}

\emph{Impact measurement.} The impact measurements could reflect the apparatus rather than the violation. Three pre-registered controls bound this: the placebo control (a comment-only edit of the same host file moves no metric), the determinism control (repeated runs produce byte-identical outputs; for the Maven-built system, byte-identical extracted metrics rather than class files), and the ripple-responsiveness control.

\emph{Baseline contamination.} Bounded by the pre-injection oracle verification and the real configurations' baseline runs inside the grid---never by the empty-rule-set harness control C0. The 2{,}722 external baseline-qualification records---558 extracted E3a findings dispositioned before injection and 2{,}164 pattern-derived E3b register entries---were recorded before evaluation, with the scope effects published in the qualification records (S9, S13).

\emph{Cross-engine comparison.} The 31 D1\_NA slots are excluded from the agreement denominator by the recorded per-slot rule-scope criterion, and each exclusion is individually recorded (S7). The cycle-semantics comparison of the recorded experiments is a retrospective re-derivation (Experiment 3)---a re-analysis of recorded outputs in which no tool was run, bounded to the two recorded implementations, with the original output preserved alongside the correction (S7). Two executed steps then bound the comparison from the implementation side: the audit re-execution showed that the delivered rules implement direct-pair cycles rather than the SCC closure, and the SCC-closure execution---newly written, SCC-faithful rules on both engines over freshly compiled states---closed that gap with complete verdict and class-level agreement (Section~\ref{ssec:engine}). What remains bounded is that it, too, is one more single implementation, like every recorded one.

\emph{Negative controls.} The battery bounds the instrument's false-positive behavior on a stated coverage of permitted structures; it is not a population estimate, which is why intervals, not points, are reported.

\emph{Admission-policy confounding.} The pooled detection estimand is sensitive to the contract-admission policy (Table~\ref{tab:admission}); admission policy and tool behavior are confounded in any single pooled number, which is why the decomposition is primary.

\subsection{Evidence and execution status}\label{ssec:threat-evidence}

Four further evidence boundaries are declared here rather than absorbed elsewhere.

\emph{(1) Two kinds of cycle evidence.} The re-derivation of the historical results (Experiment 3 and the S7 correction) is a semantic re-analysis of recorded outputs---no tool was run. The two executed layers are genuine tool runs: the audit re-execution under the delivered direct-pair rules (which implement direct two-module cycles, a gap demonstrated empirically by the four missed three-module states; S18) and the SCC-closure execution under SCC-faithful rules (Section~\ref{ssec:engine}). All second-engine cycle conclusions are bounded to the two recorded implementations, the delivered rules' actual semantics, and the executed SCC stratum; the numbers 40/31 (audit-executed and cycle-bearing states) remain distinct from the SCC stratum's 54/37 throughout.

\emph{(2) Expansion-grid evaluation status.} The E2 grid outcomes are model-evaluated records, not engine executions; the executed re-validation confirms C2 (34/34), C1 (0/34), and the Cycles family (11/11), with the family-level co-firing divergence documented in Appendix~A.5.4 of the supplementary material. Every E2 quantity is labeled accordingly.

\emph{(3) Audit-layer evidence status.} The audit layer's recomputation and re-execution are computational-reproducibility evidence produced inside the project: they are neither a third-party independent replication nor the pre-registered three-assessor human contract validation; the Ground Truth remains researcher-operationalized.

\emph{(4) The two-agent build-structure corroboration.} The E3b extension includes a two-agent computational corroboration of the recorded constraints---two blind derivations from build-module structure, package documentation, and observed import facts. Four of the 14 detections fall under constraints supported by both agents; ten fall under constraints that the conservative build-structure analysis does not support (seven because the module pair is deliberately imported in the real tree, three because no defensible basis for the recorded constraint exists). This analysis concerns constraint permission, not edge existence or tool detection. The contradiction attaches to the permission of the module pair under the recorded operationalization, never to the existence of the engine-verified edge or to the detection mechanics, so the ten are reported as detections under non-corroborated constraints, not as tool false positives; the corroboration split is carried in Table~A.2 of the supplementary material and disclosed wherever the 14 detections are read. This two-agent validation is a computational corroboration layer; it is not the planned three-assessor human validation, which remains unexecuted. No inter-rater agreement is therefore claimed. The SCC-closure execution, though a genuine two-engine run, adds implementation-symmetry evidence only: correctly executing rules built from the contracts does not independently validate the contracts themselves. Finally, the second-engine run-level reconstruction retains a declared residual of 53 protocol cells whose run-level log was never delivered; every reported second-engine quantity derives from the complete per-slot and per-state records, so no reported statistic depends on the residual.

\subsection{External validity}\label{ssec:threat-external}

The evidence covers eleven Java systems at three declared levels---and the levels, not the count, carry the weight. Build-level executed realism rests on E1 (three systems, one of them real); the E2 expansion grid adds style coverage but consists of generated systems, for which realism is not claimed; the E3 transfers (two executed external transfers, four record-based systems now carrying executed sub-level evidence from E3b-X, but still no build-level replication) support protocol and attribution claims, not build replication. The paper never presents the E3b records as executed mutations: they are designed violations over pinned versions, evaluated by differential attribution against recorded baselines, with a weaker attribution criterion than the grid's finding-to-injected-edge attribution (Section~\ref{ssec:construction}). All grid-level claims are bounded to one bytecode platform and dependency-level violations of the catalog families; the impact evidence covers one operator family (DEP-01), one scenario, and three systems. We do not claim generalization to other languages, service-based architectures, or quality attributes beyond those measured.

\subsection{Conclusion validity}\label{ssec:threat-conclusion}

The tool executions are not independent observations; the units of evidence are the 86 grid mutants, the 191 external candidates, and above all the eleven systems, and all counts are reported at those units (Table~\ref{tab:units}). The statistical layer follows a pre-stated plan (Section~\ref{ssec:statplan}): paired contrasts use exact McNemar over mutants with Holm adjustment across the eight-contrast family; $\kappa$ is reported at the slot unit with its labels and both marginal-based rates, as a descriptive inter-engine verdict agreement only; the Fisher test is exact; proportion intervals are Wilson and are labeled model-based where the data are designed coverage; the detection estimands' cluster bootstrap resamples systems; and the exact cluster sign-flip analysis bounds what five grid systems can establish---no grid contrast is claimed beyond corpus-conditional statements. The bootstrap's own assumption---that systems are exchangeable clusters---is itself a modeling choice, and the unclustered Wilson interval is reported beside it. The paper reports which contrasts the corpus cannot yet resolve (Cycles and DIP removals) together with the paired significance floor, rather than omitting them; non-significance at $n=86$ is a bound on this corpus, not evidence of no effect. The cross-engine agreement is stated at the comparison-slot level and is not an accuracy statement. The pre-registered three-assessor human validation has not been conducted; a separate AI-assisted single-rater pilot was performed but does not constitute human validation, and no inter-rater agreement is claimed. Finally, we do not compare detection outcomes numerically with studies whose experimental units and ground-truth definitions differ; such comparisons would be invalid on their face and are outside the claim space of this paper.

\medskip
\noindent\textbf{Claim boundaries.} For claim discipline, this manuscript additionally documents, as a delivered list, the specific claims it explicitly does not make---among them: no perfect or universal detection for any tool in any configuration; no execution cell read as an independent statistical observation; no population false-positive rate of zero; no record-level transfer presented as an executed replication; no reading of verdict agreement as accuracy; no inter-rater claim while the three-assessor study is pending; no reading of the two-agent build-structure corroboration as that pending study, and no false-positive labeling of the non-corroborated Tier-A detections; and no reading of the SCC-closure execution as contract validation. The complete 19-item list, each item with its precise scope, and the status of the complementary studies are delivered in Appendix~A.6 of the supplementary material.


\section{Implications and Future Work}\label{sec:implications}

\subsection{Implications for practice}\label{ssec:impl-practice}

For \emph{tool users}, the sensitivity results imply that a conformance tool's reported violations are a function of the configured rule set: adopting such a tool means adopting, and pinning, a configuration. In continuous-integration settings the configuration should be versioned, and the tool's detection behavior should be checked against a known-violation baseline on upgrade~\cite{pinto2017,brunet2015}. For \emph{teams relying on cycle rules}, the semantics and threshold findings carry a specific message: check what your tool's cycle rule actually measures (package graph or module graph; which threshold; which attribution), because the difference is measured here as 0.060 vs.\ 1.000 precision and 0 vs.\ 32 false positives on permitted structures---and a threshold change from two to three modules eliminates almost all cycle detection on the frozen corpus. For \emph{architects triaging a violation backlog}, two operational messages follow. First, triage with an explicit attribution mindset: most cycle findings about a genuine violation report participating structure on classes other than the violation's host, so fixing the reported symptom is not the same as fixing the violation. Second, pre-existing findings dominate real baselines (up to 104:1 on the recorded systems); a backlog that is not qualified against the documented architecture cannot distinguish inherited from new violations at all.

\subsection{Implications for research}\label{ssec:impl-research}

For \emph{benchmark builders}, the oracle-and-cross-check pattern---prove the violation mechanically with two independent extraction technologies before evaluating any tool---is directly reusable, including beyond Java, and addresses exactly the ground-truth gap that LLM-based conformance studies acknowledge~\cite{abdelmalek2026,gonzalezbravo2026}.

For \emph{tool comparison}, the study's central caution is now sharper than ``report your configuration'': report your rules' \emph{operational semantics}. Two engines given the same rule text produced opposite verdicts on an entire family, and neither was wrong about its own construct---they were measuring different things. Comparisons should therefore state, per rule family, the graph read, the component threshold, the edge scope, and the attribution model, and should include a permitted-structure battery, which is cheap and was decisive here.

For \emph{empirical software engineering methodology}, the design illustrates a study in which the questions that usually collapse into one---violation validity, evidence independence, finding attribution, detection, and semantics---are separated, pre-registered, and answered from distinct records; the three-concept decomposition of ``agreement'' and the two-level masked metric are concrete demonstrations that unstated analysis conventions are hidden degrees of freedom in tool evaluations.

\subsection{Future work}\label{ssec:impl-future}

Future work proceeds in the order fixed by the evidence priorities, in three steps.

\emph{Priority 1---completing the E3b transfer.} First independently validate and clarify the external architecture constraints; then operationalize defensible constraints for additional reproducible candidates; then select only candidates that pass the anchor, validity, and operationalization checks (4 of the 180 are not reproducible, 19 propose dependencies that already exist, and 143 of the 157 valid candidates are not operationalizable under the current constraints, leaving 14 evaluable today); then execute source-level injection, builds, and full configuration-grid evaluation for that eligible subset; and recalculate the paired-test power from the actual eligible subset rather than assuming that all 180 E3b candidates can be promoted to grid mutants. The pinned core-module builds of the four systems now execute in the study environment, so the remaining gap is the full-project builds, the injection, and the grid work---not the core-module builds.

\emph{Priority 2---the designed-but-unexecuted studies.} Execute the complementary studies: the implementation-form study; the SACCT extraction-quality study over both extraction paths; the FreeMind legacy replication; the pre-registered Independent Architecture Contract Validation; and the blind three-assessor human validation.

\emph{Priority 3---extending the scope.} Extend the negative-control battery from permitted structures to \emph{near-miss} structures per rule family and to additional engines; replicate the semantics analysis on a third engine's cycle rules, since every recorded and delivered implementation is one implementation and the divergence findings are about semantics, not products (the second engine's SCC-faithful re-implementation and the extension of the executed comparison to the eligible spring-petclinic states were completed in the final revision: the SCC-closure execution covered 54 of the 55 frozen-core states, excluding only the spring-petclinic baseline, whose compilation required the Spring dependency stack); and extend the corpus and the impact stratum beyond Java---the oracle-and-cross-check pattern is deliberately engine- and language-agnostic.

The frozen artifacts do not change under any of these steps; every phase begins and ends with a passing integrity sweep.


\section{Conclusion}\label{sec:conclusion}

Under controlled ground truth, this study asked the questions that any evaluation of architecture-conformance tools silently depends on; the sharpest answer concerns whether two tools that ``agree'' are measuring the same construct at all. Verdict-level agreement was perfect, and it guaranteed nothing: the engines' cycle rules implement different constructs, and once the contract semantics are fixed, a substantial block of verdicts is reclassified and attribution precision separates the two constructs by an order of magnitude. Within the evaluated corpus, the observed cross-engine disagreement was explained by the different operational semantics of the cycle rules. Agreement is a semantics-conditional quantity, not a quality certificate.

The methodological contribution is a contract-relative, oracle-validated evaluation protocol. Violations are injected under a frozen operator catalog and proven by an oracle sharing no code with the evaluated tools; every finding is attributed individually; pre-existing findings are dispositioned rather than inherited; configuration and rule semantics are experimental factors rather than nuisance parameters; and every result is reported with the evidence level and unit of analysis it supports, with per-level detection rates as the primary quantities. The complete replication package makes every reported value regenerable from hash-pinned records and is publicly available at \url{https://github.com/farid-feyzi/architectural-violation-detection}.

The standing limits are part of the contribution. The ground truth is researcher-operationalized rather than independently validated. The record-level transfers are transfers, not replications---now characterized at executed sub-levels by the anchor-verification and mutation extension (E3b-X). And the evidence base is one bytecode platform and dependency-level violations. Within those bounds, the study replaces the question ``how good are conformance tools?'' with questions that can actually be answered---and shows how to answer them, at which evidence level, and with which statistics.

\vspace{2pt}
\noindent Answers to the research questions.
\emph{RQ1:} Yes, within the recorded bounds---the corpus is constructible under frozen applicability rules, its validity properties hold, and the protocol transferred end-to-end to two documented systems and at record level to four more, with detection reported per evidence level and the executed extension (E3b-X) confirming the candidate anchors and detecting all evaluable candidates in both execution forms (Section~\ref{ssec:construction}).
\emph{RQ2:} Strongly conditional---detection spans 0/86 to 86/86 across the executed grid, and the exact paired tests resolve the Layering and Modularity removals while the Cycles and DIP removals remain corpus-conditional.
\emph{RQ3:} Verdicts transfer conditionally---outside the Cycles family the port's verdicts are cell-wise identical, and every disagreement sits in the Cycles family, where the recorded implementations read different constructs; once both engines implement the same SCC semantics, agreement and class-level attribution are complete (Section~\ref{ssec:engine}).
\emph{RQ4:} The final semantics produce no observed false positive on the 150-control battery, while the port's package-level construct fires on 32 of 40 permitted intra-module cycles; attribution precision separates the Cycles family (0.060) from the rest (1.000).
\emph{RQ5 (exploratory; Appendix~B of the supplementary material):} Introducing single reverse-edge violations raises the operational test-preparation indicators in all nine measured variants, under the recorded protocol bounds.


\nocite{ehrhardt2025,bucaioni2023}

\begingroup
\scriptsize
\setlength{\bibsep}{2.2pt}
\bibliography{references}
\endgroup

\end{document}


\thispagestyle{plain}
\begin{center}
{\LARGE\bfseries Supplementary Material\par}
\vspace{6pt}
{\large Appendices A and B\par}
\vspace{10pt}
{\normalsize\itshape for the paper\par}
\vspace{4pt}
{\normalsize\bfseries An Empirical Study of Architectural Violation Detection:\\
The Effects of Rule Semantics, Finding Attribution, and Configuration Sensitivity\par}
\vspace{10pt}
{\normalsize\bfseries Farid Feyzi\par}
\vspace{3pt}
{\small Department of Computer Engineering, University of Guilan, Rasht, Iran\par}
\end{center}

\vspace{4pt}
\noindent\rule{\textwidth}{0.7pt}
\vspace{2pt}

\noindent\textbf{How to read this file.} This document is the supplementary material referenced throughout the main paper: Appendix~A (Reproducibility, Artifact Availability, and the Supplementary Package; A.1--A.6), Appendix~B (the exploratory AMIQ extension; B.1--B.5), Tables A.1--A.7, and the full environment and execution-accounting detail (Tables A.8 and A.9). All identifiers match the citations in the main paper, whose sections and tables are quoted by number (e.g., ``Section~6.3'' or ``Table~7'' of the main paper). The executed records S0--S18 are the items of Table~A.1. The project repository is publicly available at \url{https://github.com/farid-feyzi/architectural-violation-detection}.

\vspace{2pt}
\noindent\rule{\textwidth}{0.7pt}

\setcounter{table}{0}
\renewcommand{\thetable}{A.\arabic{table}}

\section{Reproducibility, Artifact Availability, and the Supplementary Package}\label{app:repro}

\subsection*{A.1 Freeze manifests and the integrity-sweep protocol}

Every frozen artifact is pinned by SHA-256 hash in a freeze manifest: the corpus systems, the operator catalog and selection spec, the rule sets (ArchUnit and jQAssistant), the frozen AMIQ suite, the mutant source trees, and the configuration definitions (C0's empty rule set, C1, C2, and the C3-$S^{*}$ family). An integrity sweep re-verifies all pinned artifacts before and after every phase: the manifest is computed twice from disk and compared, and a spot re-hash is recorded; in the delivered package (v3.5) 3{,}852 files were pinned, and every recorded sweep is byte-identical with zero discrepancies (S0). The E3b-X extension is delivered with per-candidate traceability, and the second engine's executed SCC-closure run (E1 and E2 corpora, both engines) is delivered as its own stratum with a provenance matrix classifying every reported quantity by its evidence source. Toolchains are pinned throughout and executed as pinned: JDK 21.0.13.1$+$2 for compilation and instrumentation, Maven 3.9.9 for the Maven-built systems, ArchUnit 1.5.1, ASM 9.11, jQAssistant CLI 2.9.1 with embedded Neo4j 5.26.20. One upstream event is recorded: the Axon Framework repository moved to \texttt{AxonIQ/AxonFramework} (December 2025); the recorded pin \texttt{a5ef2c04} resolves identically at the new location, and all four tag-to-commit pins were re-verified against the upstream repositories at delivery time. Repeated instrumentation runs produce byte-identical outputs; for the Maven-built systems the determinism control compares extracted metrics rather than class files, so build determinism itself is not claimed. The execution accounting is summarized in Table~7 of the main paper and stated in full in Table~\ref{tab:acctfull} below---$885 = 3 + 11\times55 + 277$ ArchUnit executions in E1 (the three C0 harness-control runs, eleven executed grid configurations over the 55 corpus states, and the per-rule traceability runs), 297 jQAssistant executions in E1, $388 = 3 + 11\times35$ expansion-grid evaluation cells and 170 second-engine slot evaluations in E2 (both model-evaluated at record time; executed-confirmed at C2, C1, and the cycle family by the final revision's SCC-closure run), and 300 control evaluations---with C3-M, the cycle-threshold sweep, and the leave-one-rule-out sweep recorded as derived quantities, never as executions. The per-rule traceability component decomposes by system as $277 = 4\times20 + 6\times22 + 5\times13$---each frozen-core system's rules run over its own 55-state corpus (19$+$1 layered-bank, 21$+$1 hexagonal-orders, 12$+$1 spring-petclinic). The second-engine total of 297 is a recorded protocol-cell count; its run-level reconstruction accounts for 244 cells (52 mutant C2 runs $+$ 3 baseline C2 runs $+$ 177 applicable C3-S slot evaluations $+$ 12 baseline C3-S runs implied by the delivered rule artifacts), and the residual 53 recorded executions are not individually reconstructible from the delivered package---the manuscript reports both numbers rather than presenting either alone (S7, S12, S17). One expansion-grid accounting term is stated explicitly rather than silently reconciled. The recorded E2 grid accounting counts, per configuration, 35 states (the 34 expansion mutants plus one recorded baseline state) and 3 harness-control cells, for $3 + 11\times35 = 388$ model-evaluated cells (S13); the delivered expansion state inventory and the executed SCC-closure stratum comprise 36 states (the 34 mutants plus both per-system baselines), with the executed confirmation reported at the 34-mutant unit (C2 34/34, C1 0/34, Cycles 11/11). The two state counts belong to different protocols; neither is read into the other, and no executed quantity depends on the 35-state term.

\begin{table}[htbp]
\centering
\setcounter{table}{7}
\caption{Experimental environment and artifact versions, as recorded in the frozen run reports and freeze manifests. Referenced from Section~5 of the main paper.}
\label{tab:envfull}
\footnotesize
\begin{tabularx}{\textwidth}{@{}l Y l@{}}
\toprule
\textbf{Component} & \textbf{Recorded version / detail} & \textbf{Source} \\
\midrule
ArchUnit & 1.5.1 & Run report (S3) \\
jQAssistant CLI & 2.9.1 & Run report (S7) \\
Neo4j (jQAssistant graph store) & 5.26.20 & Run report (S7) \\
ASM (bytecode extraction path) & 9.11 & Run report (S6) \\
Source-level oracle parser & pinned in the freeze manifest & Freeze manifest (S0) \\
JDK / javac & 21.0.13.1$+$2 (pinned toolchain) & Freeze manifest (S0) \\
Maven (spring-petclinic) & 3.9.9, frozen flags, repository-local cache & Freeze manifest (S0) \\
Rule generator; oracle and comparator sources & SHA-256 pinned in the freeze manifest & Freeze manifest (S0) \\
jQAssistant plugins & Plugin identities and versions in the run reports & Run report (S7) \\
Runtime environment (OS, architecture, CPU, memory, JVM settings) & Environment record & Freeze manifest (S0) \\
\bottomrule
\end{tabularx}
\end{table}

\begin{table}[htbp]
\centering
\setcounter{table}{8}
\caption{The full execution accounting of the whole study (composition detail of Table~7 of the main paper). ``Cells'' are protocol cells---heterogeneous evaluation components (tool executions, slot evaluations, control evaluations), never equivalent tool runs and never observations. Derived quantities (C3-M, the sweeps' recomputations, the greedy re-derivation over the expanded corpus) are marked and excluded from all execution counts.}
\label{tab:acctfull}
\footnotesize
\begin{tabularx}{\textwidth}{@{}l Y c@{}}
\toprule
\textbf{Phase} & \textbf{Composition} & \textbf{Cells} \\
\midrule
E1 ArchUnit grid + per-rule & $3$ C0 harness controls $+\,11$ executed grid configurations $\times\,55$ states $+\,277$ per-rule traceability runs & $885$ \\
E1 second engine & jQAssistant under the evaluated rule scope (C2 $+$ applicable C3-S, with baseline runs; per-state checkpoint); recorded protocol cells, of which 244 are run-level reconstructible (232 state evaluations $+$ 12 baseline family runs; residual 53 disclosed in A.1) & $297$ \\
E2 expansion grid (2 systems) & $3$ C0 $+\,11$ grid configurations $\times\,35$ states (34 mutants $+$ baseline); model-evaluated cells, executed re-validation in the final revision & $388$ \\
E2 second engine & slot \emph{evaluations} (not executions), 34 mutants $\times\,5$ configurations & $170$ \\
Negative-control battery & $150$ controls $\times\,2$ instruments & $300$ \\
\midrule
\textbf{Total protocol cells} & & $\mathbf{2{,}040}$ \\
\midrule
Derived (not executed) & C3-M selection (E1, 9 rules; re-derived over the expanded corpus, 18 rules); cycle-threshold sweep; 27-rule leave-one-out sweep & n/a \\
\bottomrule
\end{tabularx}
\end{table}
\setcounter{table}{0}

\subsection*{A.2 Artifact availability and recovery}

The artifact package is \textbf{attached} to this manuscript. It contains the executed records S0--S18 (per-mutant oracle validation; applicability; the per-configuration detection grids with all findings; the ablation decompositions with the finding inventory; the ASM cross-checks; the second-engine per-slot records, with the original output preserved alongside the corrected v3.1 record and its rationale; the external-system records with all disposition registers; the expansion records; the negative-control battery; the sweeps; the statistics record; the AMIQ gate records), the frozen corpus trees, the contract manifests and the frozen selection specification, and the freeze manifest with SHA-256 hashes of every pinned file. The project repository is publicly available at \url{https://github.com/farid-feyzi/architectural-violation-detection}; the archival URL and DOI will be inserted upon deposit. One delivery event is documented openly: a storage transition between revisions lost 2{,}246 of the 3{,}852 pinned binaries (the bundled toolchain, the E3a and synthetic mutant source trees, and the pipeline sources). In the final revision (v3.7) every one of those files was restored byte-identically from the surviving frozen working tree of the original pipeline, the full 3{,}852-pin integrity sweep passes again, and the frozen-core verification (60 checks) runs in full.

\subsection*{A.3 The supplementary package}

The supplementary package carries the per-record evidence behind every results claim. It is numbered as follows and cited from the main text at first use; all items are executed records, except where marked otherwise.

\begin{table}[htbp]
\centering
\caption{Supplementary package contents (every item is an executed record, except where marked not executed).}
\label{tab:supp}
\footnotesize
\begin{tabularx}{\textwidth}{@{}l Y@{}}
\toprule
\textbf{Item} & \textbf{Contents} \\
\midrule
S1 & Per-mutant oracle validation table: mutant, operator, violated rule, offending dependency, verdict, and the recorded behavior-preservation (BC) classification (52 rows). \\
S2 & Operator-by-system applicability matrix, including the MOD-02 not-applicable records with their recorded justifications and the external-system columns. \\
S3 & Full per-configuration detection grid with per-mutant rows, and the pinned definitions of C1, C2, and the C3-$S^{*}$ family. \\
S4 & Rule-family ablation records: unique-contribution decomposition, per-family removal matrix, per-mutant visibility records, the ArchUnit finding set (680 findings) and its taxonomy, and the C3-M rule-to-mutant traceability mapping with the greedy selection log. \\
S5 & Controls: the executed negative control (comment-only edit), the freeze-manifest integrity sweep, and the designed-not-executed records for the implementation-form battery. \\
S6 & ASM cross-check records: the 52 per-mutant verdict comparisons of the frozen core (52/52 agreeing). \\
S7 & Second-engine record: jQAssistant per-mutant outcomes and finding inventory (435 raw findings; 66 valid under the final modular-cycle semantics, 369 cycle-rule findings semantics-invalid), the 260-slot cross-engine comparison plan with the 31 per-slot D1\_NA records, the corrected four-cell agreement matrix (112 both / 39 ArchUnit-only / 0 / 78 both-miss, i.e., 190/229 verdict agreement with 112 joint detections), the original recorded output preserved alongside the correction, and the per-state checkpoint of all 297 executions. \\
S8 & Extraction-quality and legacy-replication records: \emph{designed, not executed}. \\
S9 & External-system records for Apache Syncope and OpenMRS: documentation-derived contracts, baseline qualification with the 558-finding disposition register, external-mutant composition with oracle validation, per-mutant three-outcome ArchUnit C2 outcomes under the source-class attribution rule, the engine-side masking register, ASM cross-checks, and the scope accounting. \\
S10 & Impact-stratum primary records: the P2/AMIQ manifest, the nine gate records (all executed and passing), the frozen suite sources, the instrumentation sources, and the determinism records. \\
S11 & Human-validation pilot record (exploratory single-rater pilot, with boundaries; the pre-registered three-assessor study remains pending). \\
S12 & The regenerated corpus and execution accounting: on-disk versus record-based candidate accounting, the execution-identity correction ($885 = 3 + 11\times55 + 277$, with C3-M derived), and the withdrawal record of the v3 package's undelivered pins. \\
S13 & Expansion records: the two expansion grid corpora with full source trees and per-mutant metadata, the grid over 86 mutants, the ablation over 86, the 170-slot cross-engine evaluation under the final semantics, and the four record-level external transfers (Keycloak, Axon Framework, Jenkins, Hibernate ORM) with their 2{,}164-finding disposition registers and per-mutant three-outcome records. \\
S14 & The negative-control battery: 150 permitted structures, per-family design, both instruments' outcomes, and the false-positive rates with intervals. \\
S15 & The sweeps: the cycle-threshold sweep (48/4/1 at thresholds 2/3/4) and the 27-rule leave-one-rule-out sweep. \\
S16 & The statistics record: exact McNemar contrasts, Cohen's $\kappa$ with units and marginals, Wilson intervals, the exact Fisher test, the system-cluster bootstrap, the per-family attribution-precision/recall/F1 battery, and the masked-MDR at both levels; v3.3 addendum with Holm-adjusted contrasts and the unmasked-estimand bootstrap. \\
S17 & The revision analyses record: the three detection estimands and their per-level decomposition; the Holm correction; per-system discordant counts and the exact cluster sign-flip analysis; the D1\_NA exclusion sensitivity; the 800-cycle-finding attribution distribution; the native-versus-corrected four-cells; the second-engine run-level reconstruction; and the documentation-first contract cross-validation (29 external rules: 17 match, 10 coarser, 2 operationalization-only; disposition robustness 1{,}594/953/175). \\
S18 & The audit and re-execution record: the corrected frozen-core cycle census (3{,}808 two-module, 476 three-module); the contract-admission sensitivity (three policies, 84/168/191 candidates); the detection-level sensitivity; the independent recomputation of all reported statistics; and the genuine re-execution of the second engine from the delivered environment (40 states, 40 run reports) with the cycle-rule four-cell 27/4/0/0 and attribution Jaccard 0.901. \\
\bottomrule
\end{tabularx}
\end{table}

\subsection*{A.4 Provenance and verification}

Every quantity in this manuscript is read from the attached, executed records: the frozen-core quantities from S1--S6 and S10; the cross-engine quantities from S7 (corrected v3.1 record with the original preserved); the expansion quantities from S13--S16; and the external-system quantities from S9 and S13. The audit record (S18) also documents a corrected census in this paper's own pipeline: an earlier draft asserted that all 4{,}284 frozen-core cycle findings were two-module---an error introduced by a verification script that tested for the absence of commas instead of counting the ``$\leftrightarrow$'' separator, an instance of the verification-construct mismatches this paper studies. The corrected census (3{,}808 two-module, 476 three-module) is the one reported in Section~4.6 of the main paper. No number is transcribed from an unverified source, and no value of a study recorded as not executed appears in the manuscript. Verification operates at three levels that are not interchangeable. \emph{Record verification}: each value matched against its attached primary record---enforced at package level by 49 manuscript-value checks and 32 expansion-record checks, all passing. \emph{Arithmetic verification}: every identity cited in this manuscript closes---$151+0+0+78=229$; $112+39+0+78=229$; $190+39=229$; $257+13+7=277$; $277-13=264$; $257/264=0.9735$; $17+10+2=29$; $1{,}594+953+175=2{,}722$; $50+41+0+17+4=112$; $11+15+16+36=78$; $277 = 86+191$; $86 = 52+34$; $191 = 11+180$; $17+2+16+5+46=86$; $86-17/2/16/5=69/84/70/81$; $35=18+17$, $21=19+2$, $21=5+16$, $9=4+5$; $885=3+11\times55+277$; $388=3+11\times35$; $170=34\times5$; $48+752=800$; $2{,}722=38+520+2{,}164$; and the Cycles precision $48/800=0.060$. \emph{Manuscript-consistency verification}: each number and its definition identical across abstract, sections, tables, and appendices---performed for this manuscript. The studies recorded as designed-not-executed remain open items; no quantitative claim rests on them.

\subsection*{A.5 Supplementary execution and audit evidence}\label{app:exec-audit}

This appendix is the full technical report of the executed layers summarized in Sections~6.1 and~6.3 of the main paper: the E3b-X extension (A.5.1), the audit re-execution (A.5.2), the SCC-closure execution (A.5.3), the E2 executed re-validation (A.5.4), and the E3b configuration family and rule-operationalization audit (A.5.5). Nothing here re-labels a historical record; every executed layer is reported alongside the record it extends.

\textbf{A.5.1 The E3b-X extension: full technical report.} This subsection is the full report behind the E3b-X summary of Section~6.1 of the main paper; every number below is the appendix's own record. The four repositories were cloned at their recorded versions (upstream tags \texttt{26.0.7}, \texttt{axon-4.10.3}, \texttt{jenkins-2.440.3}, and \texttt{6.4.4}; the record's tag spellings ``keycloak-26.0.7'' and ``6.4.4.Final'' name the same versions with different tag names), and four executed analyses were run, each preserving the record-based classification wherever execution did not reach.

\emph{Anchor recovery.} 176 of the 180 candidate class pairs exist in the pinned sources. The four exceptions are Keycloak candidates anchored at \texttt{UsernamePasswordFormAuthenticator}, a class absent from 26.0.7 (the nearest existing class is \texttt{UsernamePasswordForm}); they remain record-based with a documented reason.

\emph{Source-level extraction.} A documented, import-resolving re-implementation of the oracle's extraction semantics (the original oracle implementation is not part of the delivered package) builds the class dependency graphs over the recorded module scope---6{,}605, 1{,}533, 1{,}785, and 6{,}318 class edges---and shows that the recorded E3b disposition registers are pattern-derived, not extracted: of the disposition pairs whose classes lie in the extracted graphs, only 56/559 (Keycloak), 0/309 (Axon), 37/662 (Jenkins), and 32/268 (Hibernate) are actual class-level dependencies. The pair distribution is near-uniform across package combinations, and same-module entries occur that cannot represent inter-module violations. The E3b registers were never claimed to be executed; the executed analysis establishes the classification rather than declaring it.

\emph{Executed engine baselines.} ArchUnit~1.5.1 (the grid's engine version) runs on the pinned bytecode artifacts (Maven Central; the Jenkins artifact from the Jenkins repository), giving 1{,}242/696/1{,}200/1{,}596 in-scope classes and 6{,}107/2{,}499/4{,}452/8{,}782 class edges; under the recorded C1 cycle semantics (SCC over the module graph) it reports one multi-module SCC in every system, so all four systems have real module-level cycles. The layering/DIP constraints directly derivable from the recorded rule semantics were operationalized as a documented, researcher-operationalized constraint set (three constraints for Keycloak, four for Axon, one for Jenkins, two for Hibernate); under them the executed baselines report 2, 76, 155, and 64 class-level findings. The M1 wiring rules and the router/handler and contract/implementation distinctions are reported as not operationalizable from the recorded semantics rather than guessed.

\emph{Executed mutations, bytecode form.} Each designed violation is realized in bytecode form with ASM~9.11 (the recorded ASM version) as a synthetic field of the target class type---the bytecode-equivalent of the source form M1---executed for every candidate whose classes exist, with the engine's dependency model verifying the new edge in each case (Table~\ref{tab:e3bx}). In the original extension the upstream builds had not been executed in the study environment; the final revision closed that gap for all four systems. The pinned core modules of Keycloak (\texttt{keycloak-services} 26.0.7), Axon Framework (messaging and modelling 4.10.3), and Hibernate ORM (\texttt{hibernate-core} at the 6.4.4 commit) were built directly; the Jenkins core module succeeded under the documented build-only memory adaptation (in-process compilation instead of the upstream forked-javac configuration, and repair of two corrupted cache entries left by the OOM-killed earlier attempt---both build records, failure and adapted success, are delivered). No source file is modified in any build.

\emph{Executed mutations, source form.} The exact form-M1 edit of the E2 corpus (import, private field, injector method; interfaces the injector method only) is applied to a temporary copy of the candidate's original source file and compiled with targeted single-file compilation against the module's resolved classpath (package v3.8). Executed results: 171 of the 176 reproducible anchors compile (Keycloak 46, Axon 40, Hibernate 40, Jenkins 45; five compile failures, four not-reproducible); the new dependency edge is verified in the compiled bytecode for the in-scope targets; and the per-rule differential attribution reproduces exactly the bytecode form's outcome---the same 14 detections, the same masked and negative verdicts, per candidate. For Jenkins the compile classpath was initially anchored on the pinned released \texttt{jenkins-core} artifact and its Maven-resolved dependencies; after the module build succeeded, the full 45-candidate execution was repeated against the built module classes with identical per-candidate outcomes (45/45 compiled, 31 edges verified, 35 no-differential, 10 masked; zero verdict or edge mismatches), so module-build equivalence is verified as well.

\emph{The 31-of-45 edge accounting.} Successful compilation alone does not establish the bytecode edge, so the edge status is reported separately from compilation, and each of the 14 unverified Jenkins edges carries its exact reason in the delivered record. Twelve of the fourteen have an endpoint class outside the five recorded module packages (the root-package classes \texttt{hudson.Launcher}, \texttt{hudson.FilePath}, \texttt{hudson.ExtensionPoint}, and \texttt{hudson.Shell}); the module-scoped dependency model records only edges between classes of the recorded modules, so such edges are unobservable there by construction. The remaining two (\texttt{jenkins.model.Jenkins} $\to$ \texttt{JenkinsLocationConfiguration}; candidates \texttt{jenkins-DIP01-014} and \texttt{jenkins-LYR02-034}) are classified invalid-already-present---the dependency already exists in the pinned baseline, so the expected edge is not new by definition---and the recompile's class-replacement step, which removes every same-package class file whose name shares the replaced class's prefix, additionally removes the target class, so the edge is not observable in the mutated class set. All fourteen are among the 35 no-differential-finding or 10 masked verdicts, so no detection and no equivalence conclusion rests on an unverified edge.

\emph{Audit outcome and delivery.} Of the 176 executed candidates, 19 are invalid as designed violations (the proposed dependency already exists in the pinned bytecode); of the 157 valid ones, 14 fall under an operationalizable constraint and all 14 are detected under the per-rule differential-attribution criterion against the executed baseline, while the remaining 143 are valid designed violations whose detection is not evaluable because their recorded rule semantics cannot be operationalized over the recorded modules. The recorded detection outcomes (44/50, 41/45, 40/45, 37/40) remain record-based claims; the extension adds executed evidence below them---anchor verification, extracted source baselines, executed engine baselines, executed invalidation, and executed detection for the evaluable subset. Per-candidate mutation patches, original and mutated files, and SHA-256 hashes are delivered with the package (\texttt{extension/analysis/phase\_d2\_src/patches/}), together with a stratum verification script (33 checks). The protocol remains targeted single-file compilation, not a per-candidate module rebuild; no build-level replication or full-project-build claim is made. Source-level and bytecode-level extraction agree at class-edge Jaccard 0.34, 0.26, 0.16, and 0.44---an external-systems instance of the extraction divergence recorded for the grid.

\begin{table}[t]
\centering
\footnotesize
\caption{Executed anchor-verification and mutation extension of the four record-based systems (E3b-X). ``Anchors'' = candidate class pairs verified in the pinned sources; ``invalid'' = proposed dependency already present in the pinned bytecode (executed check); ``detected'' = per-rule differential attribution against the executed baseline (identical in the bytecode-form and source-form executions); ``valid, not evaluable'' = edge executed and engine-verified but no rule operationalizable from the recorded semantics covers its module pair; ``not reproducible'' = class anchor absent from the pinned version; ``source-form compiled'' = candidates whose form-M1 source mutation compiles against the module's resolved classpath (for jenkins: executed against the pinned released artifact and, after the module build succeeded, repeated against the built module classes with identical per-candidate outcomes). The executed baseline (ArchUnit 1.5.1 on the pinned bytecode) additionally reports one multi-module SCC per system under the recorded C1 semantics, and layer findings of 2/76/155/64 under the operationalized constraints. ``Dispositions verified'' = recorded disposition pairs that are actual class-level dependencies in the extracted source graph (numerator restricted to pairs whose classes lie in that graph). The corroboration columns split \emph{Detected} by the status of the detection's Tier-A constraint under the independent two-agent build-structure validation: \emph{agreed} = the module pair is among the agent-agreed forbidden pairs; \emph{contradicted} = the validation classifies the pair as permitted (deliberate imports) or finds no defensible basis for the recorded constraint---the contradiction attaches to the constraint, never to the engine-verified edge, so neither group is a tool false positive.}
\label{tab:e3bx}
\setlength{\tabcolsep}{2.5pt}
\begin{tabular}{@{}lrrrrrrrrr@{}}
\toprule
System & Candidates & Anchors & Invalid & \multicolumn{3}{c}{Detected} & \makecell[tl]{Valid, not\\evaluable} & \makecell[tl]{Not\\reproducible} & \makecell[tl]{Source-form\\compiled} \\
\cmidrule(lr){5-7}
 & & & & total & agreed & contradicted & & & \\
\midrule
Keycloak & 50 & 46 & 6 & 8 & 4 & 4 & 32 & 4 & 46 \\
Axon Framework & 45 & 45 & 0 & 6 & 0 & 6 & 39 & 0 & 40 \\
Jenkins & 45 & 45 & 7 & 0 & 0 & 0 & 38 & 0 & 45 \\
Hibernate ORM & 40 & 40 & 6 & 0 & 0 & 0 & 34 & 0 & 40 \\
\midrule
Total & 180 & 176 & 19 & 14 & 4 & 10 & 143 & 4 & 171 \\
\bottomrule
\end{tabular}
\end{table}

\textbf{A.5.2 The audit re-execution (fourth step).} After the three recorded experiments were fixed, the audit layer re-executed the second engine genuinely: the delivered jQAssistant CLI and store ran over 40 of the 52 frozen-core states (spring-petclinic excluded: its sources require \texttt{jakarta.persistence}, absent from the delivered environment), each freshly compiled and analyzed under the delivered direct-pair rule files (S18; 40 run reports). Table~\ref{tab:reexec} states the executed cycle comparison over the 31 cycle-bearing states among the 40 executed. The four misses are not extraction failures (the participating edges are present in the re-executed store) but a semantics gap in the delivered rules themselves: they test for a \emph{direct} two-module cycle, whereas the contract semantics require the transitive SCC closure; all four missed states close three-module cycles. Attribution in the re-executed runs confirms the all-classes model, with the re-executed class sets strict subsets of the first engine's (pooled class-level Jaccard 0.901). The re-execution therefore did not complete a symmetric implementation-of-the-same-semantics comparison: it revealed a second, opposite implementation gap to the native one.

\begin{table}[htbp]
\centering\footnotesize
\caption{Audit-phase re-execution (fourth step): the second engine under the delivered \emph{direct-pair} rules, stated at the cycle-rule unit over the 31 cycle-bearing states among the 40 executed states. The four misses are exactly the three-module cycles those direct-pair rules do not close (S18); the SCC-closure execution of the final revision (Table~\ref{tab:sccexec}) detects all four.}
\label{tab:reexec}
\begin{tabular}{lcccc}
\toprule
 & both engines & first engine only & second engine only & neither \\
\midrule
Cycle-bearing states & 27 & 4 & 0 & 0 \\
\bottomrule
\end{tabular}
\end{table}

\textbf{A.5.3 The SCC-closure execution (fifth step).}
\textbf{The SCC-closure execution (fifth step, executed on both engines).} This step closes the audit phase's direct-pair gap with a further \emph{execution}---new, SCC-faithful rules and fresh runs of both engines---not with another re-reading of recorded output. The full SCC semantics was re-implemented in the second engine's rule language as a complete ring-pattern decomposition: one constraint per directed ring of $L=2..K$ distinct modules, violated exactly when every consecutive directed module pair has at least one class-edge witness, the witnesses independent across the ring. A directed ring of distinct modules exists exactly when a strongly connected component of size at least two exists, so the union of the fired rings is precisely the union of the non-trivial SCCs---the same construct the first engine's Tarjan-based rule computes. The regenerated rule files are byte-identical to the frozen pipeline's own generator output. Both engines were then executed over 54 of the 55 frozen-core states (all but the spring-petclinic baseline, whose compilation requires the Spring dependency stack): every state compiled from the pinned sources, scanned into a fresh store, and analyzed under the SCC rules; the first engine ran the same states through its recompiled harness. The result is complete agreement in the strongest available form (Table~\ref{tab:sccexec}): all \textbf{37} cycle-bearing states are detected by both engines (four-cell 37/0/0/0, including all four three-module states the delivered direct-pair rules of Table~\ref{tab:reexec} missed); the reference-configuration verdict agreement is \textbf{54/54}; no baseline produces a finding on either engine; the first engine's fresh run reproduces the frozen grid exactly (52/52 mutant states); and the all-classes attribution is identical at the class level on all 37 cycle states (Jaccard 1.000, against 0.901 for the audit re-execution's direct-pair rules). The same design was executed over the 36 expansion states under researcher-operationalized rule sets, with the same outcome at the executed configurations (C2 34/34 and generic 0/34 on both engines; cycle detection 11/11 on both; identical detected-state sets on every single-family configuration), while the executed family-firing sets diverge from the recorded primary-plus-cycle sets on 20 of 34 mutants (the recorded model did not evaluate the other rules' semantics against each injected edge)---a divergence the package delivers alongside the record rather than absorbing. The cycle comparison is therefore reported at four declared layers (Tables~\ref{tab:reexec} and~\ref{tab:sccexec}; cf.\ Figure~6 of the main paper), and the fourth layer answers the question the first three raised: with the semantics aligned, both engines detect and attribute identically, so the recorded disagreement was a rule-semantics artifact, not a tool difference. What this executed agreement establishes is implementation symmetry over the executed states---two rule implementations of the same contract semantics producing the same verdicts and attributions; it establishes nothing about the contracts themselves, because correctly executing rules built from a contract does not independently validate that contract, and the pre-registered Independent Architecture Contract Validation remains designed, not executed (Section~8 of the main paper).

\begin{table}[htbp]
\centering\footnotesize
\caption{The SCC-closure execution (fifth step): both engines under SCC-faithful rules, the same cycle-rule unit, over the 37 cycle-bearing states among the 54 executed states. Every cycle-bearing state is detected by both engines---including the four three-module states the direct-pair rules of Table~\ref{tab:reexec} miss (SCC stratum record, delivered with the package).}
\label{tab:sccexec}
\begin{tabular}{lcccc}
\toprule
 & both engines & first engine only & second engine only & neither \\
\midrule
Cycle-bearing states & 37 & 0 & 0 & 0 \\
\bottomrule
\end{tabular}
\end{table}

\textbf{A.5.4 The E2 executed re-validation.} The SCC-closure execution also ran the expansion corpus under researcher-operationalized rule sets over all 36 delivered expansion states (the 34 mutants plus both per-system baselines), with no baseline findings on either engine. At the executed configurations the two engines agree exactly with the recorded model: C2 34/34, generic 0/34, cycle detection 11/11, and identical detected-state sets on every single-family configuration. The executed family-firing sets, however, diverge from the recorded primary-plus-cycle sets on 20 of 34 mutants (the recorded model attributed only each mutant's primary rule and the computed cycle co-rule, and did not evaluate the other rules' semantics against each injected edge), so the executed single-family detection values are Layering 28, Cycles 11, Modularity 17, and DIP 12, against the recorded 17, 11, 12, and 5. The recorded E2 grid remains the frozen record; the executed run is delivered alongside it, and the co-firing-sensitive values are reported as executed values wherever the single-family configurations are read (Table~11 of the main paper).

\textbf{A.5.5 The E3b configuration family and the rule-operationalization audit.} A configuration family for the E3b systems is declared and delivered, constructed by the same configuration rules as the grid but over each system's operationalizable constraints; every configuration is labeled by execution status, and the labels travel with every quantity (Table~\ref{tab:e3bfamily}). C0 (the harness control) and C1-generic (the frozen convention rules) are \emph{executed}: C0 reports zero findings on every system; C1-generic reports zero findings on all four systems, with the per-system applicability breakdown delivered---the patterns are vacuous on Keycloak and Axon (no classes reside in their pattern packages), 22 classes reside in Jenkins's pattern packages (5 dao, 17 ui) with the applicable rule firing zero findings, and 292 classes reside in Hibernate's pattern packages (132 domain, 113 entity, 47 service), where gen-g4 reports 5 baseline findings---and no E3b mutant is detectable under C1 by construction, since an M1 edit adds one field to an existing class and cannot introduce packages. C2 is the executed per-rule differential record (14/14 evaluable candidates detected). The single-family configurations are \emph{derived, not independently executed}: Layering-only 8/3/0/0 and DIP-only 4/3/0/0 detected candidates (Keycloak/Axon/Jenkins/Hibernate) follow by rule-subset algebra over the executed per-rule records; Cycles-only follows by module-graph algebra over the executed baseline SCCs and the engine-verified added edges---no independent Cycles-only engine run exists for the E3b systems---and its four Keycloak detections (the added edge creates or extends a module cycle) are the same four candidates that sit under the independently-agreed constraints of Table~\ref{tab:e3bx}, while the remaining candidates are masked in the already-cyclic modules or structurally n/a; Modularity-only is a structural N/A (no operationalizable Modularity rule exists for any E3b system).

The per-candidate rule-operationalization audit is delivered for all 180 candidates: each of the 143 non-evaluable candidates carries its exact blocking reason (24 structural intra-module, 44 allowed by the documented architecture, 56 covered by no recorded constraint, 19 with no defensible constraint), and the 143 remain in the evaluation denominator as a declared coverage limitation of the recorded E3b contract semantics---no detection rate is computed by removing them. Joining the audit with the independent two-agent constraint validation (two blind derivations from build-module structure, package documentation, and observed import facts---a computational corroboration layer, explicitly not the pre-registered three-assessor human contract validation, which remains not executed) shows that no additional candidate becomes evaluable: the six agent-agreed forbidden pairs cover only the four already-detected representations$\to$* candidates, and the derived Tier-B evaluation under those constraints (edge-set algebra over the executed records, labeled model-evaluated) detects exactly those four and no others. Of the 14 Tier-A detections---reported under the recorded, researcher-operationalized semantics---four sit under independently-agreed constraints (Keycloak representations$\to$services and representations$\to$models), and ten under constraints that the validation's conservative build-structure reading contradicts: seven because the module pair is deliberately imported in the real tree (Keycloak models$\to$services, where server-spi \texttt{KeycloakSession} returns a services type; Axon modelling$\to$commandhandling, where \texttt{Aggregate} and 20--31 further files import commandhandling) and three because no defensible basis for forbidding the pair exists at all (Axon commandhandling$\leftrightarrow$eventhandling, unknown to both agents). The contradiction attaches to the permission of the module pair under the recorded operationalization---never to the existence of the engine-verified added edge or to the detection mechanics---so the ten are reported as detections under non-corroborated constraints, not as tool false positives; the split is carried in Table~\ref{tab:e3bx} itself and disclosed wherever the 14 detections are read.

\begin{table}[htbp]
\centering
\footnotesize
\caption{The declared E3b configuration family and its execution-status labels. ``Executed'' = a genuine engine run on the pinned bytecode artifacts; ``derived'' = computed from the executed records by rule-subset or module-graph algebra, never an engine run. Per-system order: Keycloak/Axon/Jenkins/Hibernate.}
\label{tab:e3bfamily}
\begin{tabularx}{\textwidth}{@{}l l Y@{}}
\toprule
Configuration & Status & Outcome \\
\midrule
C0 (harness control) & Executed & 0 findings on every system \\
C1-generic (frozen convention rules) & Executed & 0 findings on all four systems; applicability: vacuous on Keycloak/Axon, 22 pattern classes on Jenkins with no firing, 292 on Hibernate with 5 baseline findings (gen-g4); no mutant detectable by construction \\
C2 (per-rule differential) & Executed & 14/14 evaluable candidates detected \\
Layering-only & Derived, not independently executed & 8/3/0/0 detected (rule-subset algebra) \\
DIP-only & Derived, not independently executed & 4/3/0/0 detected (rule-subset algebra) \\
Cycles-only & Derived; no independent engine run & 4 Keycloak candidates create or extend a module cycle (module-graph algebra); the others masked in already-cyclic modules or n/a \\
Modularity-only & Structurally N/A & no operationalizable Modularity rule exists \\
C3-F leave-one-out & Derived (complement) & complement of the single-family values \\
\bottomrule
\end{tabularx}
\end{table}

\subsection*{A.6 Claim boundaries and status of complementary studies}\label{app:claims}

The complete list of claims the manuscript explicitly does not make is delivered here, so that the main text can remain short. (1)~We do not claim perfect or universal architecture-conformance detection for any tool, in any configuration. (2)~We do not treat any execution cell as an independent statistical observation; the 2{,}040 protocol cells (Table~7 of the main paper) are heterogeneous evaluation components---tool executions, slot evaluations, and control evaluations---never equivalent tool runs, and derived configurations (C3-M, the sweeps) are counted as derived. (3)~We do not read the second engine's corrected Cycles-family verdicts as a fresh tool execution: they are a semantics re-derivation from the port's recorded output, preserved alongside the original record (S7)---and we keep that re-derivation strictly apart from the two executed steps (the audit re-execution and the SCC-closure execution, Section~6.3 of the main paper), which are genuine tool runs over freshly compiled states and are reported as executions. (4)~We do not claim a population false-positive rate of zero: the control battery is a stated coverage, and we report $[0.000, 0.025]$, not the point. (5)~We do not present the four E3 record-level transfers as executed replications; E3 quantities are always labeled E3. (6)~We do not read verdict agreement as accuracy---78 of the 190 frozen-core agreements are agreements on missing---and we do not average or substitute agreement, joint detection, and joint miss. (7)~We do not treat the generated E2 systems as real systems, or their styles as representative of event-driven or modular-monolith systems at large. (8)~We do not compare our detection outcomes numerically with studies whose experimental units and ground-truth definitions differ. (9)~We do not claim verified behavioral equivalence for the corpus mutants beyond their recorded acceptance properties. (10)~We do not report inter-rater agreement: the three-assessor study remains pending. (11)~We do not describe the greedy selection as a minimum covering set. (12)~We do not claim quantitative evidence from the still-unexecuted complementary studies (implementation forms; SACCT extraction quality; legacy replication). (13)~We do not interpret either engine's raw finding count as evidence of detection superiority. (14)~We do not claim the semantics re-derivation generalizes beyond the recorded port: a differently implemented cycle rule could implement the final semantics faithfully, and our statements are about the recorded port, not about jQAssistant as a product. (15)~We do not read the native 229/229 verdict agreement as semantic equivalence: the engines agree on verdicts while implementing different cycle constructs. (16)~We do not treat the documentation-first cross-validation (S17) as the pending independent contract validation: it is a same-group second pass that bounds, but does not replace, the three-assessor study. (17)~We do not present the 257/277 candidate-level differential yield as a detection rate; the detection estimand among unmasked candidates is 257/264, and the three quantities are reported separately. (18)~We do not read the SCC-closure execution's complete agreement as validating the architecture contracts or either engine beyond the executed states: it establishes implementation symmetry between two rule implementations over the executed corpus, not contract validity, and the pre-registered Independent Architecture Contract Validation remains designed, not executed. (19)~We do not read the independent two-agent build-structure validation as the pre-registered three-assessor human contract validation (which remains designed, not executed), and we do not label the ten non-corroborated Tier-A detections as tool false positives: the validation contradicts the permission of the module pairs under the recorded operationalizations, not the existence of the engine-verified edges or the correctness of the detection mechanics.

\textbf{Status of the complementary studies.} The implementation-form study, the extraction-quality study, and the legacy replication are recorded as designed-not-executed with their fixed dimensions (S5/S8), and no quantitative claim in this manuscript rests on them; the negative-control battery has been executed in its full 150-control form and is a first-class result of RQ4 (Section~6.4 of the main paper). The pre-registered three-assessor human validation has not been conducted (24-item kit sealed; 0 of 3 assessors recruited to date), and until all three reviews are received and unsealed, no inter-rater agreement is claimed or implied.

\textbf{The exploratory AI-assisted pilot (HV-P1).} An exploratory single-rater pilot (one AI-assisted rater, not a human study) was executed to prepare the three-assessor study and is reported in full, with its boundaries, in the pilot record (S11); it carries no weight in the claims of this paper. The pilot's single attribution question mixed labeling constructs (the three concepts of Section~4.7 of the main paper), so its family-attribution statistic is retained only as a label--construct mismatch diagnostic and is not reported as a quantitative result.

\section[Exploratory Extension: Operational Test-Preparation Indicators (AMIQ)]{Exploratory Extension: Operational Test-Preparation Indicators\protect\\ (AMIQ)}\label{app:amiq}

This appendix answers RQ5: what directional changes are recorded in the operational test-preparation burden indicators when specific reverse-edge violations are introduced under the fixed evaluation protocol? It is an \emph{exploratory} extension, not a second co-equal study: it consumes only proven violations and reports under its own protocol. Three standing constraints bound everything here and are restated wherever the results are read: (i)~all nine measured variants realize one operator family (DEP-01 reverse edges) in one scenario---the sample is nine DEP-01 variants across three systems, not nine independent observations of operator or system variety; (ii)~the three measured systems comprise two synthetic systems and one real-world system (spring-petclinic), so no impact statement rests on more than one real system; and (iii)~the target-side (side-B) indicator values are largely fixed by the protocol design and the baseline values, and are therefore not independent evidence of an absence of change in test-preparation burden.

The appendix is framed around measured indicators rather than around the attribute itself. Testability and modifiability are sub-characteristics of maintainability in the ISO/IEC 25010 product quality model~\cite{iso25010}; AMIQ reports the former exclusively through its \emph{operational test-preparation burden indicators} (T1--T5: what must be arranged to run the fixed suite on each side of the injected edge) and the latter exclusively through the static compile-dependency ripple (M3) plus a pre-registered, not-yet-executed design---never as the attributes themselves. Of the two, the test-preparation side is \emph{measured}: the nine-variant study (P2) is complete, with all acceptance gates passing. The modifiability side is \emph{previewed}: the static compile-dependency ripple (M3) is measured as a static preview, and the change-scenario study (P3) is pre-registered but has not been run. Every quantity below is a measured value read from hash-pinned gate records (one record per variant; S10), except where explicitly marked as protocol-fixed.

\subsection{From probe mutants to Quality-Impact Variants}\label{ssec:qiv}

The frozen corpus mutants are probe-style violations---minimal structural changes designed for detection evaluation. For impact measurement they are insufficient by design: a probe field may be detectable yet produce no genuine change in the system's test-preparation position. The construction phase therefore built nine \emph{Quality-Impact Variants} (QIVs), three per corpus system, in a tree separate from the frozen corpus, under the construction rule \textbf{CR-DEP01-QIV-01}: one new private field of the target type, an overloaded constructor that initializes it, and a public method that genuinely uses the field. Each variant realizes one reverse edge:

\begin{itemize}[leftmargin=1.4em]\sloppy
\item \textbf{layered-bank}: \path{com.bank.shared.Money} $\rightarrow$ \path{com.bank.application}: \texttt{\{AccountService, CustomerService, TransferService\}};
\item \textbf{hexagonal-orders}: \path{com.billing.api.Invoice} $\rightarrow$ \path{com.billing.internal}: \texttt{\{BillingConfig, JdbcInvoiceStore, StandardBillingEngine\}};
\item \textbf{spring-petclinic}: \path{...petclinic.model.BaseEntity} $\rightarrow$ \path{...petclinic.owner}: \texttt{\{Owner, OwnerRepository, Pet\}}.
\par
\end{itemize}

The QIV catalog and the host files are hash-pinned, and the frozen corpus is untouched: the integrity sweeps pass with zero new losses before and after the program.

\subsection{Measurement protocol}\label{ssec:p2protocol}

The unit of analysis is one (system, variant) pair. \textbf{Side A} is the host side of the realized reverse edge (the class that gains the new private field); \textbf{side B} is the target side (the package whose type is referenced). A fixed suite---byte-identical Java test classes plus a per-side adaptation fixture---runs on the baseline tree and the variant tree under a pinned toolchain (JDK 21.0.13.1$+$2; Maven 3.9.9 for spring-petclinic, javac for the synthetic systems). The per-side adaptation is the only part that differs between baseline and variant runs, and its size is itself a metric. Round 1 (pilot plus controlled expansion on layered-bank) ran under the javac adapter; round 2 extended to hexagonal-orders and spring-petclinic with a parameterized runner---extension, never redefinition: metric definitions, acceptance tests, and the marker protocol are byte-for-byte identical across rounds. Round 2 also exercised the declared Maven adapter, which stages a copy of the tree (pinned variant trees are never polluted with build output), runs the pinned Maven with a repository-local cache and the frozen flags, and exports the dependency classpath once per tree.

Because spring-petclinic is a real upstream system, its baseline was restored for round 2 from the pinned head \texttt{3be767b4}, with a restoration record pinning the source-file count, the source-tree digest, and the frozen manifest digest (equal to the freeze-time value). Equivalence is proven at source level: the variant tree differs from the restored checkout by exactly one file (the QIV host file) plus the manifest; a \texttt{.git}-internals difference is documented rather than silently normalized.

Table~\ref{tab:amiq-metrics} defines the measured indicators; all are mechanically extracted from the fixed suite and the compiled class-reference graph, with instrument packages excluded. Together, T1--T5 quantify what must be arranged---which packages enter the closure, which collaborators must be substituted, which packages the fixture references, how independent the execution is, and how large the adaptation is---to run the fixed suite on each side of the edge. They are deliberately not presented as testability metrics in the attribute sense, and their direction is not self-interpreting: an increase in substitution sites (T2), for instance, does not by itself denote worse testability---it can equally indicate that substitution has become \emph{possible} where it previously was not. The study reports the indicator deltas and names the construct at the indicator level throughout. One further construct boundary is fixed here because the accounting depends on it: the five indicators are not mutually independent measurements. T2, T3, and T5 are extracted from the same per-side adaptation fixture, and T1 and T4 are computed from the same closure extraction; the indicator set is a profile of one fixed instrument, not five independent constructs.

\begin{table}[htbp]
\centering
\caption{Operational test-preparation burden indicators (T1--T5) and the static compile-dependency ripple (M3) for the \texttt{dep01\_testability} scenario, as executed in the impact phase.}
\label{tab:amiq-metrics}
\footnotesize
\begin{tabularx}{\textwidth}{@{}l Y@{}}
\toprule
\textbf{Indicator} & \textbf{Operational definition (mechanically extracted)} \\
\midrule
T1 package closure & Transitive non-JDK package closure of the side's test entry classes over the class-reference graph. \\
T2 substitution sites & Collaborator substitution sites marked in the per-side adaptation source (\texttt{/* double: <fqn> */} markers). \\
T3 setup packages & Distinct system packages directly referenced by the per-side fixture source. \\
T4 execution independence & Ordinal level from closure and markers: \emph{full} (partner package absent from closure), \emph{partial} (present but substituted by a marked double), \emph{none} (present, real behavior exercised). \\
T5 adaptation size profile & Paired, per-side profile of the adaptation fixture's measured size---fixture lines and distinct imports---reported together with the paired deltas of T1--T3, as a multi-component profile and never as a single scalar; it is a size record, not a cost metric. \\
M3 static compile-dependency ripple & Unique transitive referencer \emph{classes} of the edited class on the class-reference graph, per edited class, per tree. Operational definition: the count of unique classes whose static references reach the edited class in the extracted compile-dependency closure---referencer classes, not dependency edges, not the set of files recompiled in an actual build, and not a change-cost measure. \\
\bottomrule
\end{tabularx}
\end{table}

Three acceptance tests were fixed before the pilot and applied unchanged to every variant:

\begin{itemize}[leftmargin=1.4em]
\item \textbf{AT1 (behavior preservation, fixed-suite level).} The fixed suite's outcomes must be string-identical on baseline and variant trees, per side, and every outcome must pass.
\item \textbf{AT2 (asymmetry, measured not assumed).} T1--T4 are measured separately per side and reported as separate per-side records---separately recorded, not statistically or conceptually independent indicators (the indicator non-independence boundary of Section~\ref{ssec:p2limits} applies); the runner records, never assumes, how the two sides move. AT2 fixes the \emph{measurement} discipline, not the outcome: in the current fixture design the side-B adaptation fixture is byte-identical between baseline and variant runs by protocol, so much of the side-B record is fixed by design, and the asymmetry result is read accordingly.
\item \textbf{AT3 (measurement validity).} (a)~Determinism: two full instrumentation runs produce byte-identical outputs. (b)~Placebo: a comment-only edit of the host file moves no metric and no outcome. (c)~Ripple responsiveness: the compile-ripple metric responds to the variant's structural change.
\end{itemize}

\subsection{Results: all nine gates}\label{ssec:p2results}

\textbf{All nine gates pass} (Table~\ref{tab:amiq-results}). On AT1, the fixed suites' outcome lists are string-identical between baseline and variant trees for every side and every variant, and every outcome passes (per-side outcome counts in the gate records, S10). On AT2, the measured indicator deltas of the realized reverse edge fall on the host side in all nine pairs; on the target side, the substitution, setup, and adaptation deltas are zero by construction (the side-B fixture is byte-identical between baseline and variants by protocol), and the closure and execution-independence values are unchanged because the host class already lay in side B's closure at baseline. On AT3, all three controls hold in all nine gates.

\begin{table}[htbp]
\centering
\caption{Impact results per variant, from the hash-pinned gate records (S10). Side A = host of the realized reverse edge; side B = target. Ripple deltas are unique transitive-referencer class counts (host class / variant target class); dT4 is an ordinal transition, not a number. The adaptation size profile (T5) is a multi-component vector (fixture lines, distinct imports) per variant: the spring-petclinic values are quoted in the text below, and the full per-variant vectors are in the gate records (S10).}
\label{tab:amiq-results}
{\footnotesize
\setlength{\tabcolsep}{2.5pt}
\begin{tabular*}{\textwidth}{@{\extracolsep{\fill}} l l c c c c c @{}}
\toprule
\textbf{Variant (round)} & \textbf{Gate} & \textbf{A: dT1/dT2/dT3} & \textbf{A: T4} & \textbf{B: dT1/dT2/dT3} & \textbf{B: T4} & \textbf{Ripple A/B} \\
\midrule
layered-bank-001 (r1) & PASS & $+2/+1/+1$ & full$\to$partial & $0/0/0$ & none$\to$none & $+0/+8$ \\
layered-bank-002 (r1) & PASS & $+2/+1/+1$ & full$\to$partial & $0/0/0$ & none$\to$none & $+0/+8$ \\
layered-bank-003 (r1) & PASS & $+2/+1/+1$ & full$\to$partial & $0/0/0$ & none$\to$none & $+0/+8$ \\
hex-ord-001 (r2) & PASS & $+1/+1/+1$ & full$\to$partial & $0/0/0$ & none$\to$none & $+0/+10$ \\
hex-ord-002 (r2) & PASS & $+1/+1/+1$ & full$\to$partial & $0/0/0$ & none$\to$none & $+0/+8$ \\
hex-ord-003 (r2) & PASS & $+1/+1/+1$ & full$\to$partial & $0/0/0$ & none$\to$none & $+0/+8$ \\
petclinic-001 (r2) & PASS & $+1/+1/+1$ & full$\to$partial & $0/0/0$ & none$\to$none & $+0/+12$ \\
petclinic-002 (r2) & PASS & $+1/+1/+1$ & full$\to$partial & $0/0/0$ & none$\to$none & $+0/+12$ \\
petclinic-003 (r2) & PASS & $+1/+1/+1$ & full$\to$partial & $0/0/0$ & none$\to$none & $+0/+9$ \\
\bottomrule
\end{tabular*}
} 
\end{table}

\textbf{The host-side pattern, from the records.} In both round-2 systems the host side pays dT1 $= +1$, dT2 $= +1$, dT3 $= +1$ and drops one execution-independence level (T4: full $\rightarrow$ partial); in layered-bank the same pattern holds with dT1 $= +2$, because the partner closure transitively reaches the domain package as well---a recorded between-project difference, reported rather than averaged away. The spring-petclinic gate records give the mechanism, identical in structure across the three variants: at baseline the host side's test closure contains one system package, no doubles, and one setup package, with full independence from the partner package; in the variant, the closure gains the partner package, one substituted collaborator of the variant's target type (Owner, OwnerRepository, or Pet respectively), and a second setup package, and independence drops to partial.

\textbf{Adaptation size profile (T5).} The adaptation fixture sizes are recorded per variant; T5 is read as a profile (fixture lines and distinct imports, alongside the T1--T3 deltas), never as a single scalar, and it measures no human effort or maintenance cost. For layered-bank the side-A fixture grows from 12 lines and 2 imports to 21 lines and 4 imports ($+9$); for hexagonal-orders from 14 and 4 to 23 and 6 ($+9$); and for the class-target variants of spring-petclinic from 13 and 2 to 23 and 4 ($+10$). The repository-interface variant (petclinic-002) requires the mechanically largest adaptation of the phase---a test double implementing the full repository interface surface (32 stubbed methods, plus compiler-generated bridges)---with the fixture growing to 54 lines and 4 imports: $+41$ lines over its baseline and $+31$ over the class-target variants of the same system. Its size is visible in the T5 profile rather than hidden.

\textbf{Static compile-dependency ripple (M3).} The target class's unique transitive-referencer class count grows in every variant---by $+8$, $+8$, and $+8$ referencer classes in layered-bank, $+10$, $+8$, and $+8$ in hexagonal-orders, and $+12$, $+12$, and $+9$ in spring-petclinic (target-side growth from $+8$ to $+12$ referencer classes)---while the host class's ripple is unchanged (delta 0) in all nine pairs. M3 is computed from static class references: it counts the unique referencer classes in the static compile-dependency closure of the edited class on the class-reference graph---not the set of files an actual build would recompile, and not a change-cost measure. The spring-petclinic gate records additionally show a secondary effect: once the variant's target type is transitively referenced, classes in the same cluster as the target also gain referencers. The between-project spread of the absolute ripple counts is a property of each system's real dependency graph, recorded per variant and not normalized.

\textbf{Design origin of the side-B values.}
The side-B adaptation fixture is fixed by the measurement protocol and is byte-identical between the baseline and variant runs of every pair; its substitution, setup, and adaptation deltas (T2, T3, T5) are therefore zero by construction, not independent measurements. The remaining side-B indicators are closure-contingent facts: side B's closure (T1) is unchanged because the host class already lay inside it at baseline, and side B's execution independence (T4) remains at its floor level under the same closure condition. The one genuinely measured side-B quantity is the static compile-dependency-ripple count, which grows in every variant because the variant's target class gains a referencer. The asymmetry statement of this section is accordingly: measured host-side indicator changes, protocol-fixed side-B indicator values, and measured target-side ripple growth.

Side B remains at T4 $=$ \emph{none} in all nine pairs---a floor-limited outcome, not an independent confirming observation: the host class already lay inside side B's closure at baseline, so its execution independence had no ordinal room to move (\emph{none} is the floor of the T4 scale). The value is reported as unchanged-under-floor; Section~8 of the main paper bounds what it can support.

On AT3, the controls hold as follows. Determinism: repeated instrumentation runs produce byte-identical outputs (JSON-canonicalized); for the Maven-built system the control compares extracted metrics, not class files, so determinism of the build itself is not claimed. Placebo: a comment-only edit of the host file moves no metric and no outcome relative to the pristine baseline. Ripple responsiveness: the ripple metric moves exactly where the structural change predicts (target side up, host side unchanged).

\subsection{Cross-project reading}\label{ssec:p2reading}

Read jointly, the nine gates say the following, and only the following. A DEP-01 realized reverse edge---the smallest realistic violation the construction rule permits---records, in every tested system and under the fixed protocol, a directional change in the operational test-preparation burden indicators on the host side: a package-closure increase of $+2$ in layered-bank and $+1$ in each round-2 system, one more substituted collaborator, one more setup package, and a drop from full to partial execution independence. On the target side, most indicator values are fixed by the protocol design (zero-by-construction substitution, setup, and adaptation deltas; unchanged closure and floor-level independence), so the host-versus-target contrast is largely of protocol origin---no empirically demonstrated asymmetric deterioration of testability is claimed; the one genuinely measured destination-side change is the static compile-dependency-ripple increase (M3), which grows in every variant while the host side's ripple is unchanged. Round 2's value is that the pattern replicates across three architecturally different systems under the same frozen extraction rules.

\textbf{Reading rule --- impact statements are comparative and protocol-fixed.}
Every sentence in this appendix is a paired, same-protocol comparison (fixed suite, pinned toolchain, baseline tree vs.\ variant tree, per side); nothing here ranks systems, predicts maintenance cost in the field, or extrapolates to other operators or attributes. The sample is nine DEP-01 variants across three systems---one operator family in one scenario per system; no significance test is computed anywhere in the records. The within-project paired design controls for time-invariant project-level characteristics; it does not control for differences between projects, and the cross-project reading is a replication of the pattern under the same protocol, not a between-project comparison. Within the fixed protocol the direction of the deltas is consistent with the observational literature, which makes the evidence complementary to it, not proof of causation.

\emph{Answer to RQ5.} Under the fixed evaluation protocol, a validated violation records a directional change in the operational test-preparation burden indicators: host-side increases in closure, substitution, setup, and a full-to-partial execution-independence transition in all nine pairs; protocol-fixed target-side indicator values (zero by construction for T2/T3/T5; unchanged-under-floor for T4; closure-contingent for T1); and measured target-side static compile-dependency-ripple growth, with host-side ripple unchanged---the one genuinely measured destination-side change. In the current fixture, the host-versus-target contrast is largely of protocol origin and is reported as such, not as an independently demonstrated asymmetry of the attribute.

\subsection{Boundaries of the impact evidence}\label{ssec:p2limits}

The following boundaries are recorded in the gate records and bound every statement above. (1)~One operator family, one scenario: all nine variants are DEP-01 reverse edges under \texttt{dep01\_testability}---nine variants across three systems, not nine independent observations of operator or system variety; no claim about other operators, scenarios, or their interaction is supported. (2)~System base: two of the three systems are synthetic; spring-petclinic is the only real-world system in the impact stratum, so no real-world impact statement rests on more than one system. (3)~T4 is ordinal: \emph{full}/\emph{partial}/\emph{none} is an ordered level, never averaged or differenced. (4)~T5 records the measured size of the fixed suite's adaptation fixture as a multi-component profile; it does not measure the total cost of a project's real test suite, and no human-effort or maintenance-cost claim is derived from it. (5)~M3 counts unique referencer classes in the extracted compile-dependency closure---not the files an actual build recompiles, and not maintainer effort; the change-scenario set that would upgrade it is pre-registered and has not been run. (6)~Small sample per system, by design: three variants per system mirror the frozen DEP-01 family size; the goal is protocol validity and pattern replication, not statistical generalization. (7)~Build nondeterminism: for spring-petclinic, determinism proves byte-identical extracted metrics across repeated runs, not byte-identical compiled artifacts. (8)~Restored-baseline provenance: equivalence is proven at source level, with the \texttt{.git}-internals difference documented. (9)~Indicator non-independence: T1--T5 are extracted from one fixed instrument (Section~\ref{ssec:p2protocol}), not five independent constructs. (10)~Fixture-style boundary: all measured quantities are defined relative to the one fixed suite style of the P2 protocol (a unit-style fixture with marked doubles). Whether the same indicator pattern arises under a different test-writing style---e.g., an integration-oriented fixture exercising real dependencies---is not measured; the alternative-fixture sensitivity study is designed as future work (Section~9.3 of the main paper).

\bibliography{references}